\documentclass[11pt,a4paper]{article}
\usepackage[margin=1in]{geometry}

\usepackage[T1]{fontenc}
\usepackage{lmodern}
\usepackage{microtype}
\usepackage[utf8]{inputenc}
\usepackage{amsmath,amssymb,amsthm,mathtools}
\usepackage{cite,url}
\usepackage{indentfirst}
\usepackage{tabularx,capt-of}
\usepackage[hidelinks]{hyperref}
\newtheorem{theorem}{Theorem}
\newtheorem{proposition}[theorem]{Proposition}
\newtheorem{lemma}[theorem]{Lemma}
\newtheorem{corollary}[theorem]{Corollary}
\theoremstyle{definition}

\theoremstyle{remark}
\newtheorem{remark}[theorem]{Remark}
\theoremstyle{plain}
\newtheorem{auxlemma}{Lemma}[section]
\newcommand{\proofstep}[2]{\par\smallskip\noindent\textbf{Step #1.}\ \emph{#2.}\enspace\ignorespaces}
\DeclareMathOperator{\Tr}{Tr}
\DeclareMathOperator{\supp}{supp}
\DeclareMathOperator{\rank}{rank}
\DeclareMathOperator{\diag}{diag}
\DeclareMathOperator{\dist}{dist}
\DeclareMathOperator*{\argmin}{arg\,min}
\newcommand{\states}{\mathcal D_d}
\newcommand{\DR}{D_{\mathrm R}}
\newcommand{\E}{\mathbb E}
\newcommand{\Prb}{\mathbb P}
\newcommand{\norm}[1]{\left\lVert#1\right\rVert_1}
\newcommand{\ket}[1]{|#1\rangle}
\newcommand{\bra}[1]{\langle#1|}
\newcommand{\proj}[1]{\ket{#1}\bra{#1}}
\newcommand{\dd}{\mathrm d}
\newcommand{\poly}{\operatorname{poly}}
\newcommand{\binD}{D_{\mathrm{bin}}}
\hypersetup{
  pdftitle={Conditional Limit Theorems for Quantum Samples under Highest-Weight Tomography},
  pdfauthor={Geng Liu and Masahito Hayashi}
}
\title{Conditional Limit Theorems for Quantum Samples under Highest-Weight Tomography}
\author{Geng~Liu%
  \thanks{Geng Liu is with the School of Science and Engineering,
  The Chinese University of Hong Kong, Shenzhen, China, and with the
  International Quantum Academy (SIQA), Shenzhen, China.}
  \and
  Masahito~Hayashi%
  \thanks{Masahito Hayashi is with the School of Data Science,
  The Chinese University of Hong Kong, Shenzhen, China, with the
  International Quantum Academy (SIQA), Shenzhen, China, and with the
  Graduate School of Mathematics, Nagoya University, Nagoya, Japan
  (e-mail: \href{mailto:hmasahito@cuhk.edu.cn}{\texttt{hmasahito@cuhk.edu.cn}}).}
}
\date{}
\begin{document}
\maketitle

\begin{abstract}
The classical conditional limit theorem describes the local behavior
of an i.i.d.\ sample conditioned on a constraint on its empirical distribution.
We establish a quantum counterpart under fine-grained highest-weight tomography,
which combines a discretized highest-weight measurement with a square-root
state update for each individual outcome. We study the post-measurement
state of the sample conditioned on the reported estimate satisfying a
prescribed constraint.
For an i.i.d.\ input \(\rho^{\otimes n}\), the same variational problem
that governs the exponential decay rate of the acceptance probability
also governs the local behavior of the accepted sample.
Under suitable acceptance rules, the estimated state concentrates exponentially
around the minimizers of the reverse relative entropy
\(D_R(\sigma\|\rho)\) over the constraint set.
For any permutation-invariant input, the conditional state on \(k\) systems
is within \(O_d(k/n)\) in trace norm of the average of the \(k\)-fold tensor
powers of the accepted estimates. Consequently, for i.i.d.\ inputs with a
unique minimizer, the conditional state on each fixed block converges in
trace norm to the tensor power of that minimizer. With multiple minimizers,
each weak subsequential limit of the conditional distribution of estimates
determines the corresponding mixture of tensor powers.
For permutation-invariant states with such local limits, the total correlation
per system converges along the same subsequence to the Holevo information
of the mixing law. For our instrument, the Holevo information of the accepted
estimates approximates the total correlation per system to within
\(O_d(\log(n+1)/n)\) at finite \(n\).
In a qubit example, even a single linear inequality can give rise to a
continuum of minimizers. Different sequences of exact unitary designs yield
different local limits and different asymptotic correlations despite having
the same acceptance exponent. Alternating between the two sequences yields
distinct subsequential limits even for the one-site conditional state.
Finally, when the minimizer is unique, we further study how fast the block size can grow while the product approximation remains valid.
For \(k=o(n)\), convergence holds exactly when the purified distance
between the accepted estimate and the minimizer is
\(o_{\mathbb P}(k^{-1/2})\).
Although no universal growing block size exists,
we obtain sharp block-size conditions for regular moment constraints
and determine their dependence on the acceptance~tolerance.
\end{abstract}

\section{Introduction}\label{sec:intro}

\subsection{Conditional limits in quantum tomography}\label{sec:intro-conditioning}

Large deviation theory plays a central role in information theory.
It describes the exponential decay of the probabilities of large
fluctuations in random systems. A closely related question is what
a typical realization of a rare event looks like.
Consider independent and identically distributed (i.i.d.) observations
drawn from a distribution \(P\) on a finite alphabet. For a sufficiently
regular closed set \(\mathcal C\), Sanov's theorem gives the exponential
decay rate of the probability that the empirical distribution lies in
\(\mathcal C\) as the minimum of the relative entropy \(D(Q\|P)\) over
\(Q\in\mathcal C\)~\cite{Csiszar,CT}. Csisz\'ar~\cite{Csiszar}
established a conditional limit theorem for convex constraints,
showing that the same variational problem also governs the conditional
behavior of the observations. Under suitable conditions, if the
minimizer \(Q_*\) is unique, the joint distribution of any fixed number
\(k\) of observations, conditioned on this event, converges to
\(Q_*^{\otimes k}\). This result is an instance of the Gibbs conditioning
principle~\cite{DZ}. For a uniform source, \(Q_*\) maximizes entropy
subject to the constraint~\cite{VCC}.

A natural starting point for a quantum analogue of this result is
quantum state tomography. Keyl~\cite{Keyl} constructed a covariant
measurement that estimates an unknown quantum state from \(n\)
identically prepared systems. For an input \(\rho^{\otimes n}\), the
large deviations of the estimate are governed by the reverse relative
entropy \(\DR(\sigma\|\rho)\), defined in \eqref{eq:reverse}.
Recently, Grootveld~\cite{Grootveld} discretized this measurement and
introduced a quantum analogue of the empirical distribution, termed
the \emph{empirical operator}. He developed a quantum method of types
and derived a quantum version of Sanov's theorem, which characterizes
the exponential decay rate of the probability that the empirical
operator belongs to a prescribed set under suitable regularity conditions.

Given this event, we investigate which empirical operators are 
typically observed and determine the local state of the quantum
sample after the measurement.

In the classical setting, given that the empirical distribution of an
i.i.d.\ sample is \(Q\), the conditional distribution of each observation
is exactly \(Q\). In the quantum setting, obtaining an empirical
operator generally disturbs the sample. Even measurements with
identical outcome statistics can lead to different post-measurement
states. A conditional limit theorem for the measured sample must
therefore specify the measurement instrument.

Throughout this paper, we use the term \emph{fine-grained highest-weight
tomography} for the procedure that combines a discretized
highest-weight measurement on \(n\) systems with a square-root state
update for each individual measurement outcome. The measurement
operator for each outcome is the positive square root of its POVM
element. The precise construction, including the allowed unitary
designs and the estimated state reported for each outcome, is given in
Subsection~\ref{sec:typeprobabilities}. The associated quantum
instrument is called the fine-grained instrument.
Given a prescribed set \(\mathcal C\) of one-system states, we
retain the sample if the empirical operator, hereafter called the
\emph{estimated state}, belongs to \(\mathcal C\). We then discard the
individual measurement outcome and study the state of the sample
conditioned on acceptance. Since the measurement admits only finitely
many estimates at each sample size, some constraints, such as a
prescribed expectation value, may require a vanishing tolerance.

Different unitary designs discretize the same continuous measurement.
When several states minimize the rate, we investigate whether
the limiting weights depend on the discretization and whether
symmetry of the source and constraint implies symmetry of the
conditional limit.

\subsection{Main results}\label{sec:intro-results}

Our main result is a conditional limit theorem for the post-measurement
state of an i.i.d.\ quantum sample under fine-grained highest-weight tomography
(Theorem~\ref{thm:gibbs}). The same
variational problem that determines the exponential decay rate of the
acceptance probability also governs the local state of the accepted
sample. For an input \(\rho^{\otimes n}\) and under suitable acceptance
rules, the accepted estimates concentrate exponentially around the
minimizers of \(\DR(\sigma\|\rho)\) over \(\mathcal C\). If the minimizer
\(\sigma_*\) is unique, the conditional state of any fixed number \(k\)
of systems converges in trace norm to \(\sigma_*^{\otimes k}\). When
there are multiple minimizers, the minimum rate alone does not determine
their relative weights. Each weak subsequential limit of the conditional
distribution of the estimates yields the corresponding mixture of tensor
powers of the minimizing states. We establish these conclusions for exact
acceptance when the minimum rate can be approached from the interior
of \(\mathcal C\). For every nonempty closed constraint with finite
minimum rate, a trace-norm tolerance of \(\kappa_d/n\) suffices,
where \(\kappa_d\) depends only on the dimension (Lemma~\ref{lem:recovery}).

In applications, it may be more convenient to impose tolerances
directly on expectation values computed from the estimated state.
We therefore extend these conditional limits to more
general sequences of acceptance sets. Provided that every limit point
of accepted estimates belongs to \(\mathcal C\), it suffices to find
a sequence of accepted estimates whose rates converge to the minimum
over \(\mathcal C\). For a faithful source with a unique minimizer,
this condition is also necessary for the conditional product limit
whenever acceptance is eventually~possible~(Theorem~\ref{thm:general}).

For all these acceptance rules, a common finite-sample relation
connects the distribution of the accepted estimates to the local
state of the measured sample. For any permutation-invariant
input, the reported estimate \(\sigma\) is exactly the one-site
marginal of the corresponding post-measurement state. Moreover, the
state of any \(k\) systems is within \(O_d(k/n)\) of
\(\sigma^{\otimes k}\) in trace norm, uniformly over all measurement
outcomes. Averaging over the accepted outcomes, we obtain an
approximation of the conditional state by the corresponding mixture
of tensor powers with the same error bound, even for exponentially
rare events (Proposition~\ref{prop:bridge}).
While finite quantum de Finetti theorems guarantee the existence of
an approximating mixture of product states~\cite[Theorem~II.7]{CKMR},
our result identifies the mixing distribution explicitly as the
conditional distribution of the estimates.

When the minimizer is unique, the systems in every fixed block become asymptotically
independent under conditioning. With multiple minimizers, however, 
a mixture of product states can retain correlations even in the limit.
This raises the 
question of how these correlations are related to the distribution of the minimizing states.
For permutation-invariant states, the relation between two-site and
fixed-block product limits has been studied in quantum Kac
chaos~\cite{AM,Guo}. Entropy estimates for these states
\cite{Cavina,Guo} also connect local independence to the entropy
per system. In the setting of open quantum systems, Ptaszy\'nski,
Chudak, and Esposito~\cite{PCE} expressed the limiting multipartite
mutual information per system in terms of a mean-field distribution.
In Subsection~\ref{sec:conditional-correlations} we derive the
corresponding Holevo information formula from local convergence
alone for permutation-invariant states of fixed local dimension.
We also explain why vanishing two-site mutual information and
vanishing total correlation per system are equivalent in this setting.

For fine-grained highest-weight tomography, we identify the ensemble
in this formula with the limiting distribution of accepted estimates.
Already at finite \(n\), the Holevo information of the conditional
distribution of estimates gives the total correlation per system
up to \(O_d(\log(n+1)/n)\), uniformly in the acceptance rule.
When the minimizer is unique, the total correlation per system tends
to zero. For a faithful minimizer \(\sigma_*\), the relative entropy
per system with respect to \(\sigma_*^{\otimes n}\) also vanishes,
giving a quantum counterpart of Csisz\'ar's asymptotic
quasi-independence~\cite{Csiszar}.

We also examine whether convexity of the constraint set guarantees
uniqueness of the minimizer.
For classical and Umegaki relative entropy, strict convexity in the
first argument ensures uniqueness whenever the minimum is finite.
In Section~\ref{sec:qubit}, we show that the reverse relative entropy
can have multiple minimizers even under a single linear inequality.
We consider a faithful qubit source with unequal eigenvalues.
The constraint is an upper bound below \(1/2\) on the diagonal entry
of the estimated state corresponding to the larger source eigenvalue.
At and below a critical threshold for this bound,
the minimizer is unique and diagonal. Above it, the minimizers form
a circle of non-diagonal states.

The source and the constraint are invariant under phase rotations.
One might therefore expect the minimizers on the circle to receive
uniform weight. Theorems~\ref{thm:phase-uniform}
and~\ref{thm:phase-bias} show that the choice of unitary design
matters. Phase symmetrization gives a uniform mixture of tensor powers
with a diagonal one-site marginal. Another sequence of equal-weight
exact unitary \(n\)-designs of polynomial size gives a nonuniform
phase distribution and a nonzero off-diagonal entry on one site.
Both sequences give nonzero two-site correlations, but the total
correlation per qubit is smaller in the second case. In this example, 
two Pauli covariances determine the limiting total correlation per
qubit for any limiting phase law. 
Alternating between the two sequences yields distinct subsequential 
limits even for the one-site conditional state.
The acceptance exponent is the same for every allowed sequence.
For comparison, measuring the qubits individually in the source
eigenbasis and conditioning on the observed frequency (direct counting)
gives a product limit and a strictly larger exponent above the threshold.

When the minimizer is unique, the conditional state approaches a
product state on every fixed block. Yet even when the relative entropy
per system vanishes, the full conditional state can remain
distinguishable from the corresponding \(n\)-fold product state in
trace norm. In Section~\ref{sec:growing}, we investigate how large
a block can be while retaining the product structure predicted by the conditional
limit theorem. For growing blocks of size \(k=o(n)\), the product
approximation holds if and only if the purified distance between the
accepted estimate and the minimizer is \(o_{\Prb}(k^{-1/2})\).
Although every such conditioning problem admits a growing block size
for which the approximation holds, no universal growth rate exists.
For a class of regular moment constraints, we show that the conditional
state converges in trace norm to the \(k\)-fold tensor power of the
minimizer over the acceptance window if and only if \(k=o(n)\). A vanishing
tolerance can nevertheless shift this minimizer by an amount detectable
on a growing block, so convergence to the tensor power of the limiting
minimizer may require a smaller block size.

\section{Fine-grained highest-weight tomography and conditioning}\label{sec:setup}

\subsection{Measurement and conditional states}\label{sec:typeprobabilities}

Conditioning a sample on acceptance based on its tomographic estimate
involves three quantities:
the acceptance probability, the conditional distribution of the estimate,
and the conditional state of the sample. To define them, we specify the
highest-weight measurement and the instrument for the state update.

Let \(\mathcal H=\mathbb C^d\) and let \(\states\) denote the set of
density operators on \(\mathcal H\). A state is called \emph{faithful}
if it is positive definite and \emph{singular} otherwise.
We consider a sample of \(n\) systems with state \(R_n\) on
\(\mathcal H^{\otimes n}\) and write \(R_n^{(k)}\) for its marginal
on the first \(k\) systems. The finite-sample results on the
post-measurement state apply to arbitrary permutation-invariant inputs,
whereas our large-deviation analysis assumes an i.i.d.\ input
\(R_n=\rho^{\otimes n}\) with \(\rho\in\states\).

\phantomsection\label{not:outcome}%
The measurement acts collectively on the \(n\) systems. A measurement
label \(y=(\lambda,U)\) consists of a partition \(\lambda\vdash_d n\)
of \(n\) into at most \(d\) parts and a unitary \(U\in\mathcal U(d)\).
We pad \(\lambda\) with zeros to obtain a vector of length \(d\).
The normalized partition \(\lambda/n\) specifies the estimated
eigenvalues, while \(U\) specifies the corresponding eigenbasis.
The estimate reported for outcome \(y\) is
\begin{equation}\label{eq:estimate}
 \widehat\rho_{n,y}=U\diag(\lambda/n)U^\dagger.
\end{equation}

In Keyl's original tomography protocol \cite{Keyl}, \(U\) ranges over
the entire unitary group. Following Grootveld \cite[Definition~1]{Grootveld}, we
restrict \(U\) to an equal-weight exact unitary \(n\)-design
\(\mathcal V_n\) with \(N_n=\poly(n)\) entries for fixed \(d\).
The design discretizes the outcome directions while preserving
the Haar average needed to normalize the POVM. Exactness means that
for every operator \(B\) on
\(\mathcal H^{\otimes n}\),
\[
 \frac{1}{N_n}\sum_{U\in\mathcal V_n}U^{\otimes n}B(U^\dagger)^{\otimes n}
 =\int_{\mathrm U(d)}U^{\otimes n}B(U^\dagger)^{\otimes n}\,\dd U,
\]
where \(\dd U\) is normalized Haar measure. We use the same list
for all partitions at a given \(n\), with \(U\) in the label
\(y=(\lambda,U)\) identifying a list entry, so repeated matrices
label distinct outcomes. The number of possible
estimates grows at most polynomially with \(n\), as in the classical
method of types.
\phantomsection\label{not:available}%
We denote the set of all such estimates by
\[
 \widehat\Sigma_n=\{\widehat\rho_{n,y}:y=(\lambda,U),\
 \lambda\vdash_d n,\ U\in\mathcal V_n\}.
\]
The set \(\widehat\Sigma_n\) is independent of the input state and
may include estimates of zero probability.

To construct the POVM for these labels, we use the Schur--Weyl decomposition
\begin{equation}\label{eq:schur}
 \mathcal H^{\otimes n}
 =\bigoplus_{\lambda\vdash_d n}\mathcal P_\lambda\otimes\mathcal Q_\lambda,
\end{equation}
where \(\mathcal P_\lambda\) and \(\mathcal Q_\lambda\) carry the
irreducible representations of the symmetric group and the unitary
group, respectively. Write \(m_\lambda=\dim\mathcal P_\lambda\) and
\(d_\lambda=\dim\mathcal Q_\lambda\). Permutations act on
\(\mathcal P_\lambda\), while collective unitaries act on
\(\mathcal Q_\lambda\). More generally, for any unitary or positive
operator \(A\) on \(\mathcal H\),
\[
 A^{\otimes n}=\bigoplus_{\lambda\vdash_d n}
 I_{\mathcal P_\lambda}\otimes q_\lambda(A),
\]
where \(q_\lambda\) denotes the corresponding polynomial representation.

In each sector \(\lambda\), the measurement uses the orbit of
a normalized highest-weight vector \(\phi_\lambda\) in
\(\mathcal Q_\lambda\) with respect to the reference basis.
The positive operator-valued measure (POVM) element for
\(y=(\lambda,U)\) is
\begin{equation}\label{eq:effects}
 M_{n,y}=\frac{d_\lambda}{N_n}\Pi_y,\qquad
 \Pi_y=I_{\mathcal P_\lambda}\otimes\proj{q_\lambda(U)\phi_\lambda},
\end{equation}
where \(\Pi_y\) acts as zero on all other sectors. The Haar average
of \(\proj{q_\lambda(U)\phi_\lambda}\) on \(\mathcal Q_\lambda\)
is \(I_{\mathcal Q_\lambda}/d_\lambda\) by irreducibility.
Exactness of the design gives the same average, so
\(\sum_y M_{n,y}=I\) \cite[Lemma~5]{Grootveld}.

On input \(R_n\), the probability of outcome \(y\) is
\[
 w_n(y;R_n)=\Tr(M_{n,y}R_n).
\]
For an i.i.d.\ input \(\rho^{\otimes n}\), we write
\(w_n(y\mid\rho)=w_n(y;\rho^{\otimes n})\). \phantomsection\label{not:estimate}%
With \(y\) distributed according to \(w_n(y;R_n)\), the random
estimate \(\widehat\rho_n\) takes the value
\(\widehat\rho_{n,y}\) in \eqref{eq:estimate}. We write \(\Prb_{R_n}\)
for probabilities on input \(R_n\), or \(\Prb_\rho\) in the i.i.d.\ case.

The POVM specifies the distribution of the estimated state but does
not specify the state of the sample after measurement. For the latter,
we use the square-root instrument for the individual POVM elements. The
unnormalized state corresponding to outcome \(y\) is
\[
 \mathcal I_{n,y}(R_n)=\sqrt{M_{n,y}}R_n\sqrt{M_{n,y}}
 =\frac{d_\lambda}{N_n}\Pi_y R_n\Pi_y.
\]
We refer to this procedure as \emph{fine-grained highest-weight tomography}.
It consists of the discretized highest-weight POVM \((M_{n,y})_y\)
in \eqref{eq:effects}, the estimate \eqref{eq:estimate} associated with
each outcome, and the square-root state update applied separately to
each outcome. The associated quantum
instrument \((\mathcal I_{n,y})_y\) is referred to as the
\emph{fine-grained instrument}. This definition applies to each allowed
choice of the unitary design \(\mathcal V_n\).
The effect and estimate of an individual outcome are insensitive
to the phases of the columns of \(U\). Indeed, for a diagonal unitary
\(D\), \(q_\lambda(D)\) acts on the highest-weight vector by a scalar
of modulus one. Thus \(U\) and \(UD\) give the same projector in
\eqref{eq:effects} and estimate in \eqref{eq:estimate}.

Different outcome labels may yield the same estimated state.
Their probabilities can be added to determine the distribution of
the estimates by grouping the corresponding POVM elements, as in
Grootveld \cite[Theorem~1 and Eq.~(22)]{Grootveld}. For the
fine-grained instrument, however, we apply the state update to each
individual outcome before discarding the measurement record.

\phantomsection\label{not:constraint}%
Given a constraint \(\mathcal C\subseteq\states\), we can retain
the sample whenever
the estimated state belongs to \(\mathcal C\). We call this rule
\emph{exact acceptance}. The corresponding set of accepted
outcomes is
\[
 Y_n^{\mathrm{acc}}=\{y:\widehat\rho_{n,y}\in\mathcal C\}.
\]
More generally, we can choose any set of accepted outcomes
\(Y_n^{\mathrm{acc}}\). We retain only the acceptance decision, not
the individual outcome. \phantomsection\label{not:probability}%
Write \(p_n\) for the acceptance probability. When \(p_n>0\), we
obtain the conditional distribution \(\nu_n\) of the estimate and
the conditional state \(\omega_n^{(k)}\) of the first \(k\) systems
by averaging over the accepted outcomes:
\begin{equation}\label{eq:tomographic-conditioned-quantities}
\begin{aligned}
 p_n&=\sum_{y\in Y_n^{\mathrm{acc}}}w_n(y;R_n),\\
 \nu_n&=\frac{1}{p_n}\sum_{y\in Y_n^{\mathrm{acc}}}
 w_n(y;R_n)\,\delta_{\widehat\rho_{n,y}},\\
 \omega_n^{(k)}&=\frac{1}{p_n}\Tr_{k+1,\ldots,n}
 \left[\sum_{y\in Y_n^{\mathrm{acc}}}\mathcal I_{n,y}(R_n)\right].
\end{aligned}
\end{equation}
Here \(\delta_\sigma\) denotes the point mass at \(\sigma\) and
\(1\le k\le n\). In particular, \(\omega_n^{(n)}\) is the conditional
state of the entire sample.
As shown in Appendix~\ref{app:binary}, applying the square-root
update directly to the total acceptance effect
\(\sum_{y\in Y_n^{\mathrm{acc}}}M_{n,y}\) can lead to a different
conditional state despite having the same acceptance probability.

\subsection{Reverse relative entropy and outcome probabilities}\label{sec:reverse-rate}

To analyze the concentration of the conditional distribution \(\nu_n\)
defined in \eqref{eq:tomographic-conditioned-quantities}, we first
establish probability bounds for sets of estimates from an i.i.d.\ input.
In the classical method of types, the exponential rate of the
probability of an empirical distribution \(Q\) under source \(P\)
is the relative entropy \(D(Q\|P)\). For the highest-weight POVM
on \(\rho^{\otimes n}\), the corresponding rate function is the
\emph{reverse relative entropy} \(\DR(\sigma\|\rho)\), derived by
Keyl \cite{Keyl} for quantum state estimation \cite{Grootveld,GMPW,AD,HF}.
It describes outcome probabilities, independently of the state
update. We use it below to bound the probability of acceptance.

Let \(\sigma=U\diag(p)U^\dagger\) be an eigendecomposition with
\(p_1\ge\cdots\ge p_d\ge0\), and set \(p_{d+1}=0\). Denote by
\(\Delta_j(A)\) the determinant of the leading \(j\times j\) principal
submatrix of \(A\). The reverse relative entropy is~given~by
\begin{equation}\label{eq:reverse}
 \DR(\sigma\|\rho)
 =-H(p)-\sum_{j=1}^d(p_j-p_{j+1})\log\Delta_j(U^\dagger\rho U),
\end{equation}
where \(H(p)=-\sum_i p_i\log p_i\). All logarithms are natural and
\(0\log0=0\). A summand with zero coefficient is taken to be zero,
while a positive coefficient and a zero determinant give
\(\DR(\sigma\|\rho)=+\infty\). Only eigenvalue gaps contribute, so
rotations within a degenerate eigenspace leave the expression unchanged.

When \(\sigma\) and \(\rho\) commute, the reverse relative
entropy reduces to the classical relative entropy. Indeed, choosing a
common eigenbasis and writing \(\rho=U\diag(q)U^\dagger\), we have
\(\Delta_j(U^\dagger\rho U)=\prod_{i=1}^j q_i\). Substitution into
\eqref{eq:reverse} gives
\[
 \DR(\sigma\|\rho)=-H(p)-\sum_{i=1}^d p_i\log q_i=D(p\|q).
\]

For comparison, the Umegaki relative entropy is defined by
\(D(\sigma\|\rho)=\Tr\sigma(\log\sigma-\log\rho)\) when
\(\supp\sigma\subseteq\supp\rho\), and is \(+\infty\) otherwise.
We write \(S(\sigma)=-\Tr\sigma\log\sigma\) for the von Neumann
entropy. For an operator \(X\), we denote its trace norm by
\(\norm{X}=\Tr\sqrt{X^\dagger X}\) and its operator norm by
\(\|X\|_\infty\).

For singular sources the distinction between these relative entropies
also concerns their finiteness. The reverse relative entropy admits
the weaker condition
\begin{equation}\label{eq:transverse}
 \DR(\sigma\|\rho)<\infty
 \quad\Longleftrightarrow\quad \supp\sigma\cap\ker\rho=\{0\}.
\end{equation}
Indeed, if \(r=\rank\sigma\), then \(p_r-p_{r+1}=p_r>0\).
Thus finiteness requires the compression of \(\rho\) to
\(\supp\sigma\) to be positive definite. Conversely, if this compression
is positive definite, so are all the smaller leading compressions
in \eqref{eq:reverse}. In particular, for a pure state \(\sigma=\proj v\),
\[
 \DR(\proj v\|\rho)=-\log\langle v|\rho|v\rangle,
\]
which is finite whenever the overlap is positive.

The two relative entropies satisfy \cite{Grootveld,GMPW}
\begin{equation}\label{eq:reversebounds}
 \tfrac14\norm{\sigma-\rho}^2\le\DR(\sigma\|\rho)\le D(\sigma\|\rho).
\end{equation}
When \(D(\sigma\|\rho)\) is finite, the upper bound is an equality
exactly when \(\sigma\) and \(\rho\) commute.

For an i.i.d.\ input, the Schur--Weyl decomposition \eqref{eq:schur}
expresses the outcome probability for the POVM in \eqref{eq:effects}
as the product of the multiplicity \(m_\lambda\), a highest-weight
matrix coefficient, and the normalization factor \(d_\lambda/N_n\).
The multiplicity supplies the entropy term of the rate in
\eqref{eq:reverse} and satisfies the following bounds \cite[Lemmas~3--4]{Grootveld}, with
\(C_d=d(d+1)/2\):
\begin{equation}\label{eq:dimensions}
 (n+d)^{-C_d}e^{nH(\lambda/n)}\le m_\lambda\le e^{nH(\lambda/n)}.
\end{equation}
To bound the prefactor when summing over all outcomes,
we use \(d_\lambda\le(n+1)^{d(d-1)/2}\). Summing over the
partitions of \(n\) into at most \(d\) parts gives
\begin{equation}\label{eq:G}
 G_n:=\sum_{\lambda\vdash_d n}d_\lambda\le(n+1)^{d^2}.
\end{equation}
The determinant terms of the rate arise from the highest-weight
matrix coefficient. For any positive semidefinite operator \(A\),
this coefficient is
\begin{equation}\label{eq:det}
 \bra{\phi_\lambda}q_\lambda(A)\ket{\phi_\lambda}
 =\prod_{j=1}^d\Delta_j(A)^{\lambda_j-\lambda_{j+1}},
\end{equation}
where \(\lambda_{d+1}=0\). The formula extends to singular \(A\)
by continuity, with the convention \(0^0=1\).

For a set \(A\subseteq\states\) of accepted estimates, the probability
of acceptance involves only the available estimates
\(\widehat\Sigma_n\) defined in \hyperref[not:available]{Subsection~\ref*{sec:typeprobabilities}}.
To identify its exponential rate, we therefore define the
finite-grid minimum
\begin{equation}\label{eq:finite-grid-minimum}
 a_n(A)=\min_{\sigma\in A\cap\widehat\Sigma_n} \DR(\sigma\|\rho),
\end{equation}
with \(a_n(A)=+\infty\) when \(A\cap\widehat\Sigma_n\) is empty.
\phantomsection\label{not:poly}
The bounds below separate this minimum from the entropy correction
and the polynomial prefactors. Define
\begin{equation}\label{eq:prefactor}
 \delta_\lambda=nH(\lambda/n)-\log m_\lambda,\qquad
 L_n=\max\{N_n(n+d)^{C_d},G_n\}.
\end{equation}
By \eqref{eq:dimensions}, \(0\le\delta_\lambda\le C_d\log(n+d)\).
For fixed \(d\), \(L_n\) grows at most polynomially in \(n\) and is
independent of the input state.

\begin{proposition}[Outcome probabilities and large-deviation bounds, adapted from {\cite{Grootveld}}]
\label{prop:grootveld-bounds}
For an i.i.d.\ input \(\rho^{\otimes n}\), the probability of an
outcome \(y=(\lambda,U)\), with \(\delta_\lambda\) as defined in
\eqref{eq:prefactor}, is
\begin{equation}\label{eq:prob}
 w_n(y\mid\rho)
 =\frac{d_\lambda}{N_n}e^{-\delta_\lambda-n\DR(\widehat\rho_{n,y}\|\rho)}.
\end{equation}
Moreover, for any \(A\subseteq\states\), with \(a_n(A)\) and \(L_n\)
defined in \eqref{eq:finite-grid-minimum} and \eqref{eq:prefactor},
respectively, the following bounds hold.
\begin{equation}\label{eq:eventbounds}
 L_n^{-1}e^{-na_n(A)}\le\Prb_\rho\{\widehat\rho_n\in A\}
                  \le L_ne^{-na_n(A)}.
\end{equation}
\end{proposition}

\begin{proof}
The individual outcome probability follows from Grootveld's
calculation \cite[Theorem~1]{Grootveld}. For the POVM in
\eqref{eq:effects}, the trace over \(\mathcal P_\lambda\) gives
\(m_\lambda\), and the trace over \(\mathcal Q_\lambda\) gives
\(\bra{\phi_\lambda}q_\lambda(U^\dagger\rho U)\ket{\phi_\lambda}\).
Multiplying by \(d_\lambda/N_n\) and using \eqref{eq:det},
\eqref{eq:reverse}, and \eqref{eq:prefactor}, we obtain \eqref{eq:prob}.

To prove \eqref{eq:eventbounds}, suppose first that \(a_n(A)<\infty\).
Retaining one outcome attaining the minimum, using \(d_\lambda\ge1\)
and \(0\le\delta_\lambda\le C_d\log(n+d)\), gives the lower bound
with the prefactor in \eqref{eq:prefactor}.
For the upper bound, summing \eqref{eq:prob} over all outcomes in
the event gives
\[
 \Prb_\rho\{\widehat\rho_n\in A\}
 \le e^{-na_n(A)}
 \sum_{\lambda\vdash_d n}\sum_{U\in\mathcal V_n}\frac{d_\lambda}{N_n}
 =G_ne^{-na_n(A)}.
\]
The upper bound follows since \(G_n\le L_n\).
If \(a_n(A)=+\infty\), every outcome in the event has zero
probability by \eqref{eq:prob}, so both bounds hold.
\end{proof}

\subsection{Approximation by available estimates}\label{sec:resolution}

The probability bounds in Proposition~\ref{prop:grootveld-bounds}
involve the minimum over available estimates, not the minimum over
all states in a target set. Under exact acceptance, the target set
may contain no available estimate at all. For instance, a singleton
target consisting of a state with an irrational eigenvalue contains
no available estimate for any \(n\), since the estimated eigenvalues
in \eqref{eq:estimate} are integer multiples of \(1/n\).
A shrinking tolerance allows estimates near a target instead.

To approximate the rate of a target state, trace-norm convergence
suffices when \(\rho\) is faithful, but not in general when \(\rho\)
is singular. At a finite-rate target, continuity holds along
sequences of the same rank as the target (Appendix~\ref{app:continuity}). We therefore
construct estimates that satisfy a uniform trace-norm error bound and
eventually preserve the rank of each fixed target.

\begin{lemma}[Approximation by available estimates]\label{lem:recovery}
There exists a constant \(\kappa_d>0\) depending only on \(d\) such that,
for every sequence of designs with the available sets
\(\widehat\Sigma_n\) defined in Subsection~\ref{sec:typeprobabilities}
and every \(\tau\in\states\), there are estimates
\(\tau_n\in\widehat\Sigma_n\) satisfying
\begin{equation}\label{eq:recovery}
 \norm{\tau_n-\tau}\le \kappa_d/n .
\end{equation}
For each fixed \(\tau\), these estimates can be chosen so that
\(\rank\tau_n=\rank\tau\) for all sufficiently large \(n\).
For every \(\rho\) with \(\DR(\tau\|\rho)<\infty\), they then satisfy
\(\DR(\tau_n\|\rho)\to\DR(\tau\|\rho)\).
\end{lemma}

The proof in Appendix~\ref{app:moment-design} uses the local mass
bound for exact designs (Lemma~\ref{aux:angular}) to approximate
the eigenbasis of \(\tau\) at order \(1/n\). Rounding the eigenvalues
to multiples of \(1/n\) preserves the zero eigenvalues and keeps
the positive eigenvalues positive for sufficiently large \(n\). With the rank fixed, the continuity
result of Proposition~\ref{prop:boundarycontinuity} gives convergence
of the reverse relative entropy whenever the target has finite rate.

For exact acceptance, this lemma provides accepted approximations
to interior points of finite rate. For shrinking neighborhoods,
\eqref{eq:recovery} gives a sufficient radius to include an approximation
to any state in the constraint. Under the conditions in
Subsection~\ref{sec:conditional-limit}, these approximations bound the
limit superior of the minimum rate over accepted estimates by the
minimum over the constraint. Lower semicontinuity gives the corresponding
lower bound on the limit inferior when all limit points of accepted
estimates belong to the constraint.

\section{Conditional limit theorem for fine-grained highest-weight tomography}\label{sec:gibbs}

Subsection~\ref{sec:typeprobabilities} defines both the conditional
distribution of the estimates and the conditional block state.
We first relate these quantities for permutation-invariant inputs.
For i.i.d.\ inputs, we then use the probability bounds and approximation
results of Section~\ref{sec:setup} to establish concentration of the
accepted estimates around the rate minimizers and derive the resulting
conditional limits. Finally, we examine the correlations that remain
after the measurement record is discarded.

\subsection{Local structure of the conditional state}

In the classical setting, conditioning
an i.i.d.\ sample on its empirical distribution \(Q\) yields a
uniform distribution over the corresponding type class. Each
observation then has distribution \(Q\), and the joint distribution
of a small number \(k\) of observations is approximately
\(Q^{\otimes k}\). For fine-grained highest-weight tomography, the
analogous question is whether the estimate \(\widehat\rho_{n,y}\)
in \eqref{eq:estimate} describes the local state after observing
\(y=(\lambda,U)\). Normalizing the projector in \eqref{eq:effects}
gives the \emph{type state}
\begin{equation}\label{eq:types}
 \Omega_y=\frac{\Pi_y}{m_\lambda}.
\end{equation}
The next lemma identifies the output for a permutation-invariant
input and bounds the error in approximating its marginals by tensor
powers of the estimate. We need a bound uniform in \(y\) because
conditioning can give most of the weight to outcomes that were
very unlikely before acceptance.

\begin{lemma}[Local structure of a quantum type]\label{lem:type}
Let \(R_n\) be permutation invariant. For every outcome \(y\) of the
fine-grained instrument, its unnormalized output satisfies
\begin{equation}\label{eq:type-update}
 \sqrt{M_{n,y}}R_n\sqrt{M_{n,y}}=w_n(y;R_n)\Omega_y.
\end{equation}
Whenever \(w_n(y;R_n)>0\), the normalized output is \(\Omega_y\).

The marginal identities and bounds below apply to the type state
\(\Omega_y\) in \eqref{eq:types} for every \(y=(\lambda,U)\) with
\(\lambda\vdash_d n\) and \(U\in\mathcal U(d)\), even if \(U\) is absent
from the design. For \(1\le k\le n\), we have
\begin{equation}\label{eq:typeidentities}
 \Omega_y^{(1)}=\widehat\rho_{n,y},\qquad
 \norm{\Omega_y^{(k)}-\widehat\rho_{n,y}^{\otimes k}}\le K_d k/n,
 \qquad K_d=4\sum_{h=1}^d h^2+\sqrt{2(d-1)}.
\end{equation}
The bound is uniform even when the estimate has zero or repeated
eigenvalues.
\end{lemma}

\begin{proof}[Proof sketch]
The full proof appears in Appendix~\ref{app:type-linear-bound}.

\proofstep{1}{Identify the output state}
For a permutation-invariant input, the Schur--Weyl decomposition takes
the form
\[
 R_n=\bigoplus_\lambda
 \frac{I_{\mathcal P_\lambda}}{m_\lambda}\otimes X_\lambda,
\]
where \(X_\lambda\ge0\) and \(\sum_\lambda\Tr X_\lambda=1\).
For an outcome \(y=(\lambda,U)\), the measurement projects the
representation factor onto the highest-weight ray specified by \(U\)
and leaves the multiplicity factor maximally mixed. Whenever the
outcome has positive probability, the normalized post-measurement
state is therefore \(\Omega_y\), independently of the input.

\proofstep{2}{Compute the one-site state}
For \(U=I\), the type state is the permutation average of a product of antisymmetric states,
one for each column of the Young diagram of \(\lambda\). A column of
height \(j\) contributes \(j\) systems, each with marginal \(P_j/j\),
where \(P_j\) projects onto the first \(j\) reference basis vectors.
Since there are \(\lambda_j-\lambda_{j+1}\) such columns, we~obtain
\[
 \Omega_{(\lambda,I)}^{(1)}
 =\frac1n\sum_{j=1}^d(\lambda_j-\lambda_{j+1})P_j
 =\diag(\lambda/n),
 \qquad \lambda_{d+1}=0.
\]
Indeed, the \(i\)th diagonal entry of the sum before division by \(n\)
is \(\sum_{j=i}^d(\lambda_j-\lambda_{j+1})=\lambda_i\).
Rotating by \(U\) gives \(\Omega_y^{(1)}=\widehat\rho_{n,y}\).

\proofstep{3}{Estimate the block error}
In the permutation average, the first \(k\) sites are drawn without
replacement. We first condition on the column height of each drawn
site. Within each group of columns of equal height, replacing the
joint state of the drawn sites by the product of their marginals
costs at most a constant depending on \(d\) times the fraction of
the group drawn. The expected fraction is \(k/n\) for each nonempty
group.

We next replace the sampled heights by independent draws with the
same marginal distribution. For \(k\le n/2\), the relative entropy
of the joint law of the heights with respect to this product law is
at most \((d-1)k^2/n^2\). Pinsker's inequality and contractivity under the channel that prepares the one-site state for each height bound the
additional trace-norm error by \(\sqrt{2(d-1)}\,k/n\).
Independent draws give the tensor power of the state in Step~2.
Combining the two errors yields \eqref{eq:typeidentities} for
\(k\le n/2\). For larger blocks the trace-norm bound of two suffices.
\end{proof}

If we keep only the acceptance decision, we must average the output
states with the conditional probabilities of the outcomes. Assigning
these same probabilities to the estimates gives the conditional law
\(\nu_n\), even when several outcomes yield the same estimate.

\begin{proposition}[Conditional reconstruction]\label{prop:bridge}
Let \(R_n\) be permutation invariant and let the fine-grained instrument
have any set of accepted outcomes with \(p_n>0\). For the law \(\nu_n\)
and block state \(\omega_n^{(k)}\) defined in
\eqref{eq:tomographic-conditioned-quantities}, the following relations
hold for \(1\le k\le n\), with \(K_d\) as in \eqref{eq:typeidentities}.
\begin{align}
 \omega_n^{(1)}&=\int\sigma\,\nu_n(\dd\sigma),\label{eq:onebridge}\\
 \left\|\omega_n^{(k)}-\int\sigma^{\otimes k}\nu_n(\dd\sigma)\right\|_1
 &\le K_d\frac{k}{n}.\label{eq:bridge}
\end{align}
In particular, the approximation error vanishes uniformly for \(k=o(n)\).
\end{proposition}
\begin{proof}
By Lemma~\ref{lem:type}, the conditional state is~given~by
\begin{equation}\label{eq:type-mixture}
 \omega_n^{(k)}=\sum_{y\in Y_n^{\mathrm{acc}}}
 \frac{w_n(y;R_n)}{p_n}\Omega_y^{(k)}.
\end{equation}
The weights sum to one, however small \(p_n\) is. Averaging the
one-site identity in \eqref{eq:typeidentities} gives
\eqref{eq:onebridge}. For \eqref{eq:bridge}, convexity of the trace
norm and the uniform bound in \eqref{eq:typeidentities} give
\[
 \left\|\omega_n^{(k)}-\int\sigma^{\otimes k}\nu_n(\dd\sigma)\right\|_1
 \le\sum_{y\in Y_n^{\mathrm{acc}}}\frac{w_n(y;R_n)}{p_n}
 \norm{\Omega_y^{(k)}-\widehat\rho_{n,y}^{\otimes k}}
 \le K_d\frac{k}{n}.\qedhere
\]
\end{proof}

Sharper finite-sample bounds for Lemma~\ref{lem:type} and
Proposition~\ref{prop:bridge} are given in Appendix~\ref{app:block-entropy}.

\subsection{The conditional limit theorem}\label{sec:conditional-limit}

For fixed \(k\), the error in \eqref{eq:bridge} tends to zero.
It remains to determine how the estimates are distributed
conditional on acceptance. For an i.i.d.\ input \(\rho^{\otimes n}\),
the probability bounds in \eqref{eq:eventbounds} depend on the
minimum rate \(a_n(A)\) over the available estimates in a set \(A\),
as defined in \eqref{eq:finite-grid-minimum}. We seek conditions
under which the accepted estimates concentrate around the minimizers
over the target set. We then characterize the possible limits of
the conditional block state.

Let \(\mathcal C\subseteq\states\) be nonempty and closed. We assume
that the minimum rate is finite and write
\phantomsection\label{not:minimum}%
\[
 a=\min_{\sigma\in\mathcal C}\DR(\sigma\|\rho)<\infty,\qquad
 \mathcal M=\argmin_{\sigma\in\mathcal C}\DR(\sigma\|\rho).
\]
Lower semicontinuity of \(\DR(\cdot\|\rho)\)
(Proposition~\ref{prop:boundarycontinuity}) and compactness of
\(\mathcal C\) ensure that \(\mathcal M\) is nonempty and compact.

Under \emph{exact acceptance}, the sample is retained when
\(\widehat\rho_n\in\mathcal C\). For any interior point of finite
rate, Lemma~\ref{lem:recovery} gives estimates that eventually lie
in \(\mathcal C\) and whose rates approach that of the point.
To obtain accepted estimates with rates arbitrarily close to \(a\),
it therefore suffices to assume
\begin{equation}\label{eq:interior-rate}
 \inf_{\sigma\in\operatorname{int}\mathcal C}\DR(\sigma\|\rho)=a,
\end{equation}
where the interior is taken in \(\states\). A bound on an estimated
expectation value can satisfy \eqref{eq:interior-rate} even when
every minimizer lies on the boundary, as in Section~\ref{sec:qubit}.

When \(\mathcal C\) has empty interior, as can occur for equality
constraints, the lower bound in Grootveld's quantum Sanov
theorem~\cite[Theorem~2]{Grootveld} is vacuous. The set \(\mathcal C\)
may contain no available estimate at any sample size. Even if
\(p_n>0\) for every \(n\), the minimum rate \(a_n(\mathcal C)\) in \eqref{eq:finite-grid-minimum}
among the accepted estimates may fail to converge to \(a\).

To allow estimates close to a minimizer, we also consider
\emph{shrinking neighborhoods} of \(\mathcal C\). Under this rule
we accept the sample when the estimate is sufficiently close to
\(\mathcal C\) in trace norm. The acceptance condition and the
requirements on the tolerance are
\begin{equation}\label{eq:tubes}
 \dist_1(\widehat\rho_n,\mathcal C)\le\epsilon_n,
 \qquad \epsilon_n\to0,\qquad \epsilon_n\ge \kappa_d/n
 \quad\text{eventually}.
\end{equation}
Here \(\dist_1(\sigma,\mathcal C)=\inf_{\tau\in\mathcal C}\norm{\sigma-\tau}\)
and \(\kappa_d\) is the constant in Lemma~\ref{lem:recovery}.
The lower bound on \(\epsilon_n\) admits the estimates supplied by
that lemma for any minimizer, while the vanishing tolerance ensures
that all limit points of accepted estimates belong to \(\mathcal C\).

For either rule, we obtain the convergence
\begin{equation}\label{eq:tomographic-success-exponent}
 -\frac1n\log p_n\longrightarrow
 a=\min_{\sigma\in\mathcal C}\DR(\sigma\|\rho).
\end{equation}
For exact acceptance this follows from the quantum Sanov theorem
under \eqref{eq:interior-rate}. For shrinking neighborhoods we
derive it below from \eqref{eq:eventbounds} and
Lemma~\ref{lem:recovery}. To determine the conditional state, we
also need to know how much of the acceptance probability comes
from estimates far from \(\mathcal M\).

\begin{theorem}[Conditional limit theorem for the fine-grained instrument]\label{thm:gibbs}
Let \(\rho\in\states\) and let \(\mathcal C\subseteq\states\) be
nonempty and closed. Let \(a<\infty\) and \(\mathcal M\) denote the
minimum and the set of minimizers of \(\DR(\cdot\|\rho)\) over
\(\mathcal C\), respectively. Suppose that the fine-grained instrument
is applied to \(\rho^{\otimes n}\) with either exact acceptance under
\eqref{eq:interior-rate} or shrinking neighborhoods as in
\eqref{eq:tubes}. Define \(p_n,\nu_n,\omega_n^{(k)}\) as in
\eqref{eq:tomographic-conditioned-quantities}. Then \(p_n>0\)
for all sufficiently large \(n\), and \eqref{eq:tomographic-success-exponent} holds.
Conditional on acceptance, the estimated state concentrates exponentially
around \(\mathcal M\). For every \(\delta>0\), there exists \(c_\delta>0\)
such that the following bound holds for all sufficiently large \(n\).
\begin{equation}\label{eq:tomographic-concentration}
 \Prb_\rho\!\left\{\dist_1(\widehat\rho_n,\mathcal M)\ge\delta
 \,\middle|\,\text{accept}\right\}\le e^{-nc_\delta}.
\end{equation}
Moreover, the following statements hold for every fixed \(k\ge1\).
\begin{enumerate}
\item\label{item:tomographic-unique}\emph{Unique minimizer.}
If \(\mathcal M=\{\sigma_*\}\), we have the convergence
\begin{equation}\label{eq:tomographic-state-limit}
 \norm{\omega_n^{(k)}-\sigma_*^{\otimes k}}\longrightarrow0.
\end{equation}
\item\label{item:tomographic-mixture}\emph{General minimizing set.}
There is at least one subsequence along which \(\nu_n\) converges
weakly. Whenever \(\nu_{n_j}\) converges weakly to \(\nu\), the limit
satisfies \(\nu(\mathcal M)=1\), and the convergence
\begin{equation}\label{eq:mixturelimit}
 \omega_{n_j}^{(k)}
 \longrightarrow\int_{\mathcal M}\sigma^{\otimes k}\nu(\dd\sigma)
\end{equation}
holds in trace norm.
\end{enumerate}
\end{theorem}

Thus a unique minimizer determines the limiting state of every
fixed block. With several minimizers, the exponent in
\eqref{eq:tomographic-success-exponent} gives no relative weights
within \(\mathcal M\). In \eqref{eq:mixturelimit} these weights come
from the limiting law of the accepted estimates along the chosen
subsequence.
The example following Theorem~\ref{thm:phase-bias} shows why
\eqref{eq:mixturelimit}
is stated along subsequences. Even under exact acceptance with
\eqref{eq:interior-rate}, different subsequences can give different
one-site limits.

In applications, an experiment may impose a separate tolerance on
each of several estimated expectation values, as in
Subsection~\ref{sec:growing-moments}. Such an acceptance rule need
not define a trace-norm neighborhood. To extend the conditional limit
theorem to this setting, we identify two properties shared by the
preceding acceptance rules. Every limit point of accepted estimates should belong
to the target set, and at least one sequence of accepted estimates
should have rates approaching \(a\).

\phantomsection\label{not:acceptance}%
For a fixed target constraint \(\mathcal C\), let
\(\mathcal C_n\subseteq\states\) be the acceptance set at sample
size \(n\). We retain the sample if \(\widehat\rho_n\in\mathcal C_n\).

We call a sequence of acceptance sets \((\mathcal C_n)_{n\ge1}\)
\emph{admissible} for \(\rho\) and \(\mathcal C\) if it satisfies the
following two conditions.
\begin{subequations}\label{eq:general-acceptance-conditions}
\begin{enumerate}
\item \emph{Asymptotic feasibility.} For every \(\delta>0\), the following
inclusion holds for all sufficiently large \(n\).
\begin{equation}\label{eq:acceptance-set-containment}
 \mathcal C_n\cap\widehat\Sigma_n
 \subseteq\{\sigma\in\states:\dist_1(\sigma,\mathcal C)\le\delta\}.
\end{equation}
\item \emph{Rate recovery.} For all sufficiently large \(n\), we can
choose \(\tau_n\in\mathcal C_n\cap\widehat\Sigma_n\) so that the
following convergence holds.
\begin{equation}\label{eq:rate-recovery}
 \DR(\tau_n\|\rho)\longrightarrow a.
\end{equation}
\end{enumerate}
\end{subequations}

Asymptotic feasibility constrains every accepted estimate, whereas
rate recovery requires only one sequence even if there are several
minimizers. We establish that these two conditions suffice for the
conclusions of Theorem~\ref{thm:gibbs}. For a unique minimizer under asymptotic
feasibility, we also determine when the fixed-block product limit
implies rate recovery.

\begin{theorem}[General acceptance rules and converse]\label{thm:general}
Let \(\rho\in\states\) and let \(\mathcal C\subseteq\states\) be a
nonempty closed constraint with finite minimum
\[
 a=\min_{\sigma\in\mathcal C}\DR(\sigma\|\rho).
\]
Denote the set of minimizers by \(\mathcal M\). Suppose that the
fine-grained instrument is applied to \(\rho^{\otimes n}\) with an
asymptotically feasible sequence of acceptance sets
\((\mathcal C_n)_{n\ge1}\).

\noindent\textbf{(a) Conditional limits.} If rate recovery also holds,
the rule is admissible and all conclusions of Theorem~\ref{thm:gibbs}
hold, including \eqref{eq:tomographic-success-exponent}.

\noindent\textbf{(b) Converse.} Suppose that \(\rho\) is faithful,
that \(\mathcal M=\{\sigma_*\}\), and that \(p_n>0\) for all
sufficiently large \(n\). Then the following statements are equivalent.
\begin{enumerate}
\renewcommand{\labelenumi}{(\roman{enumi})}
\item The acceptance rule satisfies rate recovery.
\item The conditional distribution \(\nu_n\) of the estimated state
converges weakly to the point mass at \(\sigma_*\).
\item For every fixed \(k\ge1\), we have the convergence
\[
 \norm{\omega_n^{(k)}-\sigma_*^{\otimes k}}\longrightarrow0.
\]
\end{enumerate}
Moreover, convergence in (iii) for \(k=2\) implies convergence for
every fixed \(k\ge1\).
\end{theorem}

The two-site criterion in part~(b) reflects a distinction in
Proposition~\ref{prop:bridge}. The one-site state gives the mean of
the accepted estimates. By \eqref{eq:bridge}, the two-site
state also determines their second moments up to an error of
order \(1/n\). Together these moments tell us whether the estimates
concentrate at \(\sigma_*\).

\begin{proof}[Proof of Theorems~\ref{thm:gibbs} and~\ref{thm:general}]
We first prove Theorem~\ref{thm:general}(a) for any admissible rule,
so that both rules in Theorem~\ref{thm:gibbs} can be treated together.
A gap between the minimum rate over all accepted estimates and the
minimum away from \(\mathcal M\) yields exponential concentration.
Proposition~\ref{prop:bridge} then gives the fixed-block limits.
After verifying admissibility for the two rules, we use the two-site
state to prove the converse.

\proofstep{1}{Identify the acceptance exponent}
The minimum rate over all accepted estimates controls the denominator
in the conditional law.
By compactness of \(\states\) and closedness of \(\mathcal C\),
\eqref{eq:acceptance-set-containment} is equivalent to requiring
that every limit point of accepted estimates belong to \(\mathcal C\).
Indeed, a violation for some \(\delta>0\) would give a subsequence
converging to a state at distance at least \(\delta\) from \(\mathcal C\).
Applying Lemma~\ref{lem:compact-rate} to the finite sets
\(\mathcal C_n\cap\widehat\Sigma_n\) therefore gives
\(\liminf_n a_n(\mathcal C_n)\ge a\). Under rate recovery,
\(a_n(\mathcal C_n)\le\DR(\tau_n\|\rho)\) for the estimates in
\eqref{eq:rate-recovery}. These bounds give the convergence
\begin{equation}\label{eq:acceptance-rate-limit}
 a_n(\mathcal C_n)\longrightarrow a.
\end{equation}
Conversely, \eqref{eq:acceptance-rate-limit} gives rate recovery by choosing
an accepted estimate of minimum rate for each sufficiently large
\(n\). By \eqref{eq:eventbounds}, \(p_n>0\) precisely when
\(a_n(\mathcal C_n)<\infty\), in which case the polynomial growth of \(L_n\) defined in \eqref{eq:prefactor} gives the convergence
\[
 \left|-\frac1n\log p_n-a_n(\mathcal C_n)\right|
 \le\frac{\log L_n}{n}\longrightarrow0.
\]
Thus \eqref{eq:acceptance-rate-limit} is equivalent to eventual positivity of \(p_n\) and convergence of the acceptance exponent to \(a\).

\proofstep{2}{Prove concentration on the minimizing set}
For any \(B\subseteq\states\), we use the upper bound in
\eqref{eq:eventbounds} for acceptance in \(B\) and the lower bound
for acceptance overall. The resulting estimate is
\begin{equation}\label{eq:conditionalbound}
 \nu_n(B)=
 \frac{\Prb_\rho\{\widehat\rho_n\in\mathcal C_n\cap B\}}
{\Prb_\rho\{\widehat\rho_n\in\mathcal C_n\}}
 \le\min\{1,L_n^2
 e^{-n[a_n(\mathcal C_n\cap B)-a_n(\mathcal C_n)]}\}.
\end{equation}
For \(\delta>0\), let \(B_\delta=\{\sigma\in\states:
\dist_1(\sigma,\mathcal M)\ge\delta\}\).
Applying Lemma~\ref{lem:compact-rate} to
\(\mathcal C_n\cap\widehat\Sigma_n\) with the open neighborhood
\(\states\setminus B_\delta\) of \(\mathcal M\) gives \(g_\delta>0\)
such that
\[
 a_n(\mathcal C_n\cap B_\delta)-a_n(\mathcal C_n)\ge g_\delta
\]
for all sufficiently large \(n\). The probability in
\eqref{eq:tomographic-concentration} is \(\nu_n(B_\delta)\).
Since \(L_n\) grows at most polynomially in \(n\),
\eqref{eq:conditionalbound} gives the claim with \(c_\delta=g_\delta/2\).

\proofstep{3}{Determine the fixed-block limits}
We first bound the error in replacing the mixture of tensor powers
in \eqref{eq:bridge} by a single product state \(\tau^{\otimes k}\)
when \(\nu_n\) concentrates near \(\tau\).
For any \(\sigma,\tau\in\states\), a telescoping sum gives
\[
 \norm{\sigma^{\otimes k}-\tau^{\otimes k}}\le k\norm{\sigma-\tau}.
\]
For \(\epsilon>0\), applying this bound when \(\norm{\sigma-\tau}<\epsilon\)
and the trivial bound of two otherwise, we obtain from \eqref{eq:bridge}
\begin{equation}\label{eq:quantbridge}
 \norm{\omega_n^{(k)}-\tau^{\otimes k}}
 \le K_d\frac{k}{n}+k\epsilon+2\nu_n\{\sigma:\norm{\sigma-\tau}\ge\epsilon\}.
\end{equation}
Here \(K_d\) is the constant in \eqref{eq:typeidentities}.
When \(\mathcal M=\{\sigma_*\}\), taking \(\tau=\sigma_*\) in
\eqref{eq:quantbridge} and using \eqref{eq:tomographic-concentration}
bounds the last term by
\(2e^{-nc_\epsilon}\) for all sufficiently large \(n\). For fixed \(k\),
letting \(n\to\infty\) and then \(\epsilon\downarrow0\) proves
\eqref{eq:tomographic-state-limit}.

For a general minimizing set, concentration alone need not select a
single state. Since \(\states\) is compact, the space of probability
measures on it is weakly compact. Choose any weakly convergent
subsequence \(\nu_{n_j}\) with limit \(\nu\). For every \(\epsilon>0\),
\eqref{eq:tomographic-concentration} gives the convergence
\[
 \nu_{n_j}\{\sigma:\dist_1(\sigma,\mathcal M)>\epsilon\}
 \longrightarrow0.
\]
Since this set is open, the Portmanteau theorem implies that it has
zero \(\nu\)-measure. Letting \(\epsilon\downarrow0\) yields
\(\nu(\mathcal M)=1\).

For fixed \(k\), the map \(\sigma\mapsto\sigma^{\otimes k}\) is
continuous and takes values in a finite-dimensional space. Hence
weak convergence of the measures implies the convergence
\[
 \int\sigma^{\otimes k}\nu_{n_j}(\dd\sigma)
 \longrightarrow\int_{\mathcal M}\sigma^{\otimes k}\nu(\dd\sigma)
\]
in trace norm. Together with \eqref{eq:bridge}, this proves
\eqref{eq:mixturelimit}.

\proofstep{4}{Verify admissibility for the two specific rules}
This proves Theorem~\ref{thm:general}(a). To deduce
Theorem~\ref{thm:gibbs}, it remains to check the two conditions
for each rule. Both rules are asymptotically feasible
since \(\mathcal C\) is closed and the distance of each accepted
estimate from \(\mathcal C\) is either zero or bounded by
\(\epsilon_n\to0\). For shrinking neighborhoods,
Lemma~\ref{lem:recovery} gives, for any \(\tau\in\mathcal M\),
estimates \(\tau_n\) whose rates converge to \(a\). These estimates
are eventually accepted since
\(\dist_1(\tau_n,\mathcal C)\le\norm{\tau_n-\tau}\le \kappa_d/n\le\epsilon_n\).

For exact acceptance under \eqref{eq:interior-rate}, let \(\eta>0\).
There is a state \(\tau\in\operatorname{int}\mathcal C\) with
\(\DR(\tau\|\rho)<a+\eta\). The estimates approximating \(\tau\)
in Lemma~\ref{lem:recovery} eventually belong to \(\mathcal C\)
and have rate below \(a+\eta\). Since every estimate in
\(\mathcal C\) has rate at least \(a\), we have
\(a\le a_n(\mathcal C)<a+\eta\) eventually for each \(\eta>0\).
Step~1 now gives rate recovery.

\proofstep{5}{Prove the converse}
We conclude with the proof of part (b) of Theorem~\ref{thm:general}.
Suppose that \(\rho\) is faithful, \(\mathcal M=\{\sigma_*\}\), and
\(p_n>0\) eventually. Under (i), part (a) gives
\eqref{eq:tomographic-concentration}, which implies (ii).
Weak convergence in (ii) and \eqref{eq:bridge} give (iii).

To recover (ii), assume only that
\(\norm{\omega_n^{(2)}-\sigma_*^{\otimes 2}}\to0\).
To bound the mean squared distance from \(\sigma_*\), we need
the average purity of the estimates. This is accessible through
the swap operator \(F\) on two systems.
Since \(\Tr[F(\sigma\otimes\sigma)]=\Tr\sigma^2\) and
\(\|F\|_\infty=1\), Proposition~\ref{prop:bridge} gives
\[
 \int\|\sigma-\sigma_*\|_{\mathrm{HS}}^2\,\nu_n(\dd\sigma)
 =\Tr[F\omega_n^{(2)}]-2\Tr[\sigma_*\omega_n^{(1)}]
    +\Tr\sigma_*^2+O_d(1/n),
\]
where \(\|\cdot\|_{\mathrm{HS}}\) denotes the Hilbert--Schmidt norm.
By contractivity of the partial trace, convergence of the two-site
marginal to \(\sigma_*^{\otimes 2}\) implies convergence of the one-site
marginal to \(\sigma_*\). The right-hand side therefore
tends to zero. Since \(\norm{X}\le\sqrt d\,\|X\|_{\mathrm{HS}}\),
Markov's inequality gives (ii), hence (iii) for every fixed \(k\ge1\).

Finally, under (ii), every open ball about \(\sigma_*\) eventually
has positive \(\nu_n\)-measure. Choosing a closest accepted estimate
in the support of \(\nu_n\) at each such \(n\) thus gives
\(\tau_n\to\sigma_*\). Faithfulness of \(\rho\) gives continuity of
\(\DR(\cdot\|\rho)\), so \(\DR(\tau_n\|\rho)\to\DR(\sigma_*\|\rho)\).
This proves (i).
\end{proof}

Exact acceptance can fail to recover the rate even if \(p_n>0\)
for every \(n\). We construct an equality constraint with just one
available feasible estimate, different from the unique minimizer. Take the qubit source \(\rho=I/2\). Left translation
preserves the design property, so we may include the identity in
each design. The partition \((n,0)\) then gives \(\tau=\proj0\) for every
\(n\). We can choose a traceless observable \(A\) with eigenvalues
\(\pm1\) such that \(0<a_0:=\Tr(A\tau)<1\) and no other available
estimate has expectation \(a_0\). Indeed, for each
\(\sigma\ne\tau\) in \(\bigcup_n\widehat\Sigma_n\), the directions
of \(A\) satisfying \(\Tr[A(\sigma-\tau)]=0\) form a great circle
on the Bloch sphere. The countable union of these circles has
surface measure zero.

For the constraint \(\Tr(A\sigma)=a_0\), the unique minimizer of
\(\DR(\sigma\|I/2)=\log 2-S(\sigma)\) is
\(\sigma_*=(I+a_0A)/2\). The constraint fixes the component of the
Bloch vector along the axis of \(A\) at \(a_0\). Since qubit entropy
decreases strictly with the length of the Bloch vector, it is maximal
when the perpendicular component vanishes. Only \(\tau\) is available
on this plane, so exact acceptance gives \(\nu_n=\delta_\tau\) and hence
\(\omega_n^{(1)}=\tau\) by \eqref{eq:onebridge}. The acceptance
exponent is \(\log 2\) by \eqref{eq:eventbounds}, strictly larger
than \(\log 2-S(\sigma_*)\).

We can recover the minimum rate by allowing a vanishing error in
the expectation value itself.
Suppose we accept when \(\lvert\Tr(A\widehat\rho_n)-a_0\rvert\le\epsilon_n\),
where \(\epsilon_n\to0\) and \(\epsilon_n\ge\kappa_2/n\) eventually.
Every limit point of accepted estimates satisfies the equality.
By Lemma~\ref{lem:recovery}, there are estimates \(\widetilde\sigma_n\)
approaching \(\sigma_*\) whose rates converge to the minimum.
Since \(\|A\|_\infty=1\), the bound in \eqref{eq:recovery} gives
\[
 \lvert\Tr(A\widetilde\sigma_n)-a_0\rvert
 \le \norm{\widetilde\sigma_n-\sigma_*}\le\kappa_2/n .
\]
Thus these estimates are eventually accepted, establishing rate recovery.
By Theorem~\ref{thm:general}(a), the acceptance exponent is now
\(\log 2-S(\sigma_*)\), and the one-site conditional state converges
to \((I+a_0A)/2\).

For ease of reference, Table~\ref{tab:notation} summarizes the main
notation used throughout the paper.

\begin{table}[!tb]
\centering
\setlength{\abovecaptionskip}{10pt}
\setlength{\belowcaptionskip}{6pt}
\captionof{table}{Summary of the main notation}\label{tab:notation}
\small
\setlength{\tabcolsep}{6pt}
\renewcommand{\arraystretch}{1.36}
\renewcommand{\tabularxcolumn}[1]{m{#1}}
\newcommand{\notationeq}[1]{\hyperref[#1]{Eq.~(\ref*{#1})}}
\newcommand{\notationsec}[2]{\hyperref[#1]{Subsec.~\ref*{#2}}}
\begin{tabularx}{\linewidth}{|c|>{\raggedright\arraybackslash}X|c|}
\hline
Symbol & Description & Reference \\ \hline
\(y=(\lambda,U)\) & Measurement outcome consisting of a partition and a unitary
 & \notationsec{not:outcome}{sec:typeprobabilities} \\ \hline
\(\widehat\rho_{n,y}\) & Estimated state \(U\diag(\lambda/n)U^\dagger\) associated with \(y\)
 & \notationeq{eq:estimate} \\ \hline
\(\widehat\rho_n\) & Random estimated state
 & \notationsec{not:estimate}{sec:typeprobabilities} \\ \hline
\(\widehat\Sigma_n\) & Set of available estimates
 & \notationsec{not:available}{sec:typeprobabilities} \\ \hline
\(Y_n^{\mathrm{acc}}\) & Set of accepted measurement outcomes
 & \notationsec{not:constraint}{sec:typeprobabilities} \\ \hline
\(\mathcal C\) & Target constraint set
 & \notationsec{not:constraint}{sec:typeprobabilities} \\ \hline
\(\mathcal C_n\) & Acceptance set at sample size \(n\) for the target \(\mathcal C\)
 & \notationsec{not:acceptance}{sec:conditional-limit} \\ \hline
\(p_n\) & Acceptance probability \(\sum_{y\in Y_n^{\mathrm{acc}}}w_n(y;R_n)\)
 & \notationeq{eq:tomographic-conditioned-quantities} \\ \hline
\(\nu_n\) & Conditional distribution of \(\widehat\rho_n\) given acceptance
 & \notationeq{eq:tomographic-conditioned-quantities} \\ \hline
\(\Omega_y\) & Type state \(\Pi_y/m_\lambda\) associated with \(y\)
 & \notationeq{eq:types} \\ \hline
\(\omega_n^{(k)}\) & Conditional state of the first \(k\) systems given acceptance
 & \notationeq{eq:tomographic-conditioned-quantities} \\ \hline
\(\DR(\sigma\|\rho)\) & Reverse relative entropy
 & \notationeq{eq:reverse} \\ \hline
\(a_n(A)\) & Minimum rate \(\min\nolimits_{\sigma\in A\cap\widehat\Sigma_n}\DR(\sigma\|\rho)\)
 & \notationeq{eq:finite-grid-minimum} \\ \hline
\(a\) & Minimum rate \(\min\nolimits_{\sigma\in\mathcal C}\DR(\sigma\|\rho)\)
 & \notationsec{not:minimum}{sec:conditional-limit} \\ \hline
\(\mathcal M\) & Set of minimizers \(\argmin\nolimits_{\sigma\in\mathcal C}\DR(\sigma\|\rho)\)
 & \notationsec{not:minimum}{sec:conditional-limit} \\ \hline
\(\sigma_*\) & Unique minimizer over the target set \(\mathcal C\), when it exists
 & \notationsec{item:tomographic-unique}{sec:conditional-limit} \\ \hline
\(\Gamma_n(A)\) & Covariance of outcomes of the same observable on two sites
 & \notationeq{eq:covariance} \\ \hline
\(I_n\) & Mutual information of two sites
 & \notationeq{eq:pairinfo} \\ \hline
\(T_n\) & Total correlation per system
 & \notationeq{eq:total-per-site} \\ \hline
\(\sigma_{*,n}\) & Unique minimizer over the acceptance set \(\mathcal C_n\) under the
 regularity assumptions of Subsection~\ref*{sec:growing-moments}
 & \notationsec{thm:polyhedral-moments}{sec:growing-moments} \\ \hline
\end{tabularx}
\end{table}

\subsection{Correlations in permutation-invariant states and conditional states}
\label{sec:conditional-correlations}

\subsubsection{Local and total correlations in permutation-invariant states}
\label{sec:local-total}

Theorem~\ref{thm:gibbs} describes the possible fixed-block limits
of the accepted sample. In the mixture \eqref{eq:mixturelimit},
variation of the state across the ensemble can introduce correlations
between the systems. We study two aspects of these asymptotic
correlations: their detection through two-site quantities and the
determination of the total correlation per system in the entire sample
from fixed-block limits.

Permutation invariance alone suffices for this analysis. The conditional
state has this symmetry by \eqref{eq:type-mixture}.
Consider any sequence of permutation-invariant states \(\xi_n\) on
\((\mathbb C^d)^{\otimes n}\), with \(d\) fixed and finite. Write
\(\xi_n^{(k)}\) for the marginal on the first \(k\) systems.
We impose no consistency condition between \(\xi_n\) and \(\xi_{n+1}\).

For \(n\ge2\), measuring the same Hermitian observable \(A\) separately
on two distinct systems gives outcomes with covariance
\begin{equation}\label{eq:covariance}
 \Gamma_n(A):=\Tr[(A\otimes A)\xi_n^{(2)}]
                  -\bigl(\Tr[A\xi_n^{(1)}]\bigr)^2.
\end{equation}
For an accepted sample, these are additional measurements on the
conditional state after the tomography record has been discarded.
A particular \(A\) may fail to detect correlations. Let \(A_1,A_2\)
denote the two systems. We quantify their correlations
by the quantum mutual information
\begin{equation}\label{eq:pairinfo}
 I_n:=I(A_1:A_2)_{\xi_n}
   =D\bigl(\xi_n^{(2)}\big\|(\xi_n^{(1)})^{\otimes2}\bigr).
\end{equation}
It vanishes precisely when the two systems \(A_1,A_2\) are independent.

To quantify correlations among all \(n\) systems, recall that the
\emph{total correlation} of any state \(\zeta\) of \(A_1,\ldots,A_n\) is
\[
 \begin{aligned}
 C(A_1:\cdots:A_n)_\zeta
 &:=D\biggl(\zeta\,\bigg\|\,\bigotimes_{i=1}^n\zeta_{A_i}\biggr)
 =\sum_{i=1}^n S(\zeta_{A_i})-S(\zeta)\\
 &=\sum_{i=2}^n I(A_i:A_1\cdots A_{i-1})_\zeta .
 \end{aligned}
\]
The last equality follows by cancellation of the successive block
entropies. Thus the total correlation reduces to mutual information for
\(n=2\), and each additional system contributes its mutual information
with the preceding ones. For \(\xi_n\), we use the total correlation
\emph{per system}, which satisfies
\begin{equation}\label{eq:total-per-site}
 T_n:=\frac1n C(A_1:\cdots:A_n)_{\xi_n}
 =S(\xi_n^{(1)})-\frac1n S(\xi_n)
 =\min_{\tau\in\states}\frac1n D(\xi_n\|\tau^{\otimes n}).
\end{equation}
The minimum in \eqref{eq:total-per-site} follows from the identity
below, which separates the correlation from the deviation of the
one-site marginal from a prescribed reference \(\tau\in\states\). Expanding
the relative entropy using permutation invariance gives
\begin{equation}\label{eq:entropy-projection}
 \frac1n D(\xi_n\|\tau^{\otimes n})
 =T_n+D(\xi_n^{(1)}\|\tau).
\end{equation}
Both sides are infinite if the support of \(\tau\) fails to contain
that of \(\xi_n^{(1)}\). Otherwise the identity holds on the tensor
power of the support of \(\tau\), which contains the support of
\(\xi_n\) since the sum of the
one-site projections onto \(\ker\tau\) has zero expectation.

The two-site marginal determines \(\Gamma_n(A)\) and \(I_n\).
To compute \(T_n\), we must also determine the entropy per system
of the full sample from the fixed-block limits. The following
proposition establishes this entropy limit and uses it to derive
the limits of the total correlation and relative entropy per system.

\begin{proposition}[Correlations from a local limit]\label{prop:local-density}
Let \(\xi_n\) be permutation invariant with fixed finite local dimension
\(d\). Suppose that along a common subsequence \(n_j\) the convergence
\begin{equation}\label{eq:hierarchy}
 \xi_{n_j}^{(k)}\longrightarrow
 \gamma^{(k)}:=\int_{\states}\sigma^{\otimes k}\,\nu(\dd\sigma)
\end{equation}
holds in trace norm for every fixed \(k\ge1\), where \(\nu\) is a
probability measure on \(\states\). Set
\(\bar\sigma_\nu=\int\sigma\,\nu(\dd\sigma)\).
With \(\Gamma_n(A)\) and \(T_n\) defined in \eqref{eq:covariance}
and \eqref{eq:total-per-site}, respectively, the following limits
hold for every Hermitian one-site observable \(A\) and every fixed
faithful one-site state \(\tau\).
\begin{align}
 \lim_{j\to\infty}\Gamma_{n_j}(A)
 &=\operatorname{Var}_\nu\bigl(\Tr[A\sigma]\bigr),
 \label{eq:two-site-variance}\\
 \lim_{j\to\infty}\frac{S(\xi_{n_j})}{n_j}
 &=\int S(\sigma)\,\nu(\dd\sigma),
 \label{eq:general-density}\\
 \lim_{j\to\infty}T_{n_j}
 &=S(\bar\sigma_\nu)-\int S(\sigma)\,\nu(\dd\sigma)
 =:\chi(\nu),\label{eq:correlation-density}\\
 \lim_{j\to\infty}\frac1{n_j}D(\xi_{n_j}\|\tau^{\otimes n_j})
 &=\int D(\sigma\|\tau)\,\nu(\dd\sigma).
 \label{eq:general-relative}
\end{align}
Here \(\chi(\nu)\) is the Holevo information of the ensemble with law \(\nu\).
\end{proposition}
\begin{proof}
For \(k=1,2\), testing \eqref{eq:hierarchy} against \(A\) and
\(A\otimes A\) gives the first and second moments of \(\Tr[A\sigma]\)
under \(\nu\), proving \eqref{eq:two-site-variance}.
For \eqref{eq:general-density}, Appendix~\ref{app:permutation-entropy}
bounds the difference between the block and full-state entropy
densities uniformly for \(n_j\ge k\) in \eqref{eq:block-entropy-pi},
and the entropy increase due to mixing in \(\gamma^{(k)}\)
in \eqref{eq:mixture-entropy-pi}. Both errors per system are
\(O_d(\log(k+1)/k)\). Taking \(j\to\infty\) at fixed \(k\), then
\(k\to\infty\), yields \eqref{eq:general-density}.
Equation~\eqref{eq:total-per-site} and continuity of the one-site entropy now give \eqref{eq:correlation-density}.
Finally, the right-hand side of \eqref{eq:entropy-projection} converges to
\(\chi(\nu)+D(\bar\sigma_\nu\|\tau)\) since \(\tau\) is faithful.
Expanding the two terms gives \eqref{eq:general-relative}.
\end{proof}

The limiting covariance in \eqref{eq:two-site-variance} is positive
exactly when the expectation of \(A\) varies across the ensemble.
The total correlation per system has a different characterization:
its limit is the Holevo information in \eqref{eq:correlation-density}.
Ptaszy\'nski, Chudak, and Esposito~\cite[Sec.~II.C, Eqs.~(11)--(13)]{PCE}
obtained this formula for stationary states of permutation-invariant
open quantum systems using ergodic mean-field time averages.
Proposition~\ref{prop:local-density} requires no dynamics or stationarity.

\subsubsection{Equivalent conditions for vanishing correlations}
\label{sec:vanishing-correlations}

Proposition~\ref{prop:local-density} expresses the limiting
covariance and total correlation per system in terms of the
limiting ensemble. We now characterize the conditions under which
these correlations vanish, without requiring convergence of the
full sequence of local marginals. Every subsequence has a further subsequence satisfying
\eqref{eq:hierarchy}. Compactness and diagonal extraction give
limits for all fixed \(k\) simultaneously. The limits are permutation
invariant and consistent under partial trace, so the quantum
de Finetti theorem~\cite{CFS} gives a unique measure \(\nu\) for
that limiting family.

\begin{corollary}[Vanishing correlations]\label{cor:vanishing}
For any sequence of permutation-invariant states \(\xi_n\) with
fixed finite local dimension, the following conditions, using the
correlation measures of Subsubsection~\ref{sec:local-total}, are equivalent.
\begin{enumerate}
\renewcommand{\labelenumi}{(\roman{enumi})}
 \item \(\Gamma_n(A)\to0\) for every Hermitian one-site observable \(A\).
 \item \(\norm{\xi_n^{(k)}-(\xi_n^{(1)})^{\otimes k}}\to0\)
       for every fixed \(k\ge1\).
 \item \(I_n\to0\).
 \item \(T_n\to0\).
\end{enumerate}
On a subsequence satisfying \eqref{eq:hierarchy}, the four conditions
restricted to that subsequence are also equivalent to \(\nu\) being
a point mass.
\end{corollary}
\begin{proof}
\proofstep{1}{Characterize point-mass limits}
Fix a subsequence satisfying \eqref{eq:hierarchy} and interpret
(i)--(iv) along this subsequence.
By \eqref{eq:two-site-variance}, (i) forces \(\Tr[A\sigma]\) to
be constant almost surely for each member of a finite real basis
of Hermitian matrices. These equalities hold simultaneously on a
set of full measure and determine \(\sigma=\bar\sigma_\nu\) there.
Hence \(\nu\) is a point mass, which gives (ii) by
\eqref{eq:hierarchy} and continuity of tensor powers.
Condition (ii) gives (iii) since
\(I_n=2S(\xi_n^{(1)})-S(\xi_n^{(2)})\) and entropy is continuous
in fixed dimension. Writing \(\|\cdot\|_\infty\) for the operator norm, we obtain by
trace duality and Pinsker's inequality
\[
 |\Gamma_n(A)|\le\|A\|_\infty^2
 \norm{\xi_n^{(2)}-(\xi_n^{(1)})^{\otimes2}}
 \le\|A\|_\infty^2\sqrt{2I_n},
\]
so (iii) gives (i). Finally,
\(\chi(\nu)=\int D(\sigma\|\bar\sigma_\nu)\,\nu(\dd\sigma)\)
vanishes precisely for a point mass, because the integrand is
nonnegative and is zero only for \(\sigma=\bar\sigma_\nu\).
By \eqref{eq:correlation-density}, this proves the equivalence with
(iv). The integral identity holds
also for singular \(\bar\sigma_\nu\), since the expected weight of
\(\sigma\) on the kernel of \(\bar\sigma_\nu\) is zero.

\proofstep{2}{Pass from subsequences to the full sequence}
If one condition held on the full sequence and another failed,
some subsequence would keep the absolute value of the failing
quantity bounded away from zero, with a fixed \(A\) or \(k\)
where applicable. Extracting a further subsequence satisfying
\eqref{eq:hierarchy} would contradict the equivalence just proved.
\end{proof}

The implication from two-site to fixed-block product limits
is known in quantum Kac chaos.
For a fixed limiting one-site state, Androulakis and Musulin
\cite[Theorem~2.12]{AM} proved that convergence to its tensor square
on two sites implies convergence to all fixed tensor powers.
Guo~\cite[Lemma~C.1]{Guo} gives a quantitative version uniform
in the reference state, which yields (ii) from (iii) by Pinsker's
inequality. The equivalence of (iii) and (iv) can also be deduced from
the bounds for \(n\ge2\), with \(B_d\) depending only on \(d\).
\[
 \frac{n-1}{n}I_n\le T_n
 \le B_d\left(\sqrt{2I_n}+\frac1n\right)^{1/4}.
\]
For the lower bound, discarding all but one of the preceding systems
in each mutual information in the chain rule gives \(I_n\) by
permutation invariance. For the upper bound, take \(\xi_n^{(1)}\)
as the reference state in Guo's entropy estimate
\cite[Lemma~C.2]{Guo}. Its left-hand side is then \(T_n\) by
\eqref{eq:total-per-site}, and its two-site error
\(\norm{\xi_n^{(2)}-(\xi_n^{(1)})^{\otimes2}}\) is at most
\(\sqrt{2I_n}\). The estimate is uniform even for singular reference
states, so the reference may vary with \(n\).

Corollary~\ref{cor:vanishing} relates all four conditions to the
point-mass property of the limiting ensemble. Under \eqref{eq:hierarchy},
the two-site limit \(\gamma^{(2)}\) therefore determines whether
the limiting total correlation per system is zero. Its value in
general requires more information, since the first two moments of
the random state do not determine the average entropy in
\eqref{eq:correlation-density}. For example, let \(\sigma=\diag(1-p,p)\) and take
\(p\) either uniform on \(\{1/4,3/4\}\) or distributed on
\(\{0,1/2,1\}\) with probabilities \(1/8,3/4,1/8\).
Both laws have \(\E p=1/2\) and \(\E p^2=5/16\), so they give the
same \(\E[\sigma^{\otimes2}]\). Their average entropies,
\(H(3/4,1/4)\) and \(\tfrac34\log 2\), differ, so the limiting
total correlations per system differ as well. In Subsection~\ref{sec:qubit-correlations},
the common spectrum of the minimizing states removes this ambiguity.

\subsubsection{Application to fine-grained highest-weight tomography}
\label{sec:accepted-correlations}

The preceding results use permutation invariance alone.
For the accepted sample, the fine-grained instrument identifies
the ensemble in the general formulas. Set \(\xi_n=\omega_n^{(n)}\)
from \eqref{eq:tomographic-conditioned-quantities}, so
\(\Gamma_n(A)\), \(I_n\), and \(T_n\) describe the conditional state. For any
permutation-invariant input and \(p_n>0\), Proposition~\ref{prop:bridge}
identifies the mixing law in \eqref{eq:bridge} as the conditional
distribution \(\nu_n\) of the estimate given acceptance. Whenever
\(\nu_{n_j}\) converges weakly to \(\nu\), continuity of
\(\sigma\mapsto\sigma^{\otimes k}\) and the vanishing error in
\eqref{eq:bridge} give \eqref{eq:hierarchy} for every fixed \(k\)
with this same \(\nu\).

For the i.i.d.\ inputs and acceptance rules of Theorems~\ref{thm:gibbs}
and~\ref{thm:general}(a), \eqref{eq:tomographic-concentration} gives
\(\nu(\mathcal M)=1\). Proposition~\ref{prop:local-density} therefore gives
\[
 \lim_{j\to\infty}\Gamma_{n_j}(A)
   =\operatorname{Var}_\nu(\Tr[A\sigma]),\qquad
 \lim_{j\to\infty}T_{n_j}
   =\chi(\nu).
\]
Here \(\sigma\) has law \(\nu\) on \(\mathcal M\). By
Corollary~\ref{cor:vanishing}, \(T_{n_j}\to0\) exactly when \(\nu\)
assigns all its mass to a single minimizer.

The preceding application requires weak convergence along a
subsequence. At finite \(n\), the instrument also allows us to estimate
correlations directly from \(\nu_n\) with uniform error bounds.
These estimates require neither convergence of \(\nu_n\) nor an i.i.d.\ input.
Proposition~\ref{prop:bridge} controls the covariance error, while
the Schur--Weyl decomposition relates the leading entropy term to
the average entropy under \(\nu_n\).

\begin{proposition}[Finite-sample bounds after acceptance]
\label{prop:entropy-density}
Let the input \(R_n\) be invariant under permutations, and suppose that the
fine-grained instrument is applied with an acceptance event of positive
probability. Use the conditional state \(\xi_n=\omega_n^{(n)}\) and law \(\nu_n\)
from \eqref{eq:tomographic-conditioned-quantities}, with \(K_d\)
as in \eqref{eq:typeidentities}. Define \(\Gamma_n(A)\), \(T_n\)
and \(\chi\) by \eqref{eq:covariance}, \eqref{eq:total-per-site}
and \eqref{eq:correlation-density}.
For \(n\ge2\) and every Hermitian \(A\), the covariance satisfies
\begin{equation}\label{eq:finite-covariance}
 \left|\Gamma_n(A)-\operatorname{Var}_{\nu_n}(\Tr[A\sigma])\right|
 \le\frac{2K_d}{n}\|A\|_\infty^2 .
\end{equation}
The entropy of the conditional state satisfies
\begin{equation}\label{eq:entropy-density}
 \frac1n S(\omega_n^{(n)})
 =\int S(\sigma)\,\nu_n(\dd\sigma)
 +O_d\!\left(\frac{\log(n+1)}{n}\right).
\end{equation}
Consequently, the total correlation per system satisfies
\[
 T_n=\chi(\nu_n)+O_d\!\left(\frac{\log(n+1)}{n}\right).
\]
Moreover, for every faithful one-system state \(\tau\), the
relative entropy per system satisfies
\begin{equation}\label{eq:relative-entropy-density}
 \frac1n D(\omega_n^{(n)}\|\tau^{\otimes n})
 =\int D(\sigma\|\tau)\,\nu_n(\dd\sigma)
 +O_d\!\left(\frac{\log(n+1)}{n}\right).
\end{equation}
The error bounds are uniform over the input and the acceptance rule.
The last bound is also uniform over faithful \(\tau\).
\end{proposition}
\begin{proof}
\proofstep{1}{Bound the covariance error}
By \eqref{eq:onebridge} the mean of \(\Tr[A\sigma]\) under \(\nu_n\)
is exactly \(\Tr[A\omega_n^{(1)}]\). Its second moment is the
expectation of \(A\otimes A\) in \(\int\sigma^{\otimes2}\nu_n(\dd\sigma)\).
Applying \eqref{eq:bridge} with \(k=2\) and using
\(\|A\otimes A\|_\infty=\|A\|_\infty^2\) proves \eqref{eq:finite-covariance}.

\proofstep{2}{Estimate the conditional entropy}
To separate the entropy of the multiplicity spaces from the
remaining entropy, we group the accepted outcomes in
\eqref{eq:type-mixture} by partition.
Let \(p_\lambda\) be the conditional probability of \(\lambda\), and
let \(\eta_\lambda\) be the mixture of the corresponding highest-weight
rays on \(\mathcal Q_\lambda\) conditioned on this partition. Since
each type state is maximally mixed on \(\mathcal P_\lambda\),
\[
 \omega_n^{(n)}
 =\bigoplus_{\lambda:p_\lambda>0}p_\lambda
   \frac{I_{\mathcal P_\lambda}}{m_\lambda}\otimes\eta_\lambda ,
\]
where we omit sectors of zero probability. The entropy decomposition
for permutation-invariant states \cite{Cavina,Guo} gives
\[
 S(\omega_n^{(n)})
  =\sum_\lambda p_\lambda\log m_\lambda
   +S\left(\bigoplus_\lambda p_\lambda\eta_\lambda\right)
\]
where the second term lies between zero and \(\log G_n\), with
\(G_n\) the total representation-space dimension in \eqref{eq:G}.
All estimates in the same sector have entropy \(H(\lambda/n)\).
Thus the sector average in \cite[Eq.~(C.4)]{Guo} equals
\(\int S(\sigma)\,\nu_n(\dd\sigma)\). By \eqref{eq:dimensions},
\[
 -C_d\log(n+d)\le S(\omega_n^{(n)})
  -n\int S(\sigma)\,\nu_n(\dd\sigma)\le\log G_n .
\]
Dividing by \(n\) proves \eqref{eq:entropy-density}. Since
\(\omega_n^{(1)}=\int\sigma\,\nu_n(\dd\sigma)\) by \eqref{eq:onebridge},
substituting \eqref{eq:entropy-density} into \eqref{eq:total-per-site}
gives the claimed approximation by \(\chi(\nu_n)\).

\proofstep{3}{Evaluate the relative entropy per system}
The entropy term has been estimated in Step~2. The remaining
term is linear in the one-site state and can be computed exactly.
For a faithful state \(\tau\), permutation invariance and
\eqref{eq:onebridge} give
\[
 \frac1n\Tr[\omega_n^{(n)}\log\tau^{\otimes n}]
 =\Tr[\omega_n^{(1)}\log\tau]
 =\int\Tr[\sigma\log\tau]\,\nu_n(\dd\sigma).
\]
Combining this identity with \eqref{eq:entropy-density} proves
\eqref{eq:relative-entropy-density}, with an error equal to the
negative of that in \eqref{eq:entropy-density}.
\end{proof}

Under the assumptions of Theorem~\ref{thm:gibbs} or
Theorem~\ref{thm:general}(a), a unique minimizer \(\sigma_*\)
gives a fixed-block product limit.
Hence Corollary~\ref{cor:vanishing} gives \(T_n,I_n\to0\) and
\(\Gamma_n(A)\to0\) for every \(A\), even for a singular minimizer.
Proposition~\ref{prop:entropy-density} supplements these limits
with finite-sample estimates of \(T_n\) and \(\Gamma_n(A)\)
in terms of \(\nu_n\), which converges weakly to the point mass at
\(\sigma_*\).

By \eqref{eq:total-per-site}, \(T_n\) measures the relative entropy per
system to the product of the actual one-site marginal, not to the
fixed product \(\sigma_*^{\otimes n}\). To establish convergence
in relative entropy per system to the latter, we also need to
control the one-site deviation. Suppose that \(\sigma_*\) is faithful.
Equation~\eqref{eq:entropy-projection} gives
\[
 \frac1nD(\omega_n^{(n)}\|\sigma_*^{\otimes n})
 =T_n+D(\omega_n^{(1)}\|\sigma_*).
\]
The first term quantifies the correlations among the systems, while
the second measures the deviation of the one-site marginal from
\(\sigma_*\). The former vanishes as shown above,
and the latter by \eqref{eq:tomographic-state-limit} and continuity of
\(D(\,\cdot\,\|\sigma_*)\). Hence the convergence
\begin{equation}\label{eq:quasi-independence}
 \frac1nD(\omega_n^{(n)}\|\sigma_*^{\otimes n})\longrightarrow0
\end{equation}
holds. This establishes a quantum counterpart of Csisz\'ar's notion of
\emph{asymptotic quasi-independence} \cite[Definition~2.1]{Csiszar}.
For a singular minimizer, even a vanishing amount of mass outside
the support of \(\sigma_*^{\otimes n}\) can make the relative entropy
infinite.

The normalization by \(n\) in \eqref{eq:quasi-independence} is essential.
Even when the relative entropy per system vanishes, the full conditional
state can remain distinguishable from \(\sigma_*^{\otimes n}\) in trace
norm.

When the minimizer is not unique, the correlations depend on
the limiting distribution among the minimizers. Section~\ref{sec:qubit}
examines this dependence for qubits. For a unique minimizer,
Section~\ref{sec:growing} determines how far the fixed-block product
approximation extends to growing blocks.

\section{Nonunique minimizers and conditional limits for qubits}\label{sec:qubit}
The conditional limit theorem in Section~\ref{sec:gibbs} raises two closely related questions. 
Does convexity of the constraint set guarantee uniqueness of the minimizer 
of the reverse relative entropy? When there are multiple minimizers, 
what determines their relative weights in the conditional limit? 
We address these questions through a qubit example with a single linear 
inequality and examine the consequences for local correlations and the 
acceptance exponent.

\subsection{Nonunique minimizers under a diagonal-entry constraint}

For classical and Umegaki relative entropy, strict convexity in the
first argument ensures uniqueness on a convex set whenever the
minimum is finite. For a maximally mixed source, \eqref{eq:reverse}
gives \(\DR(\sigma\|I/d)=\log d-S(\sigma)\), so strict concavity
of the von Neumann entropy also guarantees uniqueness on every
nonempty closed convex set. We therefore consider whether uniqueness
can fail for a non-maximally mixed source even when the observable
defining the constraint commutes with the source state.

Let \(\rho=\diag(1-b,b)\) with \(1/2<b<1\) in the eigenbasis \(\{\ket0,\ket1\}\). We consider the case in which the second diagonal entry of the estimated state is smaller than the first, reversing the ordering of the two diagonal entries of the source. To specify the acceptance region for fine-grained highest-weight tomography, we choose an upper bound \(\delta\), with \(0<\delta<1/2\), on the second diagonal entry of the estimated state and define
\begin{equation}\label{eq:qubit-constraint}
 \mathcal C_\delta
 =\{\sigma\in\mathcal D_2:\langle1|\sigma|1\rangle\leq\delta\}.
\end{equation}
We accept the sample if the estimated state \(\widehat{\rho}_n\) belongs to \(\mathcal C_\delta\).

By Theorem~\ref{thm:gibbs}, the subsequential limits of the conditional state on each fixed block are governed by the minimizers of the reverse relative entropy \(\DR(\sigma\|\rho)\) over the acceptance region \(\mathcal C_\delta\), provided that the interior condition \eqref{eq:interior-rate} is satisfied. We verify this condition in Subsection~\ref{sec:qubit-limits}. Here, we determine the set of minimizers
\[
 \mathcal M_\delta
 =\underset{\sigma\in\mathcal C_\delta}{\argmin}\,
 \DR(\sigma\|\rho).
\]
Since both the source state \(\rho\) and the observable \(\proj1\) defining the acceptance region are diagonal in the same basis, we first restrict the minimization to states \(\sigma=\diag(1-t,t)\) with \(0\leq t\leq\delta\). In this case, \(\sigma\) and \(\rho\) commute, and \eqref{eq:reverse} reduces to the binary relative entropy
\[
 \DR(\sigma\|\rho)
 =\binD(t\|b)
 =t\log\frac{t}{b}+(1-t)\log\frac{1-t}{1-b}.
\]
Since \(\binD(t\|b)\) is strictly decreasing on \([0,\delta]\) for \(\delta<b\), the unique minimizer among diagonal states is
\[
 \bar{\sigma}_\delta=\diag(1-\delta,\delta).
\]

The acceptance region \(\mathcal C_\delta\), however, places no restriction on the off-diagonal entries of \(\sigma\) beyond that imposed by the positivity of \(\sigma\). We therefore ask whether allowing nonzero off-diagonal entries can yield a strictly smaller value of \(\DR(\sigma\|\rho)\) than that attained by \(\bar{\sigma}_\delta\). This question is closely related to the uniqueness of the minimizer. Indeed, as we show below, changing the phase of the off-diagonal entries of \(\sigma\) affects neither its membership in \(\mathcal C_\delta\) nor the value of \(\DR(\sigma\|\rho)\). Consequently, if a non-diagonal state attains the minimum, varying this phase yields a continuous family of distinct minimizers.

To determine whether a non-diagonal state can attain the minimum, we first parametrize an arbitrary state \(\sigma\in\mathcal C_\delta\) as
\[
 \sigma=\begin{pmatrix}1-t&\overline z\\ z&t\end{pmatrix},
 \qquad 0\leq t\leq\delta,\quad |z|^2\leq t(1-t).
\]
Since the expression for \(\DR(\sigma\|\rho)\) in \eqref{eq:reverse} involves the eigenvalues and eigenvectors of \(\sigma\), it is convenient to use the smaller eigenvalue \(s\) of \(\sigma\) in place of \(|z|\). The two eigenvalues of \(\sigma\) are \(1-s\) and \(s\), with \(0\leq s\leq1/2\). Computing the determinant of \(\sigma\) in two ways gives
\[
 s(1-s)=t(1-t)-|z|^2,
\]
or equivalently,
\[
 |z|^2=(t-s)(1-t-s).
\]
Since \(t\leq\delta<1/2\) and \(s\leq1/2\), we have \(1-t-s>0\). Hence \(s\leq t\), with equality if and only if \(\sigma\) is diagonal. Thus the distinction between diagonal and non-diagonal states is characterized by whether \(s=t\) or \(s<t\).

Conversely, for any \(s\) and \(t\) satisfying \(0\leq s\leq t\leq\delta\), the matrix
\[
 \sigma=
 \begin{pmatrix}
  1-t & \sqrt{(t-s)(1-t-s)}\,e^{-i\varphi}\\
  \sqrt{(t-s)(1-t-s)}\,e^{i\varphi} & t
 \end{pmatrix},
 \qquad 0\leq\varphi<2\pi,
\]
has eigenvalues \(1-s\) and \(s\), since its trace is \(1\) and its determinant is \(s(1-s)\). Hence it belongs to \(\mathcal C_\delta\). This parametrization allows us to minimize \(\DR(\sigma\|\rho)\) over \(\mathcal C_\delta\) by varying \(s\), \(t\), and \(\varphi\) over the ranges specified above.

To express \(\DR(\sigma\|\rho)\) in terms of \(s\), \(t\), and \(\varphi\), we evaluate \(\Delta_1(U^\dagger\rho U)\) and \(\Delta_2(U^\dagger\rho U)\) appearing in \eqref{eq:reverse}, where \(U\) is the unitary matrix whose columns are the eigenvectors of \(\sigma\) corresponding to the eigenvalues \(1-s\) and \(s\), respectively. Since \(s\leq\delta<1/2\), these eigenvalues are distinct. Denoting by \(P\) the orthogonal projector onto the eigenspace corresponding to \(1-s\), we have
\[
 \sigma=(1-s)P+s(I-P),
 \qquad P=\frac{\sigma-sI}{1-2s}.
\]
By definition, \(\Delta_1(U^\dagger\rho U)\) is the upper-left entry of \(U^\dagger\rho U\). Since the first column of \(U\) is a unit eigenvector of \(\sigma\) corresponding to \(1-s\), we obtain
\[
 \begin{aligned}
 \Delta_1(U^\dagger\rho U)
 &=\Tr(\rho P)\\
 &=\frac{\Tr(\rho\sigma)-s}{1-2s}\\
 &=\frac{1-b+(2b-1)t-s}{1-2s}.
 \end{aligned}
\]
Similarly, \(\Delta_2(U^\dagger\rho U)\) is the determinant of \(U^\dagger\rho U\), so
\[
 \Delta_2(U^\dagger\rho U)
 =\det\rho=b(1-b).
\]

Substituting these expressions into \eqref{eq:reverse} and writing \(h(s)=H(1-s,s)\), we obtain
\[
 \DR(\sigma\|\rho)
 =-h(s)-s\log[b(1-b)]
 -(1-2s)\log\frac{1-b+(2b-1)t-s}{1-2s}.
\]
This expression is independent of the phase \(\varphi\), as anticipated. We can therefore minimize \(\DR(\sigma\|\rho)\) by varying only \(s\) and \(t\) over the region \(0\leq s\leq t\leq\delta\). For each fixed \(s\), only the last term depends on \(t\). Since \(2b-1>0\) and \(1-2s>0\), this term is strictly decreasing in \(t\). Hence, for every fixed \(s\), the minimum is attained at \(t=\delta\).

It remains to determine the smaller eigenvalue \(s\) that minimizes \(\DR(\sigma\|\rho)\) when \(t=\delta\). Substituting \(t=\delta\) into the above expression, we obtain the function
\begin{equation}\label{eq:faithful-rate-function}
 \mathcal J_{b,\delta}(s)
 =-h(s)-s\log[b(1-b)]
 -(1-2s)\log\frac{1-b+(2b-1)\delta-s}{1-2s},
 \qquad 0\leq s\leq\delta.
\end{equation}
Since \(|z|^2=(\delta-s)(1-\delta-s)\), the endpoint \(s=\delta\)
corresponds to the single diagonal state \(\bar\sigma_\delta\).
For each \(s<\delta\), varying \(\varphi\) gives a circle of
non-diagonal states with the same value of \(\mathcal J_{b,\delta}\).
The following theorem shows that the scalar minimizer \(s_*\) is
unique and determines when \(s_*=\delta\) and when \(s_*<\delta\).

\begin{theorem}[Threshold for uniqueness of the minimizing state]
\label{thm:faithful-separation}
Let \(\rho=\diag(1-b,b)\) be a faithful qubit state with \(1/2<b<1\),
and let \(0<\delta<1/2\). Consider the minimization of
\(\DR(\sigma\|\rho)\) over all qubit states satisfying
\(\langle1|\sigma|1\rangle\le\delta\), with minimizing set
\(\mathcal M_\delta\) as defined above.
The scalar function \(\mathcal J_{b,\delta}\) in
\eqref{eq:faithful-rate-function} has a unique minimizer \(s_*\) on
\([0,\delta]\). Define
\begin{equation}\label{eq:critical-threshold}
 \delta_c(b)=\left[1+\frac{1-b}{b}\exp\!\left(\frac{2b-1}{1-b}\right)\right]^{-1}.
\end{equation}
\begin{enumerate}
 \item If \(\delta\le\delta_c(b)\), then \(s_*=\delta\) and
 \(\mathcal M_\delta=\{\bar\sigma_\delta\}\), where
 \(\bar\sigma_\delta=\diag(1-\delta,\delta)\).
 \item If \(\delta>\delta_c(b)\), then \(0<s_*<\delta\) and
 \(\mathcal M_\delta\) consists of the states
 \[
  \sigma_\varphi=
  \begin{pmatrix}
   1-\delta & c e^{-i\varphi}\\
   c e^{i\varphi} & \delta
  \end{pmatrix},
  \qquad c=\sqrt{(\delta-s_*)(1-\delta-s_*)}>0,\quad
  0\le\varphi<2\pi.
 \]
\end{enumerate}
\end{theorem}

\begin{proof}
By the reduction above, it suffices to determine the scalar minimizer
and then recover the corresponding quantum states. Differentiating
\eqref{eq:faithful-rate-function} gives
\[
 \mathcal J''_{b,\delta}(s)
 =\frac{1}{s(1-s)}
  +\frac{(2b-1)^2(1-2\delta)^2}
         {(1-2s)[1-b+(2b-1)\delta-s]^2}>0
 \qquad (0<s<\delta).
\]
Thus the scalar minimizer is unique. The derivative tends to
\(-\infty\) as \(s\downarrow0\), while at the upper~endpoint
\[
 \mathcal J'_{b,\delta}(\delta)
 =\frac{2b-1}{1-b}+\log\frac{(1-b)\delta}{b(1-\delta)}.
\]
This derivative increases strictly with \(\delta\) and vanishes at
\(\delta_c(b)\in(0,1/2)\), since
\(\log[b/(1-b)]<b/(1-b)-1=(2b-1)/(1-b)\).
The minimum occurs at \(s=\delta\) when the endpoint derivative is
nonpositive and in the interior otherwise. The two descriptions of
\(\mathcal M_\delta\) now follow from the parametrization above.
\end{proof}

Thus for \(\delta>\delta_c(b)\), every state on the minimizing
circle has strictly smaller reverse relative entropy than
\(\bar\sigma_\delta\), the best diagonal state. In particular,
\(\sigma_0\) and \(\sigma_\pi\) are minimizers but their midpoint
\(\bar\sigma_\delta\) is not. Hence \(\mathcal M_\delta\) is nonconvex
even though \(\mathcal C_\delta\) is convex.

\subsection{Conditional limits and their dependence on the unitary design}
\label{sec:qubit-limits}

We now determine how the transition from a single minimizer to a
circle of minimizers in Theorem~\ref{thm:faithful-separation} affects
the conditional state of a fixed number of qubits.
At and below the threshold, Theorem~\ref{thm:gibbs} gives a product
limit. Above it, we need the distribution of the phase on the
minimizing circle. Fine-grained highest-weight tomography allows
a choice of unitary \(n\)-design at each \(n\). The minimizing
circle is the same for every such choice. We therefore ask whether
the phase symmetry of the source and the acceptance region forces a
uniform limiting phase law for every allowed sequence of designs.
More generally, does the conditional state necessarily converge?

For the region \(\mathcal C_\delta\) in \eqref{eq:qubit-constraint},
the acceptance event is
\[
 E_n^{\mathrm{tom}}=\{\widehat\rho_n\in\mathcal C_\delta\}
 =\{\langle1|\widehat\rho_n|1\rangle\le\delta\}.
\]
As in \eqref{eq:tomographic-conditioned-quantities}, \(\nu_n\)
denotes the conditional distribution of the estimated state
\(\widehat\rho_n\) given this event, and \(\omega_n^{(k)}\) denotes
the post-measurement state of the first \(k\) qubits conditioned on
the same event.

To apply Theorem~\ref{thm:gibbs} with exact acceptance, we must
verify that the minimum
\(a=\min_{\tau\in\mathcal C_\delta}\DR(\tau\|\rho)
=\mathcal J_{b,\delta}(s_*)\)
can be approached from the interior of \(\mathcal C_\delta\).
By Theorem~\ref{thm:faithful-separation}, every minimizer \(\sigma\)
is faithful and satisfies \(\langle1|\sigma|1\rangle=\delta\).
For \(0<\eta<1\), the state
\(\widetilde\sigma_\eta=(1-\eta)\sigma+\eta\proj0\) is faithful and lies
in the interior since its second diagonal entry is
\((1-\eta)\delta<\delta\). Continuity for the faithful source \(\rho\)
therefore gives
\[
 a\le\inf_{\tau\in\operatorname{int}\mathcal C_\delta}\DR(\tau\|\rho)
 \le\lim_{\eta\downarrow0}\DR(\widetilde\sigma_\eta\|\rho)
 =\DR(\sigma\|\rho)=a.
\]
This proves \eqref{eq:interior-rate}.

For every allowed sequence of designs, acceptance thus has positive
probability for all sufficiently large \(n\). When
\(\delta>\delta_c(b)\) with \(\delta_c(b)\) defined in \eqref{eq:critical-threshold}, compactness of the qubit state space ensures
that from any subsequence of \((\nu_n)\) we can extract a further
subsequence converging weakly to some probability measure \(\nu\).
By \eqref{eq:tomographic-concentration}, the conditional probability
of lying outside any fixed neighborhood of the minimizing circle
tends to zero exponentially. Hence \(\nu(\mathcal M_\delta)=1\).
Fix such a subsequence \((\nu_{n_j})\) with weak limit \(\nu\).
Each state on the circle has a unique phase modulo \(2\pi\), since
\(c>0\). Let \(\mu\) be the distribution of this phase when the state
has law \(\nu\). Equivalently, for each continuous function \(f\) on the
qubit state space,
\[
 \int f(\sigma)\,\nu(\dd\sigma)
 =\int_0^{2\pi}f(\sigma_\varphi)\,\mu(\dd\varphi).
\]
Thus \(\nu_n\) describes estimates at sample size \(n\), whereas
\(\mu\) describes phases in the limit and may depend on both the
design sequence and the subsequence. By \eqref{eq:mixturelimit},
the convergence
\[
 \omega_{n_j}^{(k)}\longrightarrow
 \int_0^{2\pi}\sigma_\varphi^{\otimes k}\,\mu(\dd\varphi)
\]
holds in trace norm for every fixed \(k\) along the chosen subsequence.
Theorem~\ref{thm:gibbs} leaves \(\mu\) undetermined.

We now give two different phase laws for the same source and
acceptance region. Both arise under fine-grained highest-weight
tomography with the state update of Subsection~\ref{sec:typeprobabilities}.
We state both results before proving the first at
the end of this subsection. The proof of the second is deferred to
Appendix~\ref{app:bias}.

\begin{theorem}[Product limit and uniform phase mixture]\label{thm:phase-uniform}
Under the assumptions of Theorem~\ref{thm:faithful-separation},
let \(\mathcal V_n=(U_j)_{j=1}^{N_n}\) be any allowed design at
each \(n\). If \(\delta\le\delta_c(b)\), use \(\mathcal V_n\)
itself. If \(\delta>\delta_c(b)\), use the phase-symmetrized list
\[
 \mathcal V_n^{\mathrm{sym}}=(D_\ell U_j)_{j,\ell},\qquad
 D_\ell=\diag(1,e^{2\pi i\ell/(n+1)}),\quad
 1\le j\le N_n,\quad 0\le\ell\le n.
\]
Then \(\nu_n\) converges weakly to the point mass at
\(\bar\sigma_\delta\) in the first case and to the law of
\(\sigma_\Phi\) for a uniform phase \(\Phi\) in the second.
In particular, the convergence
\begin{equation}\label{eq:qubit-block-limits}
 \omega_n^{(k)}\longrightarrow
 \begin{cases}
  \bar\sigma_\delta^{\otimes k}, & \delta\le\delta_c(b),\\[4pt]
  \displaystyle\int_0^{2\pi}\sigma_\varphi^{\otimes k}
       \frac{\dd\varphi}{2\pi}, & \delta>\delta_c(b)
 \end{cases}
\end{equation}
holds in trace norm for every fixed \(k\).
\end{theorem}

For \(k=1\), the off-diagonal entries of \(\sigma_\varphi\)
average to zero under the uniform phase law. Thus above the
threshold,
\[
 \int_0^{2\pi}\sigma_\varphi\,\frac{\dd\varphi}{2\pi}
 =\bar\sigma_\delta.
\]
The best diagonal state thus reappears as the limiting one-site
state, even though it no longer minimizes the reverse relative
entropy over \(\mathcal C_\delta\).

The rotations \(D_\ell\) in Theorem~\ref{thm:phase-uniform} act on
the left and rotate the off-diagonal entries of the estimate.
The following counterexample shows that the design condition alone
does not impose a uniform phase law.

\begin{theorem}[A nonuniform limiting phase distribution]\label{thm:phase-bias}
Fix \(1/2<b<1\) and \(\delta_c(b)<\delta<1/2\).
Let \(\rho=\diag(1-b,b)\) and suppose that acceptance is exact
in \(\mathcal C_\delta\).
There exist a constant \(\kappa\in(0,1)\) and a sequence of equal-weight
exact unitary \(n\)-designs with \(O(n^{14})\) entries such that
\(\nu_n\) converges weakly to the distribution of \(\sigma_\Phi\).
Here, \(\Phi\) is a random phase with probability distribution
\[
 \mu_\kappa(\dd\varphi)=(1+\kappa\cos\varphi)\frac{\dd\varphi}{2\pi}.
\]
For every fixed \(k\), the convergence
\begin{equation}\label{eq:biased-block}
 \omega_n^{(k)}\longrightarrow
 \int_0^{2\pi}\sigma_\varphi^{\otimes k}\,\mu_\kappa(\dd\varphi)
\end{equation}
holds in trace norm. In particular, the limiting one-site state is
\[
 \bar\sigma_{\mu_\kappa}=
 \begin{pmatrix}1-\delta&\kappa c/2\\ \kappa c/2&\delta\end{pmatrix},
\]
where \(c>0\) is given in Theorem~\ref{thm:faithful-separation}.
\end{theorem}

Theorems~\ref{thm:phase-uniform} and~\ref{thm:phase-bias} also
show that the conditional state need not converge even for a single
qubit. Indeed, consider a sequence of designs that uses the
phase-symmetrized designs of Theorem~\ref{thm:phase-uniform} for
even \(n\) and the designs of Theorem~\ref{thm:phase-bias} for odd
\(n\). The limiting off-diagonal entry is zero along the even
subsequence and \(\kappa c/2\) along the odd subsequence.
The conditional state of any larger fixed block cannot converge
either, since taking the partial trace would then give one-site
convergence. This example explains why Theorem~\ref{thm:gibbs}
formulates the mixture limit in terms of subsequences.

The design sequence in Theorem~\ref{thm:phase-bias} may depend
on the fixed parameters \(b,\delta\). At each \(n\) a single list
is chosen before measurement and used for all partitions.

The nonuniform phase law is possible because exact design moments
control unconditional averages. For a fixed partition, exactness matches the Haar average of the polynomial
in \(U\) and \(\overline U\) that determines the outcome weight.
Acceptance multiplies this polynomial by the discontinuous indicator
of the event \(t\le\delta\), where
\(t=\langle1|\widehat\rho_{n,y}|1\rangle\).
For spectra near the minimizing spectrum, the weight increases
toward \(t=\delta\), and the interval within order \(1/n\) of this
boundary contributes a substantial fraction of the accepted weight.
In the proof of Theorem~\ref{thm:phase-bias} in
Appendix~\ref{app:bias}, we construct designs whose distribution
of directions oscillates on this scale. The oscillations favor
phases near zero at the boundary for each relevant spectrum.
We show that the unrestricted moments can be matched exactly with
equal weights while a nonzero phase bias survives conditioning.

We conclude this subsection by proving that phase symmetrization
yields the uniform limiting law in Theorem~\ref{thm:phase-uniform}.

\begin{proof}[Proof of Theorem~\ref{thm:phase-uniform}]
For \(\delta\le\delta_c(b)\), concentration at the unique minimizer
and \eqref{eq:tomographic-state-limit} give both conclusions.
Suppose now that \(\delta>\delta_c(b)\).
\proofstep{1}{Verify exactness after symmetrization}
For each \(\ell\), the list \((D_\ell U_j)_{j=1}^{N_n}\) is an exact
unitary \(n\)-design by the left invariance of Haar measure.
The combined list is therefore an equal-weight exact unitary
\(n\)-design of polynomial size \((n+1)N_n\). We label the outcome
associated with \(\lambda\) and \(D_\ell U_j\) by \((\lambda,j,\ell)\),
retaining separate labels for repeated entries as in
Subsection~\ref{sec:typeprobabilities}.

\proofstep{2}{Identify the conditional weights within each orbit}
To see how the rotations affect the conditional distribution
\(\nu_n\), we group the labels by the original pair \((\lambda,j)\)
and vary \(\ell\) from \(0\) to \(n\). With the superscript
\(\mathrm{sym}\) denoting the new design,
\eqref{eq:estimate} and \eqref{eq:effects} give
\[
 \begin{aligned}
 \widehat\rho^{\mathrm{sym}}_{n,(\lambda,j,\ell)}
 &=D_\ell\widehat\rho_{n,(\lambda,j)}D_\ell^\dagger,\\
 M^{\mathrm{sym}}_{n,(\lambda,j,\ell)}
 &=\frac{1}{n+1}D_\ell^{\otimes n}M_{n,(\lambda,j)}
                 (D_\ell^\dagger)^{\otimes n},
 \end{aligned}
\]
where the factor \(1/(n+1)\) accounts for the increase in the
number of design entries. The first identity shows that all
\(n+1\) estimates have the same diagonal entries. Thus the whole
group of labels is accepted or rejected together.
Since \(D_\ell^{\otimes n}\) commutes with \(\rho^{\otimes n}\),
the second identity gives each label probability
\(w_n((\lambda,j)\mid\rho)/(n+1)\), where \(w_n\) refers to the
original design. Within each accepted group the \(n+1\) conditional
probabilities are therefore equal.

\proofstep{3}{Obtain the uniform phase law}
We next show that the equally weighted rotations within each
group give a uniform phase distribution in the limit. Let
\(R_\theta\) denote conjugation by \(\diag(1,e^{i\theta})\).
For a continuous function \(f\) on \(\mathcal D_2\), set
\[
 F_n(\sigma)=\frac{1}{n+1}\sum_{\ell=0}^n
 f(R_{2\pi\ell/(n+1)}\sigma),\qquad
 F(\sigma)=\int_0^{2\pi} f(R_\theta\sigma)\,\frac{\dd\theta}{2\pi}.
\]
Within each accepted group, the conditional average of \(f\)
is \(F_n(\widehat\rho_{n,(\lambda,j)})\) by equality of the weights.
A rotation by \(2\pi\ell/(n+1)\) permutes the summands in \(F_n\),
so \(F_n\) takes this same value at every estimate in the group.
Summing over the groups with their conditional probabilities yields
\(\int f\,\dd\nu_n=\int F_n\,\dd\nu_n\).
By uniform continuity of \((\theta,\sigma)\mapsto f(R_\theta\sigma)\)
on its compact domain, the Riemann sums \(F_n\) converge uniformly to
\(F\). On the minimizing circle, a shift of the integration variable
gives \(F(\sigma)=\int_0^{2\pi}f(\sigma_\varphi)\,\dd\varphi/(2\pi)\).
Every weak subsequential limit of \(\nu_n\) is supported on this
circle, so the integral of \(F\) against each such limit equals
this constant. Uniform convergence of \(F_n\) to \(F\) then gives
the same limit for \(\int f\,\dd\nu_n\). Thus \(\nu_n\) converges
weakly to the law of \(\sigma_\Phi\) with \(\Phi\) uniform on
\([0,2\pi)\). Equation~\eqref{eq:mixturelimit} gives the second
limit in \eqref{eq:qubit-block-limits}.
\end{proof}

\subsection{Local and total correlations in the conditional state}
\label{sec:qubit-correlations}

In Theorem~\ref{thm:phase-uniform}, the limiting one-site state
has the same form \(\bar\sigma_\delta=\diag(1-\delta,\delta)\)
on both sides of the threshold. Above the threshold, this marginal
alone cannot distinguish the uniform phase mixture from a product
state. We use correlations between qubits to make this distinction
and examine their dependence on more general limiting phase laws.
For this purpose, we use the covariance \eqref{eq:covariance}, the
two-site mutual information \eqref{eq:pairinfo}, and the total correlation
per system \eqref{eq:total-per-site} introduced in
Subsection~\ref{sec:conditional-correlations}.

For \(\delta\le\delta_c(b)\), the product limit in
\eqref{eq:qubit-block-limits} and Corollary~\ref{cor:vanishing} give
\(I_n,T_n\to0\) and \(\Gamma_n(A)\to0\) for every \(A\) and every
allowed design sequence. Now suppose \(\delta>\delta_c(b)\).
Fix a subsequence along which the conditional law \(\nu_{n_j}\) in \eqref{eq:tomographic-conditioned-quantities} converges weakly to
\(\nu\). In the notation of Proposition~\ref{prop:local-density},
the random state \(\sigma\) with law \(\nu\) is now
\(\sigma_\Phi\), where the phase \(\Phi\) has law \(\mu\) as in Subsection~\ref{sec:qubit-limits}.
Distinct phases on the circle give distinct states, so \(\nu\)
is a point mass exactly when \(\mu\) is. Along this subsequence,
\(I_{n_j}\) converges by continuity of the one- and two-site entropies,
and \(T_{n_j}\) converges by \eqref{eq:correlation-density}.
By Corollary~\ref{cor:vanishing}, both limits vanish exactly when
\(\mu\) assigns probability one to a single phase. Both are positive
otherwise, as in Theorems~\ref{thm:phase-uniform} and~\ref{thm:phase-bias}.

We next determine the \emph{value} of the limiting total correlation
per qubit from local measurements. As explained in
Subsubsection~\ref{sec:vanishing-correlations}, the two-site limit
alone generally leaves the average entropy in
\eqref{eq:correlation-density} undetermined. Here
all the minimizers \(\sigma_\varphi\) have the same eigenvalues
\(1-s_*,s_*\) by Theorem~\ref{thm:faithful-separation}. Thus for fixed \(b,\delta\)
the average entropy is known, and the limiting one-site state
\(\bar\sigma_\mu\) alone suffices. Indeed, \eqref{eq:correlation-density}
gives
\begin{equation}\label{eq:qubit-total-correlation}
 \lim_{j\to\infty} T_{n_j}
 =S(\bar\sigma_\mu)-h(s_*),\qquad
 \bar\sigma_\mu=\int_0^{2\pi}\sigma_\varphi\,\mu(\dd\varphi).
\end{equation}

We relate this value to the covariances of measurements on two qubits.
All \(\sigma_\varphi\) have the same diagonal entries, so measuring
in the source eigenbasis cannot detect phase fluctuations. The Pauli
observables
\[
 X=\ket0\bra1+\ket1\bra0,\qquad
 Y=-i\ket0\bra1+i\ket1\bra0
\]
have expectations \(2c\cos\varphi\) and \(2c\sin\varphi\) in
\(\sigma_\varphi\). After acceptance, we measure \(X\) on each of
two qubits in one setting and \(Y\) on each of two in another.
By \eqref{eq:two-site-variance}, the limiting covariances are the
variances of these expectations under \(\mu\). Writing
\(m_1=\E[e^{i\Phi}]\), we obtain
\begin{equation}\label{eq:phase-sum}
 \begin{aligned}
 G_\mu&:=\lim_{j\to\infty}[\Gamma_{n_j}(X)+\Gamma_{n_j}(Y)]\\
 &=4c^2\bigl(\operatorname{Var}_\mu(\cos\Phi)
          +\operatorname{Var}_\mu(\sin\Phi)\bigr)
 =4c^2(1-|m_1|^2).
 \end{aligned}
\end{equation}
Here the last equality uses \(\cos^2\Phi+\sin^2\Phi=1\).
Since \(1-|m_1|^2=\E|e^{i\Phi}-m_1|^2\), these two observables
suffice to detect correlations for every phase law that is not a
point mass.

The same moment \(m_1\) determines the one-site state. Its matrix
and smaller eigenvalue are
\[
 \bar\sigma_\mu=
 \begin{pmatrix}1-\delta&c\overline{m_1}\\ cm_1&\delta\end{pmatrix},
 \qquad
 s_\mu=\frac{1-\sqrt{(1-2\delta)^2+4c^2|m_1|^2}}{2}.
\]
Using \(c^2=(\delta-s_*)(1-\delta-s_*)\) in \eqref{eq:phase-sum}
gives \((1-2s_\mu)^2=(1-2s_*)^2-G_\mu\). Hence
\eqref{eq:qubit-total-correlation} becomes
\begin{equation}\label{eq:qubit-from-pairs}
 \lim_{j\to\infty}T_{n_j}
 =h\left(\frac{1-\sqrt{(1-2s_*)^2-G_\mu}}{2}\right)-h(s_*).
\end{equation}
As \(G_\mu\) increases from \(0\) to \(4c^2\), \(s_\mu\) increases
from \(s_*\) to \(\delta<1/2\). Since \(h\) is strictly increasing
on this interval, a larger covariance sum implies a strictly larger
limiting total correlation per qubit for the same \(b,\delta\).

For the uniform law \(\mu_0\) of Theorem~\ref{thm:phase-uniform},
\(m_1=0\). For \(\mu_\kappa\), the one-site state in
Theorem~\ref{thm:phase-bias} gives \(cm_1=\kappa c/2\), so
\(m_1=\kappa/2\). Substituting into \eqref{eq:phase-sum} yields
\[
 G_{\mu_0}=4c^2,\qquad G_{\mu_\kappa}=(4-\kappa^2)c^2.
\]
Both are positive. By \eqref{eq:qubit-from-pairs}, the nonuniform
law gives a strictly smaller limiting total correlation per qubit.
Alternating the designs as described after Theorem~\ref{thm:phase-bias}
therefore prevents \(T_n\) from converging.

\subsection{Acceptance exponents and comparison with direct counting}
\label{sec:qubit-exponents}

Subsection~\ref{sec:qubit-correlations} shows that above the threshold
the limiting correlations depend on the limiting distribution of
the phase on the circle of minimizers. By
\eqref{eq:tomographic-success-exponent}, the acceptance exponent
depends only on the minimum value of the reverse relative entropy.
We compare this exponent with the value attained by
\(\bar\sigma_\delta\), the best diagonal state for the same
\(\delta\).

For fine-grained highest-weight tomography, let
\(p_n^{\mathrm{tom}}=\Prb_\rho(E_n^{\mathrm{tom}})\), with \(E_n^{\mathrm{tom}}\) defined in Subsection~\ref{sec:qubit-limits}.
The interior condition verified in Subsection~\ref{sec:qubit-limits}
allows us to combine \eqref{eq:tomographic-success-exponent} with
Theorem~\ref{thm:faithful-separation} to obtain
\[
 a_{\mathrm{tom}}:=\lim_{n\to\infty}-\frac1n\log p_n^{\mathrm{tom}}
 =\min_{\sigma\in\mathcal C_\delta}\DR(\sigma\|\rho)
 =\mathcal J_{b,\delta}(s_*).
\]
Here \(\mathcal J_{b,\delta}\) is defined in \eqref{eq:faithful-rate-function}. This identity holds for every allowed sequence of designs, including the
alternating sequence for which \(T_n\) fails to converge.

The minimum over diagonal states has a direct interpretation as an
acceptance exponent. Indeed, each diagonal state
\(\tau_t=\diag(1-t,t)\) commutes with \(\rho\), so
\(\DR(\tau_t\|\rho)=\binD(t\|b)\). This is also the rate function
for the frequency of outcome \(1\) when the qubits are measured
individually in the source eigenbasis. This frequency and the
diagonal entry \(\langle1|\widehat\rho_n|1\rangle\) obtained from
tomography both estimate the probability \(b\) of outcome \(1\).
We therefore compare the two procedures by imposing the same upper
bound \(\delta\) on these two estimates.

In \emph{direct counting}, we measure each qubit of \(\rho^{\otimes n}\)
separately in the source eigenbasis \(\{\ket0,\ket1\}\). The outcomes
\(Y_1,\ldots,Y_n\) are independent Bernoulli variables with parameter
\(b\). Writing \(J_n=\sum_{i=1}^nY_i\), we accept the sample if
\(J_n/n\le\delta\). Denote this event by \(E_n^{\mathrm{count}}\)
and its probability by \(p_n^{\mathrm{count}}\). Since
\(\binD(t\|b)\) decreases strictly on \([0,\delta]\) for \(\delta<b\),
Sanov's theorem~\cite{CT} gives
\[
 a_{\mathrm{count}}:=\lim_{n\to\infty}-\frac1n\log p_n^{\mathrm{count}}
 =\min_{0\le t\le\delta}\binD(t\|b)
 =\binD(\delta\|b)=\mathcal J_{b,\delta}(\delta).
\]

For \(\delta\le\delta_c(b)\), Theorem~\ref{thm:faithful-separation}
gives \(s_*=\delta\), so the two exponents coincide.
For \(\delta>\delta_c(b)\), the unique minimizer \(s_*\) of
\(\mathcal J_{b,\delta}\) satisfies \(s_*<\delta\). Hence
\[
 \lim_{n\to\infty}\frac1n\log
 \frac{p_n^{\mathrm{tom}}}{p_n^{\mathrm{count}}}
 =a_{\mathrm{count}}-a_{\mathrm{tom}}
 =\binD(\delta\|b)-\mathcal J_{b,\delta}(s_*)>0.
\]
Above the threshold, the acceptance probability is therefore
exponentially larger for tomography than for direct counting.

For direct counting, the same minimization also gives the limiting
conditional state. Under \(E_n^{\mathrm{count}}\), the frequency
\(J_n/n\) converges in probability to \(\delta\), and for each fixed
\(k\) the joint law of the first \(k\) outcomes converges to the
product of \(k\) Bernoulli laws with parameter \(\delta\)
by the classical conditional limit theorem~\cite{Csiszar,CT}.
For each recorded string \(y^n\), the projective measurements leave
the qubits in the product state \(\bigotimes_{i=1}^n\proj{y_i}\).
When only the acceptance decision is retained, the reduced state
\(\omega_{n,\mathrm{count}}^{(k)}\) of the first \(k\) qubits is
diagonal with entries given by this conditional joint law. It
therefore converges in trace norm to \(\bar\sigma_\delta^{\otimes k}\).
The outcome law and the event are permutation invariant, so the
conditional state is as well. By Corollary~\ref{cor:vanishing},
all two-site covariances
and the total correlation per qubit tend to zero. Tomography gives
the same product limit for \(\delta\le\delta_c(b)\). Above the
threshold, the uniform phase mixture still has the same one-site
state \(\bar\sigma_\delta\), yet its limiting covariance sum for
\(X\) and \(Y\) is \(4c^2>0\) by \eqref{eq:phase-sum}.

To see whether the decrease in the minimum above the threshold
depends on the choice of relative entropy, we keep
\(\mathcal C_\delta\) fixed and minimize the Umegaki relative
entropy. By \eqref{eq:reversebounds}, the two relative entropies
agree on diagonal states. We determine whether non-diagonal states
can lower the Umegaki minimum below \(\binD(\delta\|b)\).

For \(\sigma\in\mathcal C_\delta\), set \(t=\langle1|\sigma|1\rangle\).
If \(t>0\), the diagonal operator \(\log\tau_t-\log\rho\) has the
same expectation in \(\sigma\) and \(\tau_t\). If \(t=0\),
positivity forces \(\sigma=\tau_0=\proj0\). In both cases,
\[
 D(\sigma\|\rho)=D(\sigma\|\tau_t)+D(\tau_t\|\rho)
 =D(\sigma\|\tau_t)+\binD(t\|b).
\]
The first term is nonnegative and vanishes exactly when
\(\sigma=\tau_t\). The second has its unique minimum at \(t=\delta\).
Thus \(\bar\sigma_\delta\) is the unique Umegaki minimizer and
\[
 \min_{\sigma\in\mathcal C_\delta}D(\sigma\|\rho)
 =\min_{\substack{\sigma\in\mathcal C_\delta\\ \sigma\ \mathrm{diagonal}}}
   \DR(\sigma\|\rho)
 =a_{\mathrm{count}}=\binD(\delta\|b).
\]
The tomographic exponent falls below this common value precisely
when the minimizers of the reverse relative entropy form a circle.
For the same \(b\) and \(\delta>\delta_c(b)\), the two design
sequences in Theorems~\ref{thm:phase-uniform} and~\ref{thm:phase-bias}
give different limiting one-site states and different limiting
values of the total correlation per qubit. Alternating the two
sequences preserves their common acceptance exponent even though
neither the one-site state nor the total correlation per qubit
converges.

\section{Growing-block conditional limits}\label{sec:growing}

\subsection{A criterion for growing-block convergence}
\label{sec:growing-criterion}

Section~\ref{sec:qubit} showed that with several minimizers even
the one-site conditional state can fail to converge. Suppose now
that the minimizer \(\sigma_*\) is unique. Under an admissible
acceptance rule, Theorem~\ref{thm:general}(a) gives a product limit
\(\sigma_*^{\otimes k}\) on every fixed block of size \(k\).
We seek a necessary and sufficient concentration condition
for this trace-norm approximation on sublinear growing blocks.

As shown in Subsection~\ref{sec:conditional-correlations}, the total
correlation per system then vanishes, as does the relative entropy
per system in \eqref{eq:quasi-independence} for a faithful \(\sigma_*\).
Neither conclusion guarantees a product approximation on the full
sample. In particular, we investigate whether \(k=o(n)\) suffices
regardless of how the constraint is imposed.

Let \(\nu_n\) be the conditional law of the estimate and \(\omega_n^{(k)}\)
the post-measurement state of the first \(k\) systems given acceptance,
both as defined in \eqref{eq:tomographic-conditioned-quantities}. By \eqref{eq:bridge},
the trace-norm distance between \(\omega_n^{(k)}\) and the mixture
\begin{equation}\label{eq:blockmix}
 \mu_n^{(k)}:=\int \sigma^{\otimes k}\,\nu_n(\dd\sigma)
\end{equation}
is at most \(K_d k/n\), where \(K_d\) is defined in \eqref{eq:typeidentities}. Thus for \(k=o(n)\), \(\omega_n^{(k)}\) approaches the target
product if and only if \(\mu_n^{(k)}\) does. In this mixture a
single draw of \(\sigma\) specifies the state of all \(k\) copies.

\phantomsection\label{not:fidelity}
For a single product, the dependence on \(k\) is explicit in terms
of the root fidelity \(f\) and purified distance \(P\), defined by
\begin{equation}\label{eq:purified}
 f(\sigma,\tau)=\|\sqrt{\sigma}\sqrt{\tau}\|_1,\qquad
 P(\sigma,\tau)=\sqrt{1-f(\sigma,\tau)^2}.
\end{equation}
The bounds \(P(\sigma,\tau)^2\le\norm{\sigma-\tau}\le2P(\sigma,\tau)\)
\cite{FuchsVanDeGraaf} show that the purified distance vanishes
exactly when the trace-norm distance does.
Multiplicativity of the root fidelity gives the identity
\[
 P(\sigma^{\otimes k},\sigma_*^{\otimes k})^2
 =1-\bigl(1-P(\sigma,\sigma_*)^2\bigr)^k.
\]
If \(P(\sigma_k,\sigma_*)=c/\sqrt{k}\) for fixed \(c>0\), the
squared purified distance between the products tends to
\(1-e^{-c^2}>0\). It remains to determine whether averaging can
bring the mixture close to \(\sigma_*^{\otimes k}\) when estimates
at least this far from \(\sigma_*\) retain a positive share of the
conditional probability.

\begin{theorem}[Criterion for product convergence]
\label{thm:growing-criterion}
Let \(\rho\in\mathcal D_d\) and let \(\mathcal C\subseteq\mathcal D_d\)
be nonempty and closed. Suppose that \(\DR(\cdot\|\rho)\) attains
its finite minimum over \(\mathcal C\) at a unique state \(\sigma_*\).
Suppose that the fine-grained instrument is applied to
\(\rho^{\otimes n}\) with an admissible acceptance rule in the sense of \eqref{eq:acceptance-set-containment} and \eqref{eq:rate-recovery}.
Let \(\nu_n\) and \(\omega_n^{(k)}\) be as in \eqref{eq:tomographic-conditioned-quantities}.
For any sequence of block sizes \(k_n\) tending to infinity with
\(k_n=o(n)\), the following statements are equivalent.
\begin{enumerate}
\renewcommand{\labelenumi}{(\roman{enumi})}
\item The convergence
\[
 \norm{\omega_n^{(k_n)}-\sigma_*^{\otimes k_n}}\longrightarrow0
\]
holds as \(n\) tends to infinity.
\item The convergence
\begin{equation}\label{eq:growing-criterion}
 k_n P(\widehat\rho_n,\sigma_*)^2\longrightarrow0
\end{equation}
holds in probability under \(\nu_n\).
\end{enumerate}
\end{theorem}

The concentration bound \eqref{eq:tomographic-concentration}
applies to each fixed neighborhood of \(\sigma_*\). Condition~(ii)
requires concentration in shrinking neighborhoods. For every
\(\epsilon>0\), the convergence
\[
 \Prb_\rho\left\{P(\widehat\rho_n,\sigma_*)\ge
 \frac{\epsilon}{\sqrt{k_n}}\,\middle|\,\text{accept}\right\}
 \longrightarrow0
\]
must hold. Thus averaging cannot remove the need for concentration
on this scale.

The necessity proof uses a distance bound that also applies to singular reference states.

\begin{auxlemma}[Purified distance and support]\label{aux:support}
For states \(\sigma,\tau\), let \(\Pi\) project onto the support of
\(\tau\), let \(\lambda\) be the smallest positive eigenvalue of \(\tau\), and set
\(v=\Tr[(I-\Pi)\sigma]\). Then the distance in \eqref{eq:purified} satisfies
\begin{equation}\label{eq:support}
 P(\sigma,\tau)^2\le v+\lambda^{-1}\|\sigma-\tau\|_{\mathrm{HS}}^2.
\end{equation}
\end{auxlemma}
\begin{proof}
Since \(f(\sigma,\tau)\ge
\Tr(\sqrt{\sigma}\sqrt{\tau})\), we obtain
\[
 P(\sigma,\tau)^2
 \le 2\bigl(1-\Tr\sqrt{\sigma}\sqrt{\tau}\bigr)
 =\|\sqrt{\sigma}-\sqrt{\tau}\|_{\mathrm{HS}}^2
 \le v+\lambda^{-1}\|\sigma-\tau\|_{\mathrm{HS}}^2,
\]
where the last inequality follows by taking matrix elements
between eigenvectors \(u_i\) of \(\sigma\) and \(w_j\) of \(\tau\)
with eigenvalues \(s_i\) and \(t_j\). Each term in the squared
Hilbert--Schmidt norm is
\((\sqrt{s_i}-\sqrt{t_j})^2|\langle u_i,w_j\rangle|^2\).
The terms with \(t_j=0\) sum to \(v\). For \(t_j>0\), the bound
\(t_j\ge\lambda\) gives
\[
 (\sqrt{s_i}-\sqrt{t_j})^2
 =\frac{(s_i-t_j)^2}{(\sqrt{s_i}+\sqrt{t_j})^2}
 \le \frac{(s_i-t_j)^2}{\lambda}.
\]
For faithful \(\tau\), the bound with \(v=0\) also shows that
\(P(\sigma,\tau)\) is comparable to \(\norm{\sigma-\tau}\).
\end{proof}

\begin{proof}[Proof of Theorem~\ref{thm:growing-criterion}]
\proofstep{1}{Prove sufficiency by bounding the mixture error}
We allow any reference state
\(\tau\) so that the bound also applies to the moving minimizer in
Subsection~\ref{sec:growing-moments}. Proposition~\ref{prop:bridge}
bounds the error in replacing the block by the mixture. Convexity
of the trace norm and the fidelity bounds above then give
\begin{equation}\label{eq:growing-fidelity}
 \norm{\omega_n^{(k)}-\tau^{\otimes k}}
 \le K_d\frac{k}{n}
 +2\int \sqrt{1-(1-P(\sigma,\tau)^2)^k}\,\nu_n(\dd\sigma).
\end{equation}
For \(k=k_n\) and \(\tau=\sigma_*\), the integrand is at most
\(\min\{1,\sqrt{k_n}\,P(\sigma,\sigma_*)\}\) since
\(1-(1-t)^k\le kt\) for \(0\le t\le1\). By (ii) it tends to zero
in probability under \(\nu_n\). Boundedness gives convergence of
the integral to zero, and \(k_n=o(n)\) controls the first term.

\proofstep{2}{Recover the first two moments of a test probability}
Conversely, assume (i). To prove (ii), write \(k=k_n\) and
\(\tau=\sigma_*\).
By Proposition~\ref{prop:bridge}, the trace-norm distance between
\(\mu_n^{(k)}\) and \(\tau^{\otimes k}\) tends to zero. We use binary
tests to compare these two states. The tests play no role in the
tomography or the acceptance rule.

A single test probability can conceal deviations in opposite
directions when averaged over \(\sigma\). To control its second
moment as well, we apply the same test to two disjoint groups of
\(m=\lfloor k/2\rfloor\) sites. On each site we measure
\(\{E,I-E\}\) with \(0<E<I\). Write \(q=\Tr(E\sigma)\) and
\(t=\Tr(E\tau)\). A group passes if the frequency of outcome \(E\)
is at least \(t\). Under \(\sigma^{\otimes m}\) its passing
probability is
\[
 g_m(q)=\Prb\{\operatorname{Bin}(m,q)\ge mt\}.
\]
In the mixture the groups are independent given \(\sigma\).
The probabilities that the first group passes and that both pass
are therefore \(\E_{\nu_n}[g_m(q)]\) and \(\E_{\nu_n}[g_m(q)^2]\).
Under \(\tau^{\otimes k}\) they are \(g_m(t)\) and \(g_m(t)^2\).
Each difference is bounded by half the trace-norm distance between
the states. We therefore obtain
\[
 \E_{\nu_n}[g_m(q)^j]=g_m(t)^j+o(1),\qquad j=1,2.
\]
Expanding the square shows that
\(\E_{\nu_n}[(g_m(q)-g_m(t))^2]\) tends to zero.

\proofstep{3}{Control the trace-norm error on the scale \(k^{-1/2}\)}
To detect deviations of \(q\) from \(t\) on the scale of the
standard deviation of the frequency, fix \(\epsilon>0\) and set
\(q_m^\pm=t\pm\epsilon/\sqrt m\). Since \(0<t<1\), the binomial
variance \(m q_m^\pm(1-q_m^\pm)\) grows linearly in \(m\).
Let \(\Phi\) denote the standard normal distribution function.
Under \(q_m^\pm\), the standardized threshold is
\(\sqrt m(t-q_m^\pm)/\sqrt{q_m^\pm(1-q_m^\pm)}\).
The passing probability is the upper tail at this threshold.
By the central limit theorem for triangular arrays of independent
bounded summands, the convergence
\[
 g_m(q_m^\pm)\longrightarrow
 \Phi\left(\frac{\pm\epsilon}{\sqrt{t(1-t)}}\right)
\]
holds for either sign, while \(g_m(t)\) tends to \(1/2\).
By monotonicity, \(|g_m(q)-g_m(t)|\) is bounded away from zero
whenever \(\sqrt m\,|q-t|\ge\epsilon\) for large \(m\).
The mean-square bound therefore implies that
\(\sqrt m(q-t)\) tends to zero in \(\nu_n\)-probability.

Finitely many such effects \(E_j\) span the Hermitian matrices.
For example, one can take \(I/2\) and small perturbations of \(I/2\)
along a basis of traceless Hermitian matrices.
By equivalence of norms there is a constant \(C\) such that
\[
 \norm{\sigma-\tau}\le C\max_j|\Tr[E_j(\sigma-\tau)]|.
\]
Since \(k/m\) tends to two, the convergence
\[
 \sqrt{k}\,\norm{\sigma-\tau}\longrightarrow0
\]
holds in probability under \(\nu_n\).

\proofstep{4}{Control the weight outside the support and conclude necessity}
For a singular \(\tau\), even a weight of order \(1/k\) outside
its support can be detected on \(k\) sites. Let \(\Pi\) project
onto this support and set \(v=\Tr[(I-\Pi)\sigma]\).
The test \(\Pi^{\otimes k}\) succeeds with probability one under
\(\tau^{\otimes k}\) and with probability \((1-v)^k\) under
\(\sigma^{\otimes k}\). For \(v=c/k\) with fixed \(c>0\), \(\sqrt{k}v\) vanishes but the failure probability \(1-(1-v)^k\) tends to \(1-e^{-c}\). Trace-norm convergence of the mixture
therefore implies that \(\E_{\nu_n}[(1-v)^k]\) tends to one.
Since \((1-v)^k\le e^{-kv}\), for every \(\epsilon>0\) we have
\[
 (1-e^{-\epsilon})\,\nu_n\{\sigma:kv\ge\epsilon\}
 \le 1-\E_{\nu_n}[(1-v)^k].
\]
Thus \(kv\) tends to zero in \(\nu_n\)-probability. For faithful
\(\tau\) this holds trivially since \(v=0\).

Let \(\lambda\) be the smallest positive eigenvalue of \(\tau\).
By Lemma~\ref{aux:support}, \(kP(\sigma,\tau)^2\) is bounded above by
\(kv+\lambda^{-1}k\norm{\sigma-\tau}^2\). Both terms tend to zero
in \(\nu_n\)-probability, proving \eqref{eq:growing-criterion}.
\end{proof}

For a faithful reference state, Appendix~\ref{app:growing-relative-entropy}
gives sufficient conditions for the block relative entropy itself
to tend to zero.

\subsection{Dependence of the block size on the conditioning problem}
\label{sec:growing-scales}

Theorem~\ref{thm:growing-criterion} specifies the concentration
needed for a given sublinear block size. We distinguish the
existence of a growing block-size sequence for each conditioning
problem from the existence of a single sequence valid for all such
problems. The fixed-block limit in Theorem~\ref{thm:general}(a)
suffices for the first existence statement, without a quantitative
concentration estimate.

\begin{corollary}[Existence of a growing block size]
\label{cor:growing-existence}
Suppose the source, constraint and measurement satisfy the assumptions
of Theorem~\ref{thm:growing-criterion}, including uniqueness of the
minimizer and admissibility of the acceptance rule. There exists a
sequence of block sizes \(k_n\) tending to infinity with \(k_n=o(n)\)
such that the convergence
\[
 \norm{\omega_n^{(k_n)}-\sigma_*^{\otimes k_n}}\longrightarrow0
\]
holds as \(n\) tends to infinity.
\end{corollary}
\begin{proof}
For each fixed block size \(m\), \eqref{eq:tomographic-state-limit}
allows us to choose \(n_m\ge m^2\) so large that
\[
 \norm{\omega_n^{(m)}-\sigma_*^{\otimes m}}\le\frac1m
 \qquad\text{for all }n\ge n_m.
\]
We take the \(n_m\) strictly increasing and set \(k_n=m\) for
\(n_m\le n<n_{m+1}\). Then \(k_n\) tends to infinity, while both
\(k_n/n\le m/n_m\) and the trace-norm error are at most \(1/m\).
\end{proof}

The thresholds \(n_m\) depend on the conditioning problem.
The next theorem shows why no single growing sequence can work
in general. The first construction exploits the freedom to choose
the design for a fixed constraint. The second shows that a constraint
can cause failure for every allowed design.

\begin{theorem}[No universal growing block size]
\label{thm:growing-no-universal}
For every sequence of block sizes \(1\le k_n\le n\) tending to
infinity, there exist admissible conditioning problems with a
faithful source and a unique faithful minimizer \(\sigma_*\) such
that the convergence
\[
 \norm{\omega_n^{(k_n)}-\sigma_*^{\otimes k_n}}\longrightarrow 2
\]
holds along a subsequence. Both of the following constructions
have this property.
\begin{enumerate}
 \item\label{item:no-universal-qubit} A single qubit moment equality is fixed independently of
 \(k_n\) and imposed exactly. The sequence of designs may depend
 on \(k_n\).
 \item\label{item:no-universal-qutrit} A compact qutrit constraint \(\mathcal C\) is chosen for the
 prescribed sequence and then held fixed. With
 \(\mathcal C_n=\{\sigma:\dist_1(\sigma,\mathcal C)\le n^{-1/3}\}\),
 the conclusion holds for every sequence of allowed~designs.
\end{enumerate}
\end{theorem}

Appendix~\ref{app:growing-counterexamples} proves both claims.
For \(\rho=I/2\), the qubit constraint \(\Tr(\sigma X)=a_0\)
fixes the expectation of the Pauli observable \(X\) at a value
\(a_0\in(0,1)\). The constraint has empty interior, so
\eqref{eq:interior-rate} does not apply. As in the qubit example in
Subsection~\ref{sec:conditional-limit}, exactly one available estimate
satisfies the equality at each sufficiently large \(n\). There the
estimate stays away from \(\sigma_*\), so rate recovery fails. Here
it approaches \(\sigma_*\) and recovers the minimum rate. This gives
the product limit on every fixed block, but convergence is too slow
for the prescribed growing blocks.

For \(\rho=I/3\), the qutrit constraint is enlarged by \(n^{-1/3}\)
as in Theorem~\ref{thm:gibbs}. At selected sample sizes, estimates
farther from \(\sigma_*\) then attain a lower rate than those in
a shrinking neighborhood of \(\sigma_*\). The construction makes
the rate gap large enough that the exponential decay in
\eqref{eq:conditionalbound} outweighs the polynomial factor \(L_n^2\).
Thus the conditional probability of that neighborhood tends to zero
along the chosen subsequence for every allowed design. With conditional
probability tending to one, the estimates \(\sigma\) give a larger mean
for a common observable than \(\sigma_*\) does. On a subblock of the
corresponding product states, this gap dominates the standard
deviation of the sample mean uniformly over those estimates.

Although no universal growing block size exists, one can still choose
\(k_n\) explicitly for a given conditioning problem. To do so, we bound
the distance from \(\sigma_*\) on a set of conditional probability
at least \(1-1/n\). By \eqref{eq:conditionalbound}, we can use the
available accepted estimates with rates close to the minimum
\(a_n(\mathcal C_n)\) in \eqref{eq:finite-grid-minimum}.
With \(L_n\) from \eqref{eq:prefactor}, the available set \(\widehat\Sigma_n\)
from \hyperref[not:available]{Subsection~\ref*{sec:typeprobabilities}} and \(P\) from \eqref{eq:purified}, set
\(h_n=(2\log L_n+\log n)/n\) and define
\[
 \mathcal S_n=\{\sigma\in\mathcal C_n\cap\widehat\Sigma_n:
                  \DR(\sigma\|\rho)\le a_n(\mathcal C_n)+h_n\},
 \qquad r_n=\max_{\sigma\in\mathcal S_n}P(\sigma,\sigma_*).
\]
For all sufficiently large \(n\), the minimum is finite by
\eqref{eq:acceptance-rate-limit}, so \(\mathcal S_n\) is nonempty.
The choice of \(h_n\) gives
\(\nu_n(\states\setminus\mathcal S_n)\le L_n^2 e^{-nh_n}=1/n\).

Polynomial growth of \(L_n\) ensures that \(h_n\) tends to zero.
By asymptotic feasibility every limit point of estimates in
\(\mathcal S_n\) belongs to \(\mathcal C\), and by lower semicontinuity
and \eqref{eq:acceptance-rate-limit} it attains the minimum rate.
Uniqueness and compactness therefore force \(r_n\) to tend to zero.

For \(\tau=\sigma_*\), the integrand in \eqref{eq:growing-fidelity}
is at most \(\sqrt{k}\,r_n\) on \(\mathcal S_n\) and at most one
elsewhere. Splitting the integral gives
\begin{equation}\label{eq:growing-sublevel-bound}
 \norm{\omega_n^{(k)}-\sigma_*^{\otimes k}}
 \le K_d\frac{k}{n}+2\sqrt{k}\,r_n+2/n .
\end{equation}
Thus \(k_n=o(n)\) suffices if \(k_n r_n^2\) tends to zero.
For example, \(k_n=\lfloor\min\{\sqrt n,1/r_n\}\rfloor\) works
for large \(n\), with \(1/0=+\infty\). This choice depends on the
problem through \(r_n\) and need not be sharp. We next determine
the exact range of block sizes for a class of moment constraints.

\subsection{Sharp block sizes for regular moment constraints}
\label{sec:growing-moments}

Theorem~\ref{thm:growing-no-universal} shows that no universal
growing block size exists even with shrinking acceptance
neighborhoods. We now restrict the target set to regular moment
constraints and determine the sharp range of block sizes for every
allowed design sequence. By Theorem~\ref{thm:general}(a), all admissible
windows around a constraint with a unique minimizer give the same
fixed-block product limit. On growing blocks, however, the window
width can affect the approximation to the limiting product.

When a tolerance is allowed, the minimizer \(\sigma_{*,n}\) of the
reverse relative entropy over the acceptance set \(\mathcal C_n\) may
differ from the minimizer \(\sigma_*\) over the target set \(\mathcal C\).
Theorem~\ref{thm:polyhedral-moments} establishes uniqueness of
\(\sigma_{*,n}\) for large \(n\). To approximate the block by
\(\sigma_{*,n}^{\otimes k}\), we control the conditional mean of the
squared purified distance \(P(\widehat\rho_n,\sigma_{*,n})^2\)
with \(P\) as in \eqref{eq:purified}. To replace this product by
\(\sigma_*^{\otimes k}\), we must also control the deterministic
displacement \(P(\sigma_{*,n},\sigma_*)\).

\phantomsection\label{not:windows}
For fixed Hermitian observables \(A_j\), \(1\le j\le m\), write
\(m_j(\sigma)=\Tr(A_j\sigma)\). The left column below defines the
target constraints. Under fine-grained highest-weight tomography,
we accept the sample if the estimate satisfies the corresponding
conditions in the right column, with tolerance \(w_j b_n\).
\begin{equation}\label{eq:momenttable}
 \begin{array}{cc}
  \text{Target constraint } \mathcal C
    & \text{Acceptance set } \mathcal C_n \\[2pt]
  m_j(\sigma)\ge a_j & m_j(\sigma)\ge a_j-w_j b_n \\
  m_j(\sigma)=a_j & \lvert m_j(\sigma)-a_j\rvert\le w_j b_n .
 \end{array}
\end{equation}
An upper bound takes the first form after reversing signs.
We assume that \(\mathcal C\) contains a faithful state satisfying
all inequalities strictly. The input is \(\rho^{\otimes n}\) with
\(\rho>0\) and \(\rho\notin\mathcal C\).

The common scale \(b_n\ge0\) tends to zero. The weights \(w_j\)
are fixed, nonnegative for inequalities and positive for equalities.
With inequalities alone we may take \(b_n=0\). If any equality is
present, we assume \(b_n\ge c/n\) eventually for a sufficiently large
constant \(c\) depending on the problem and the weights.

The qubit example in Subsection~\ref{sec:conditional-limit} illustrates
why the scale \(1/n\) arises for equalities. For a target minimizer
\(\sigma_*\), Lemma~\ref{lem:recovery} provides estimates \(\widetilde\sigma_n\) satisfying
\eqref{eq:recovery} with \(\tau=\sigma_*\). For each equality this gives
\[
 |m_j(\widetilde\sigma_n)-a_j|
 \le \|A_j\|_\infty\norm{\widetilde\sigma_n-\sigma_*}
 \le \kappa_d\|A_j\|_\infty/n .
\]
Thus \(c w_j\ge\kappa_d\|A_j\|_\infty\) for each equality ensures
that these estimates satisfy all the equality windows. The bound
alone does not guarantee \(m_j(\widetilde\sigma_n)\ge a_j\) when
\(m_j(\sigma_*)=a_j\) and \(w_j=0\).

Since \(b_n\to0\), asymptotic feasibility holds. For fixed blocks,
Theorem~\ref{thm:general}(a) then requires only one sequence of accepted
estimates recovering the minimum rate. For growing blocks, we need
quantitative control of concentration. Lemma~\ref{aux:moments}
uses the width assumption to bound from below the total probability
of accepted estimates near \(\sigma_{*,n}\) for every allowed design.

To determine how tightly those estimates concentrate, we need the
local growth of the rate both along directions preserving the
constrained moments and along directions changing them.
We assume that \(\sigma_*\) is unique and faithful and that
\(\DR(\cdot\|\rho)\) is \(C^2\) near \(\sigma_*\) in the trace-one
affine space. At repeated eigenvalues faithfulness alone does not
ensure this smoothness.
An inequality is \emph{active} if
\(m_j(\sigma_*)=a_j\). Let \(J\) index the equalities and active
inequalities, with \(r=|J|>0\). We impose three conditions on
the space of traceless Hermitian perturbations \(X\).
\begin{enumerate}
\item\label{cond:independence} \emph{Independence.} The functionals \(X\mapsto\Tr(A_jX)\),
  \(j\in J\), are linearly independent.
\item\label{cond:variation} \emph{First-order variation.} The derivative of
  \(\DR(\cdot\|\rho)\) at \(\sigma_*\) is a linear combination of
  these functionals. The coefficients are strictly positive for
  active lower bounds and nonzero for~\mbox{equalities}.
\item\label{cond:curvature} \emph{Curvature.} The Hessian of \(\DR(\cdot\|\rho)\) at
  \(\sigma_*\) is positive definite on the subspace of perturbations
  satisfying \(\Tr(A_jX)=0\) for every \(j\in J\).
\end{enumerate}
Independence allows the moments in \(J\) to vary separately.
The first-order coefficients select the minimizing endpoints
of the windows, with a positive coefficient favoring the lower
endpoint. The rate increases to first order on moving inward
from such an endpoint. Along directions preserving all moments
in \(J\), the first derivative vanishes and the increase is
quadratic.

\begin{theorem}[Sharp block sizes for moment constraints]
\label{thm:polyhedral-moments}
Let \(\rho>0\) lie outside \(\mathcal C\). Consider the windows in \eqref{eq:momenttable} under
the feasibility and width assumptions stated immediately below that display.
Assume that the minimizer \(\sigma_*\) is unique and faithful,
that the rate is \(C^2\) near \(\sigma_*\), and that \(r=|J|>0\).
Suppose conditions~\ref{cond:independence}--\ref{cond:curvature} above hold.
For every design sequence allowed in Subsection~\ref{sec:typeprobabilities},
the acceptance probability \(p_n\) in \eqref{eq:tomographic-conditioned-quantities} is
positive for all sufficiently large \(n\). For such \(n\),
\(\DR(\cdot\|\rho)\) has a unique minimizer \(\sigma_{*,n}\)
over \(\mathcal C_n\), and these minimizers converge to \(\sigma_*\).

For any sequence of integers \(1\le k_n\le n\), the following
statements hold.
\begin{enumerate}
\item For the moving minimizer, the convergence
\begin{equation}\label{eq:moment-moving}
 \norm{\omega_n^{(k_n)}-\sigma_{*,n}^{\otimes k_n}}\longrightarrow0
\end{equation}
holds if and only if \(k_n=o(n)\).
\item For the limiting minimizer, the convergence
\begin{equation}\label{eq:moment-fixed}
 \norm{\omega_n^{(k_n)}-\sigma_*^{\otimes k_n}}\longrightarrow0
\end{equation}
holds if and only if \(k_n=o(n)\) and the product
\(k_n P(\sigma_{*,n},\sigma_*)^2\) tends to zero.
\end{enumerate}
If \(w_j>0\) for some \(j\in J\), then
\(P(\sigma_{*,n},\sigma_*)\asymp b_n\) along the indices with \(b_n>0\).
If all \(w_j\) with \(j\in J\) vanish, \(\sigma_{*,n}=\sigma_*\) for all sufficiently large \(n\).
Whenever \(b_n=0\), the two constraint sets coincide.
Here \(\asymp\) denotes upper and lower bounds up to positive
constant multiples.
\end{theorem}

Theorem~\ref{thm:growing-criterion} assumes \(k_n=o(n)\).
Here this condition is also necessary. To prove sufficiency for the
moving minimizer, Lemma~\ref{aux:moments} first estimates
the acceptance probability and then uses it to bound the conditional
mean squared distance. This gives
\begin{align}
 p_n &\asymp n^{-r/2} e^{-n\DR(\sigma_{*,n}\|\rho)},
 \label{eq:moment-acceptance}\\
 \E_{\nu_n}\!\left[P(\widehat\rho_n,\sigma_{*,n})^2\right]&=O(1/n).
 \label{eq:moment-risk}
\end{align}
By \eqref{eq:growing-fidelity}, the mean squared distance in
\eqref{eq:moment-risk} contributes at most \(O(\sqrt{k/n})\) to the
trace-norm error. On sublinear blocks the remaining question is
whether the two products approach each other. The square of their root
fidelity is \((1-P(\sigma_{*,n},\sigma_*)^2)^{k_n}\), which explains
the extra condition in \eqref{eq:moment-fixed}.

If \(w_j>0\) for some \(j\in J\), the displacement is of order
\(b_n\), so the extra condition is that \(k_nb_n^2\) tend to zero. This is automatic for
\(k_n=o(n)\) when \(b_n=O(n^{-1/2})\). If \(\sqrt n\,b_n\) tends
to infinity, the block size must satisfy \(k_n=o(b_n^{-2})\).

To see why both products require \(k_n=o(n)\), consider a subsequence
on which \(k_n/n\) tends to a positive limit. For any \(j\in J\),
the sum of \(A_j\) over the block has a smaller limiting variance
per site under conditioning than under either product.
A variance gap alone does not rule out trace-norm convergence,
since the squared normalized fluctuation need not be uniformly bounded.
Appendix~\ref{app:moment-layer} truncates this square to distinguish the conditional
state from both products and even from the product of its own marginals.

Nevertheless, \eqref{eq:moment-risk} and convergence of \(\sigma_{*,n}\) to \(\sigma_*\)
give weak convergence of \(\nu_n\) to the point mass at \(\sigma_*\).
Thus \eqref{eq:bridge} gives the fixed-block product limits, and
\eqref{eq:general-relative} with the faithful reference \(\sigma_*\)
gives the vanishing relative entropy per system in \eqref{eq:quasi-independence}.

We can now compare three ways of imposing the same qubit equality.
As in Theorem~\ref{thm:growing-no-universal}, we take \(\rho=I/2\)
and fix \(\Tr(\sigma X)=a_0\). With \(w_1=1\) and \(b_n=n^{-1/3}\),
we accept estimates satisfying
\(\lvert\Tr(\sigma X)-a_0\rvert\le n^{-1/3}\).
Since \(\DR(\sigma\|I/2)=\log 2-S(\sigma)\) increases with the length
of the Bloch vector, the minimizing vector points along the \(X\)-axis
and has the smallest allowed \(X\)-component for large \(n\).
The two minimizers are therefore
\[
 \sigma_*=\tfrac12(I+a_0X),\qquad
 \sigma_{*,n}=\tfrac12\bigl[I+(a_0-n^{-1/3})X\bigr].
\]
Appendix~\ref{app:growing-counterexamples} verifies the regularity
conditions at \(\sigma_*\). With this window, every allowed sequence
of designs gives convergence to \(\sigma_{*,n}^{\otimes k_n}\)
exactly for \(k_n=o(n)\). Since \(k_nb_n^2=k_n/n^{2/3}\), convergence
to \(\sigma_*^{\otimes k_n}\) holds exactly for \(k_n=o(n^{2/3})\).
Reducing the tolerance to \(c/n\) for sufficiently large \(c\)
gives the full sublinear range for both products. Imposing the
equality exactly again allows the failure in
Theorem~\ref{thm:growing-no-universal}.

Uniqueness therefore guarantees a product limit on fixed blocks
without determining how fast the block size can grow. For the
regular moment constraints above, the conditional state on every
sublinear block approaches the tensor power of the moving minimizer.
The displacement of this minimizer determines whether the same
conclusion holds for the limiting minimizer \(\sigma_*\).

\section{Discussion and open problems}\label{sec:conclusion}

The conditional limit theorem relates the local state of the accepted
sample to the distribution of the accepted estimates. This relation
also allows us to study correlations in the full sample and product
approximations on growing blocks.

For permutation-invariant states of fixed local dimension,
two-site mutual information vanishes asymptotically exactly when
total correlation per system does. The connection with quantum
Kac chaos and the entropy estimates of Guo~\cite{Guo} is discussed in
Subsection~\ref{sec:conditional-correlations}. For a general local
limit, the total correlation per system tends to the Holevo information
of its de Finetti measure, extending the entropy formula for the
stationary setting of Ptaszy\'nski et al.~\cite{PCE} to sequences
with no assumed dynamics.

For fine-grained highest-weight tomography, the conditional law of
the accepted estimates supplies the mixing measure and allows
finite-sample bounds even for exponentially rare events. In the
qubit example, two designs give different limiting laws on the same
minimizing circle, with the same acceptance exponent. The sum of two Pauli covariances determines the limiting total correlation per qubit
by \eqref{eq:qubit-from-pairs}. Alternating the designs prevents even
this quantity from converging. Appendix~\ref{app:binary} distinguishes
this dependence on the design from the effect of changing the state
update while keeping the acceptance effect fixed.

A unique minimizer gives a product limit on every fixed block.
The total correlation is then \(o(n)\), which still allows detectable
departures from the product of the one-site marginals on growing
blocks. Under the regularity assumptions of
Subsection~\ref{sec:growing-moments}, these departures persist on every
block containing a fixed positive fraction of the sample.

It remains open which phase distributions on the minimizing circle
can arise from allowed designs. Appendix~\ref{app:bias} shows how
the distribution of directions within order \(1/n\) of the acceptance
boundary can affect the limiting phase law. It would be useful to identify local conditions on
the design near that boundary that guarantee a uniform limiting phase
without explicit phase symmetrization. In particular, it remains
to determine whether exactness of order \(t_n\) with
\(t_n/n\to\infty\) suffices for polynomial-size designs in this example.

A related question concerns the conditional law \(\nu_n\) and block
state \(\omega_n^{(k)}\) defined in \eqref{eq:tomographic-conditioned-quantities}.
Suppose that \(\nu_n\) converges weakly to a distribution \(\nu\) on
the minimizing set \(\mathcal M\) of Subsection~\ref{sec:conditional-limit}.
The problem is to characterize the sequences \(k_n\to\infty\)
for which the following convergence holds.
\[
 \norm{\omega_n^{(k_n)}
 -\int_{\mathcal M}\sigma^{\otimes k_n}\,\nu(\dd\sigma)}
 \longrightarrow 0.
\]
Theorem~\ref{thm:growing-criterion} answers this question for
sublinear blocks when the minimizer is unique. A corresponding
criterion for nontrivial limiting ensembles would extend the
growing-block conditional limit theorem to mixtures of product states.

\section*{Acknowledgement}
M. Hayashi was supported in part by the General R\&D Projects of 1+1+1 CUHK--CUHK(SZ)--GDST Joint Collaboration Fund (Grant No. GRDP2025-022) and the Guangdong 
Provincial Quantum Science Strategic Initiative (Grant No. GDZX2505003).

\section*{Declaration of AI Use}
During the preparation of this manuscript, the authors used ChatGPT (OpenAI)
to assist with mathematical derivations, proof checking, and the organization and
refinement of the exposition. The authors reviewed and verified the AI-assisted
content and take full responsibility for the content of the manuscript.

\newpage
\appendix

\section[Continuity, approximation, and minimization of reverse relative entropy]{Continuity, approximation, and minimization of\\reverse relative entropy}\label{app:recovery}

\subsection{Continuity properties}\label{app:continuity}

The concentration argument in Subsection~\ref{sec:conditional-limit}
uses lower semicontinuity of the reverse relative entropy.
In Lemma~\ref{lem:recovery}, we also use continuity along sequences
of fixed rank to recover the rate of a given state.

\begin{proposition}[Lower semicontinuity and continuity at fixed rank]\label{prop:boundarycontinuity}
For every fixed source \(\rho\), the function \(\DR(\cdot\|\rho)\)
is lower semicontinuous on \(\states\). If \(\rho\) is faithful, it
is continuous on all of \(\states\).

For an arbitrary source, suppose that \(\tau_m\to\tau\),
\(\rank\tau_m=\rank\tau\) eventually, and \(\DR(\tau\|\rho)<\infty\).
Then \(\DR(\tau_m\|\rho)\to\DR(\tau\|\rho)\).
For a singular source, continuity can fail along sequences of
changing rank even if the reverse relative entropy is finite
throughout the sequence and at~its~limit.
\end{proposition}
\begin{proof}
\proofstep{1}{Prove lower semicontinuity}
Given \(\tau_m\to\tau\), we take a subsequence along which the
reverse relative entropy approaches its lower limit. By compactness
of the unitary group, we can pass to a further subsequence on which
the eigenbases, ordered by decreasing eigenvalue, converge.
Each compression determinant lies in \([0,1]\). On
\([0,\infty)\times[0,1]\), the extended-valued function
\((c,x)\mapsto c(-\log x)\) is nonnegative and lower semicontinuous
when its value at \(c=0\) is set to zero. Applying this observation
to the determinant terms in \eqref{eq:reverse} and using continuity
of the entropy proves lower semicontinuity.

\proofstep{2}{Establish continuity at fixed rank}
For faithful \(\rho\), the compression determinants are bounded
away from zero uniformly over eigenbases. Hence every term in
\eqref{eq:reverse} is continuous along convergent eigenbases.
For an arbitrary source and a fixed rank \(r\), finiteness of
\(\DR(\tau\|\rho)\) implies that the compression of \(\rho\) to
\(\supp\tau\) is positive definite by \eqref{eq:transverse}.
Since \(\tau_m\) and \(\tau\) have the same rank for large \(m\),
their support projections converge. The compressions to
\(\supp\tau_m\) therefore remain uniformly positive definite.
The logarithms for \(j\le r\) converge along convergent eigenbases,
and the coefficients for \(j>r\) vanish. In both cases, basis
independence of \eqref{eq:reverse} gives continuity along the full
sequence by the same subsequence argument.

\proofstep{3}{Exhibit discontinuity under a rank change}
To see what can happen when the rank changes, consider
\begin{align*}
 \rho&=\diag(1/2,1/2,0),\qquad v_t=e^{-1/(2t)}e_2+\sqrt{1-e^{-1/t}}e_3,\\
 \sigma_t&=(1-t)\proj{e_1}+t\proj{v_t},\qquad0<t<1/2.
\end{align*}
The leading compression determinants in the eigenbasis $(e_1,v_t,\ldots)$ are $\Delta_1=1/2$ and $\Delta_2=e^{-1/t}/4$. Both \(\DR(\sigma_t\|\rho)\) and \(\DR(\proj{e_1}\|\rho)\) are finite. Direct evaluation gives
\begin{equation}\label{eq:boundarydiscontinuity}
 \DR(\sigma_t\|\rho)=\log2-H(t,1-t)+1\longrightarrow\log2+1,\qquad
 \DR(\proj{e_1}\|\rho)=\log2.
\end{equation}
Thus \(\DR(\cdot\|\rho)\) is discontinuous along this rank-changing sequence.
\end{proof}

\begin{remark}[Support inclusion and finiteness]\label{rem:continuityliterature}
By \eqref{eq:transverse}, the reverse relative entropy can be finite
even without support inclusion. The compression convention
of \cite[Sec.~3]{AD} assumes support inclusion and makes the
second argument positive definite on its support. The fixed-rank
statement in Proposition~\ref{prop:boundarycontinuity} also covers
states whose supports are not contained in \(\supp\rho\).
\end{remark}

\subsection{Proof of Lemma~\ref{lem:recovery}}\label{app:moment-design}

To approximate a state by an estimate in \eqref{eq:estimate}, we must
approximate both its spectrum and its eigenbasis. Rounding controls
the spectrum. For the eigenbasis we need a design entry within
\(O(1/n)\) of any prescribed unitary, up to a scalar phase.
We estimate the mass of each such neighborhood because
Appendix~\ref{app:local-mass} will also need its size.

\begin{auxlemma}[Local mass of a design]\label{aux:angular}
For \(d\ge2\), set \(D_0=d^2-1\) and
equip the projective unitary group \(\mathrm{PU}(d)\) with the
distance \(\min_{|z|=1}\|U-zV\|_{\mathrm{HS}}\). Let
\(\mu_{\mathcal V_n}\) be the image of the uniform distribution on
the design labels of Subsection~\ref{sec:typeprobabilities} in \(\mathrm{PU}(d)\), and let \(\mu_{\mathrm H}\)
denote Haar probability measure.
For some \(R>0\) depending only on \(d\), every allowed design satisfies
\begin{equation}\label{eq:angular-design-mass}
 \mu_{\mathcal V_n}(B(V,R/n))\asymp n^{-D_0}
\end{equation}
uniformly in $V$ for that $R$ and all large $n$.
\end{auxlemma}
\begin{proof}
\proofstep{1}{Match the integral of a localized kernel}
A ball \(B(V,u)\) of small radius \(u\) has Haar measure comparable to \(u^{D_0}\), uniformly in \(V\).
Indeed, the projective distance is locally comparable to the Hilbert--Schmidt norm in traceless Hermitian exponential coordinates, where Haar measure has smooth positive density.
For a center $V$, write
$t=|\Tr(V^\dagger U)/d|^2=\cos^2(\theta/2)$ with $0\le\theta\le\pi$.
The projective distance is $\sqrt{2d(1-\sqrt t)}$, comparable to
$\theta$ on this interval. Choose an integer $a$ with $2a>D_0+2$,
put $m=\lfloor n/a\rfloor+1$, and use the nonnegative kernel
\[
 F_m(\theta)=
 \left[\frac{\sin(m\theta/2)}{m\sin(\theta/2)}\right]^{2a},
\]
with value one at zero. The squared ratio is a normalized
Fej\'er kernel, hence a polynomial of degree \(m-1\) in
\(\cos\theta=2t-1\). Thus \(F_m\) is a polynomial in \(t\) of degree
\(a(m-1)\le n\). Its integrals under \(\mu_{\mathcal V_n}\) and
\(\mu_{\mathrm H}\) coincide by exactness of the design. Indeed,
each \(t^j\) has degree \((j,j)\) in \(U,\overline U\), and multiplication
by \((\sum_i|U_{i1}|^2)^{n-j}=1\) raises this to \((n,n)\).
The kernel has a positive lower bound on $\theta\le 1/m$ and is
bounded above by $\min\{1,(\pi/(m\theta))^{2a}\}$ elsewhere.
Integrating over dyadic shells in Haar measure shows that the
common integral is comparable to $n^{-D_0}$.

\proofstep{2}{Bound the mass of small balls}
The positive lower bound near zero first gives
$\mu_{\mathcal V_n}(B(V,c/n))\le C n^{-D_0}$ for a small fixed $c>0$. Packing
disjoint Haar balls of radius $c/(2n)$ and comparing their
volumes gives a cover of $B(V,u/n)$ by $O_d((1+u)^{D_0})$ balls
of radius $c/n$. The same counting bound holds for large radii
by compactness. Summing the kernel upper bound over dyadic
shells now shows that its integral under $\mu_{\mathcal V_n}$ outside $B(V,R/n)$
is at most $C n^{-D_0}R^{D_0-2a}$. For a sufficiently large
fixed \(R\), the integral inside the ball is at least a constant
times \(n^{-D_0}\). The kernel is at most one, giving the lower bound.
The covering estimate for \(u=R\) gives the matching upper bound.
\end{proof}

\begin{proof}[Proof of Lemma~\ref{lem:recovery}]
For \(d=1\) the claim is immediate. For \(d\ge2\) we use only the
positivity of the mass in \eqref{eq:angular-design-mass}.

\proofstep{1}{Approximate the eigenbasis and spectrum}
For a state \(\tau=V\diag(p)V^\dagger\) with ordered eigenvalues
\(p\), Lemma~\ref{aux:angular} supplies a design entry \(U\) within projective distance
\(R/n\) of \(V\).

We round each \(np_i\) down and add one to
each of the first \(n-\sum_i\lfloor np_i\rfloor\) entries.
This gives a partition \(\lambda\) with
\(\sum_i|p_i-\lambda_i/n|\le d/n\). Hence
\[
 \norm{\tau-U\diag(\lambda/n)U^\dagger}
 \le d/n+2\min_{|z|=1}\|U-zV\|_{\mathrm{HS}}
 \le (d+2R)/n .
\]
Increasing \(\kappa_d\) covers the finitely many small sample sizes,
since the trace-norm distance between states is at most two.

\proofstep{2}{Preserve rank and recover the rate}
For fixed \(\tau\) of rank \(r\), the number of units added in
rounding is
\[
 n-\sum_i\lfloor np_i\rfloor
 =\sum_{i=1}^r(np_i-\lfloor np_i\rfloor)<r.
\]
Thus all entries beyond the first \(r\) remain zero. Once \(np_r\ge1\),
the first \(r\) entries are positive. Hence the estimates
\(\tau_n=U\diag(\lambda/n)U^\dagger\) eventually have rank \(r\).
For each fixed \(\rho\) with \(\DR(\tau\|\rho)<\infty\),
Proposition~\ref{prop:boundarycontinuity} now gives
\(\DR(\tau_n\|\rho)\to\DR(\tau\|\rho)\).
\end{proof}

\subsection{Approximation of the minimum and the rate gap}

An accepted sequence approaching the minimum rate gives an upper
bound on the minimum over accepted estimates. The next lemma shows
how asymptotic feasibility supplies the lower bound and the rate gap
needed for concentration in Subsection~\ref{sec:conditional-limit}.

\begin{lemma}[Separation outside the minimizing set]\label{lem:compact-rate}
Let $X$ be a compact metric space, $I:X\to[0,+\infty]$ lower
semicontinuous, and $C\subseteq X$ nonempty and closed with
$a=\min_C I<\infty$. Let $A_n\subseteq X$ be finite sets such that
every convergent sequence $x_{n_j}\in A_{n_j}$, $n_j\to\infty$,
has its limit in $C$. Write $a_n=\min_{A_n}I$, with the convention
\(\min\varnothing=+\infty\). Then $\liminf_n a_n\ge a$. In particular, if for each
$\eta>0$ all sufficiently large $n$ admit a point of $A_n$ with
rate at most $a+\eta$, then $a_n\to a$.

If $a_n\to a$, then for every open neighborhood $V$ of
$M=\argmin_C I$, there is $g_V>0$ such~that~eventually
\begin{equation}\label{eq:compact-rate-gap}
 \min_{A_n\setminus V} I-a_n\ge g_V.
\end{equation}
\end{lemma}
\begin{proof}
If \(\liminf_n a_n\) is finite, we choose minimizing points along
a subsequence realizing this lower limit. Compactness gives a
convergent subsequence with limit in \(C\), so lower semicontinuity
gives \(\liminf_n a_n\ge a\). The approximation condition gives
\(\limsup_n a_n\le a\).

Suppose now that \(a_n\to a\). If \eqref{eq:compact-rate-gap}
fails, there are points in \(A_{n_j}\setminus V\) whose rates tend
to \(a\). A convergent subsequence has a limit in \(C\setminus V\)
with rate at most \(a\), contradicting \(M\subseteq V\).
\end{proof}

\section{Proofs and refinements for the conditional limit theorem}\label{app:columns}

\subsection{Proof of Lemma~\ref{lem:type}}\label{app:type-linear-bound}

The main difficulty in Lemma~\ref{lem:type} is to bound the error
in the product approximation by \(K_d k/n\) uniformly over Young
diagrams. We express the type state as a product of antisymmetric
column states averaged over permutations of the sites. This separates
two errors. Given the column height of each sampled site, we must
control correlations within each
group of columns of the same height. We must then compare the
heights sampled without replacement with independent draws.

\begin{auxlemma}[Column representation of a type state]\label{aux:column}
For a partition \(\lambda\) of \(n\) with at most \(d\) rows, let \(c_j=\lambda_j-\lambda_{j+1}\) count the
columns of height \(j\), with \(\lambda_{d+1}=0\).
We associate a normalized antisymmetric vector to each column and
form their tensor product,
\[
 v_j=\frac1{\sqrt{j!}}\sum_{\pi\in S_j}\operatorname{sgn}(\pi)
 e_{\pi(1)}\otimes\cdots\otimes e_{\pi(j)},\qquad
 \Psi_\lambda=\bigotimes_{j=1}^d v_j^{\otimes c_j}.
\]
For \(\pi\in S_n\), let \(R_\pi\) be the unitary that moves the tensor
factor at position \(a\) to position \(\pi(a)\). The type state
admits the representation \cite{Noetzel}
\begin{equation}\label{eq:columns}
 \Omega_{(\lambda,I)}=\frac1{n!}\sum_{\pi\in S_n}
 R_\pi\proj{\Psi_\lambda}R_\pi^\dagger.
\end{equation}
\end{auxlemma}
\begin{proof}
\(\Psi_\lambda\) has weight \(\lambda\). Every raising generator
annihilates it because raising a basis vector in a column wedge
either gives zero or repeats a vector. Thus \(\Psi_\lambda\) lies
in the highest-weight space \(\mathcal P_\lambda\otimes\mathbb C\phi_\lambda\)
and can be written as \(a\otimes\phi_\lambda\) with \(\|a\|=1\).
By Schur's lemma, averaging \(\proj a\) over the irreducible
permutation representation gives \(I_{\mathcal P_\lambda}/m_\lambda\),
which proves \eqref{eq:columns}.
\end{proof}

In the permutation average of Lemma~\ref{aux:column} we can first
permute the sites in columns of each height among themselves.
The \(m\) columns of height \(h\) form a rectangle, and their
antisymmetric vectors transform by the one-dimensional determinant
power. Averaging over the \(hm\) sites therefore gives the normalized
Schur projector for \((m^h)\) on \((\mathbb C^h)^{\otimes hm}\).
We need to know how closely its marginals approximate products.

\begin{auxlemma}[Marginals of a rectangular Schur projector]\label{aux:rectangle}
For \(\eta=(m^h)\) with \(N=hm\), let \(\Theta\) be the normalized
Schur projector on \((\mathbb C^h)^{\otimes N}\) and \(t_h=I_h/h\).
With the scalar convention at \(\ell=0\), for \(0\le\ell\le N\) the marginal satisfies
\begin{equation}\label{eq:rect-marginal-bound}
 \norm{\Theta^{(\ell)}-t_h^{\otimes\ell}}\le 4h^2\ell/N .
\end{equation}
\end{auxlemma}
\begin{proof}
\proofstep{1}{Compute the density on each Schur block}
For a partition \(\mu\vdash_h\ell\), the density ratio of
\(\Theta^{(\ell)}\) to \(t_h^{\otimes\ell}\) on the \(\mu\) block
is zero unless \(\mu\subseteq\eta\), and otherwise is
\begin{equation}\label{eq:rect-density}
 B_\mu=\frac{h^\ell}{(N)_\ell}\prod_{i=1}^h (m+i-1)_{\mu_i},
 \qquad (x)_j=x(x-1)\cdots(x-j+1),\quad (x)_0=1 .
\end{equation}
Indeed, with \(f^\gamma\) the number of standard tableaux of shape
\(\gamma\), the branching rule from \(S_N\) to \(S_\ell\) gives
block mass \(f^\mu f^{\eta/\mu}/f^\eta\). The marginal is scalar on
that block by unitary and permutation invariance. This is the
rectangular case of the Schur partial-trace formula
\cite[Lemmas~III.4 and III.6]{CKMR}. Rotating the skew complement and
reversing the tableau entries gives
\(f^{\eta/\mu}=f^{\widetilde\mu}\), where
\(\widetilde\mu=(m-\mu_h,\ldots,m-\mu_1)\). With
\(V(\gamma)=\prod_{i<j}(\gamma_i-\gamma_j+j-i)\), the hook and Weyl
formulas read
\[
 f^\gamma=|\gamma|!\frac{V(\gamma)}{\prod_i(\gamma_i+h-i)!},
 \qquad \dim\mathcal Q_\gamma=\frac{V(\gamma)}{V(0)}.
\]
Since \(V(\eta)=V(0)\) and \(V(\widetilde\mu)=V(\mu)\), the factor
\(h^\ell f^{\eta/\mu}/(f^\eta\dim\mathcal Q_\mu)\) reduces to
\eqref{eq:rect-density}. All the unitary dimensions here are for
\(\mathrm U(h)\).

\proofstep{2}{Bound the trace-norm error}
The factors in \(\prod_i(m+i-1)_{\mu_i}\) form at most \(h\)
decreasing lists of consecutive integers, each starting at or below
\(m+h-1\). Thus the \((j+1)\)-st largest factor is at most
\(m+h-1-\lfloor j/h\rfloor\). Multiplying this bound by \(h\)
gives at most \(N-j+h^2-1\), so
\[
 B_\mu\le\prod_{j=0}^{\ell-1}\left(1+\frac{h^2-1}{N-j}\right)
 \le \exp\left(\frac{(h^2-1)\ell}{N-\ell+1}\right).
\]
If two states satisfy \(X\le e^vY\), both dominate \(e^{-v}X\).
Subtracting this common part gives
\(\norm{X-Y}\le 2(1-e^{-v})\le2v\). For \(1\le\ell\le N/2\)
we apply this inequality to the density bound above. For \(\ell>N/2\)
we use the trace-norm bound of two. This proves \eqref{eq:rect-marginal-bound}.
\end{proof}

\begin{proof}[Proof of Lemma~\ref{lem:type}]
\proofstep{1}{Identify the output and its one-site marginal}
Schur--Weyl duality gives
\(R_n=\bigoplus_\lambda(I_{\mathcal P_\lambda}/m_\lambda)\otimes X_\lambda\)
for every permutation-invariant input, with \(X_\lambda\ge0\) and
\(\sum_\lambda\Tr X_\lambda=1\). For \(y=(\lambda,U)\), write
\(\psi_y=q_\lambda(U)\phi_\lambda\). By \eqref{eq:effects} and \eqref{eq:types},
\[
 \sqrt{M_{n,y}}R_n\sqrt{M_{n,y}}
 =\frac{d_\lambda}{N_n}\Pi_y R_n\Pi_y
 =\frac{d_\lambda}{N_n}\langle\psi_y|X_\lambda|\psi_y\rangle\,\Omega_y.
\]
Taking the trace identifies the coefficient as \(w_n(y;R_n)\),
proving \eqref{eq:type-update} even when this~probability~vanishes.

Each site of \(\proj{v_j}\) has marginal \(t_j=P_j/j\), where
\(P_j\) projects onto the first \(j\) reference basis vectors.
Indeed, tracing out the other sites leaves each of these basis
vectors with weight \(1/j\) and all off-diagonal entries zero.
Since the permutation average assigns equal weight to each site,
\[
 \Omega_{(\lambda,I)}^{(1)}
 =\frac1n\sum_{j=1}^d jc_jt_j
 =\frac1n\sum_{j=1}^d c_jP_j
 =\diag(\lambda/n).
\]
The last equality follows from \(\sum_{j\ge i}c_j=\lambda_i\).
Conjugating by \(U\) proves the first identity in
\eqref{eq:typeidentities}. See also
\cite[Chapter~6, Eqs.~(6.45)--(6.48)]{Majenz}.

\proofstep{2}{Approximate the marginal at fixed column heights}
As explained before Lemma~\ref{aux:rectangle}, averaging over the
\(n_h=hc_h>0\) sites of each height \(h\) gives the normalized projector
for \((c_h^h)\) on \((\mathbb C^h)^{\otimes n_h}\).

In the permutation average, let \(H_i\) denote the height of the
column from which site \(i\) is drawn. Conditional on
\((H_1,\ldots,H_k)\), let \(\ell_h\) count the sites drawn from
columns of height \(h\). Up to a permutation of the factors, the
conditional state is the tensor product of the corresponding
\(\ell_h\)-site marginals of the rectangular projectors.
Replacing each marginal by \(t_h^{\otimes\ell_h}\)
costs at most \(\sum_{h:n_h>0} 4h^2\ell_h/n_h\) in trace norm by
Lemma~\ref{aux:rectangle} and tensor telescoping. Since
\(\E\ell_h=kn_h/n\), the mean cost is at most
\(4(\sum_{h=1}^d h^2)k/n\).

\proofstep{3}{Compare the column heights with independent draws}
It remains to compare the joint distribution \(P_{H_1,\ldots,H_k}\)
of the column heights with that of independent draws with probabilities
\(w_h=n_h/n\). Let \(X_h\) count the sites drawn from columns of
height \(h\) in the first \(j\) draws. The conditional probability
that \(H_{j+1}=h\) is \((nw_h-X_h)/(n-j)\). The relative entropy of
this conditional distribution with respect to \(w\) is bounded by
the corresponding chi-squared divergence. Using
\(\operatorname{Var}(X_h)=jw_h(1-w_h)(n-j)/(n-1)\) and the chain
rule for relative entropy, we obtain, for \(k\le n/2\),
\[
 D\bigl(P_{H_1,\ldots,H_k}\|w^{\otimes k}\bigr)
 \le \frac{d-1}{n-1}\sum_{j=0}^{k-1}\frac{j}{n-j}
 \le \frac{(d-1)k(k-1)}{n(n-1)}
 \le (d-1)\frac{k^2}{n^2}.
\]
By Pinsker's inequality and contractivity of the trace
norm under the channel that prepares \(t_h\) given \(h\), independent
sampling introduces an additional error of at most
\(\sqrt{2(d-1)}\,k/n\). The resulting product state is
\((\sum_h w_h t_h)^{\otimes k}=\diag(\lambda/n)^{\otimes k}\).
The result for arbitrary \(U\) follows by conjugating by
\(U^{\otimes k}\). For \(k>n/2\), including \(n=1\), the norm is at
most two, which is at most \(K_d k/n\). This proves the linear bound in
\eqref{eq:typeidentities} with the stated constant.
\end{proof}

\subsection{Refined finite-sample bounds for local marginals}
\label{app:block-entropy}

For a given \(n\) and \(k\), the constant in the uniform bound
\(K_d k/n\) can make it less informative than a direct estimate.
Two alternatives use the probability of sampling a column twice
and a relative entropy bound for disjoint blocks, respectively.

\begin{auxlemma}[Finite-sample marginal bounds]\label{aux:refined}
Let \(K_d\) be as in \eqref{eq:typeidentities} and \(C_d\) as defined before \eqref{eq:dimensions}. For \(1\le k\le n\), let
\[
 b_{n,d,k}=\min\left\{2,\frac{K_d k}{n},\frac{dk(k-1)}{n},
 \sqrt{\frac{2C_d\log(n+d)}{\lfloor n/k\rfloor}}\right\}.
\]
The first bound below holds for every type state in \eqref{eq:types}.
The second holds for every permutation-invariant input with \(p_n>0\),
using the conditional quantities in \eqref{eq:tomographic-conditioned-quantities}.
\begin{equation}\label{eq:typebound}
 \norm{\Omega_y^{(k)}-\widehat\rho_{n,y}^{\otimes k}}
 \le b_{n,d,k},\qquad
 \left\|\omega_n^{(k)}-\int\sigma^{\otimes k}\nu_n(\dd\sigma)\right\|_1
 \le b_{n,d,k}.
\end{equation}
In particular, \(K_d k/n\) can be replaced by \(b_{n,d,k}\) in
\eqref{eq:quantbridge}, \eqref{eq:growing-fidelity}, and
\eqref{eq:growing-sublevel-bound}.
\end{auxlemma}

\begin{proof}
The trace-norm bound of two and Lemma~\ref{lem:type} give the first
two terms. We prove the remaining bounds for each type state before averaging.

\proofstep{1}{Bound the cost of sampling from distinct columns}
For \(U=I\), let \(t(a)\) be the one-site marginal at position
\(a\) in the column product \(\Psi_\lambda\). Then
\(n^{-1}\sum_a t(a)=\diag(\lambda/n)=:\sigma\).
In \eqref{eq:columns}, each ordered \(k\)-tuple of distinct positions
has weight \(1/(n)_k\). If these positions belong to distinct columns,
their joint state is the product of their one-site marginals.
Sampling positions independently with replacement gives
\(\sigma^{\otimes k}\), with weight \(n^{-k}\) for each ordered tuple.

Let \(\mathcal G\) be the set of tuples whose positions belong to
distinct columns. Since \(n^{-k}\le 1/(n)_k\), the positive operator
\[
 Z=\sum_{(a_1,\ldots,a_k)\in\mathcal G}n^{-k}\,
 t(a_1)\otimes\cdots\otimes t(a_k)
\]
is dominated by both \(\Omega_{(\lambda,I)}^{(k)}\) and
\(\sigma^{\otimes k}\). Their trace-norm distance is therefore at
most \(2(1-\Tr Z)\). Here \(1-\Tr Z\) is the probability that at
least two independent draws select the same column. For a given
pair this probability is \(\sum_j c_j j^2/n^2\). A union bound
over the pairs and conjugation by \(U^{\otimes k}\) give
\begin{equation}\label{eq:collision}
 \norm{\Omega_y^{(k)}-\widehat\rho_{n,y}^{\otimes k}}
 \le\frac{k(k-1)}{n^2}\sum_jc_jj^2
 \le\frac{dk(k-1)}n.
\end{equation}
For \(k=1\) the common part has trace one and the norm is zero.

\proofstep{2}{Control the relative entropy on disjoint blocks}
Let \(R_n\) be permutation invariant and let \(\tau\) be a one-system
state. For \(m=\lfloor n/k\rfloor\), data processing and entropy
subadditivity give
\begin{equation}\label{eq:blockentropy}
 D(R_n\|\tau^{\otimes n})
 \ge D(R_n^{(mk)}\|\tau^{\otimes mk})
 \ge mD(R_n^{(k)}\|\tau^{\otimes k}).
\end{equation}
The first inequality follows by tracing out the last \(n-mk\)
systems. For the second, each of the \(m\) disjoint blocks has
marginal \(R_n^{(k)}\). When the middle term is finite, it exceeds
the last term by \(mS(R_n^{(k)})-S(R_n^{(mk)})\ge0\).
When it is infinite, the inequality holds in the extended real sense.

By \eqref{eq:typeidentities}, every site of \(\Omega_y\) has
marginal \(\widehat\rho_{n,y}\), so \(\Omega_y\) is supported on
\((\supp\widehat\rho_{n,y})^{\otimes n}\). Since its entropy is
\(\log m_\lambda\), we have \(D(\Omega_y\|\widehat\rho_{n,y}^{\otimes n})
=nH(\lambda/n)-\log m_\lambda=\delta_\lambda\), even for singular
estimates. By \eqref{eq:blockentropy} and \eqref{eq:dimensions},
\[
 D(\Omega_y^{(k)}\|\widehat\rho_{n,y}^{\otimes k})
 \le\frac{\delta_\lambda}{\lfloor n/k\rfloor}
 \le\frac{C_d\log(n+d)}{\lfloor n/k\rfloor}.
\]
Pinsker's inequality gives the last term in \(b_{n,d,k}\).
Averaging as in Proposition~\ref{prop:bridge} proves the conditional
bound in \eqref{eq:typebound}.
\end{proof}

\subsection{Entropy density of permutation-invariant states}
\label{app:permutation-entropy}

The hypothesis of Proposition~\ref{prop:local-density} concerns
each fixed block, whereas \eqref{eq:general-density} concerns the entropy
per site of the entire sample. To use the local limit, we need a block
length \(k\) that makes the two entropy densities close for every \(n\ge k\).
Permutation invariance gives this uniform control through a bound on the
information a block shares with its complement.

\begin{auxlemma}[Entropy densities of a block and the full sample]\label{aux:finiteentropy}
For a single-site space of dimension \(d\), put
\[
 D_{k,d}=\dim\operatorname{Sym}^k(\mathbb C^{d^2})
        =\binom{k+d^2-1}{d^2-1}.
\]
For a permutation-invariant state \(\xi_n\), put
\(S_\ell=S(\xi_n^{(\ell)})\), \(S_0=0\), and \(S_n=S(\xi_n)\).
For \(1\le k\le n\) and \(m=\lfloor n/k\rfloor\), the entropy densities satisfy
\begin{equation}\label{eq:block-entropy-pi}
 0\le \frac{S_k}{k}-\frac{S_n}{n}
 \le \frac{2m}{n}\log D_{k,d}
 \le \frac{2\log D_{k,d}}{k}.
\end{equation}
\end{auxlemma}
\begin{proof}
\proofstep{1}{Bound the information shared with the complement}
By the symmetric purification lemma~\cite[Lemma~II.5]{CKMR},
\(\xi_n\) has a purification on \(n\) pairs of \(d\)-dimensional
systems that lies in \(\operatorname{Sym}^n(\mathbb C^{d^2})\).
Explicitly, in a fixed basis put
\(\ket{\Omega}=\sum_{a=1}^d\ket a\otimes\ket a\) and
\[
 \ket{\Psi_n}=(\sqrt{\xi_n}\otimes I)\ket{\Omega}^{\otimes n},
\]
where \(\sqrt{\xi_n}\) acts on the first members of the pairs.
The partial trace over the second members gives \(\xi_n\), so this
vector is normalized. Simultaneous permutations of the pairs fix
\(\ket{\Omega}^{\otimes n}\) and commute with the displayed operator.
Consequently the marginal on any \(k\) pairs is supported on their
symmetric subspace and has entropy at most \(\log D_{k,d}\).
The mutual information of these pairs with the remaining pairs is
twice that entropy by purity. Discarding the purifying systems and
then any subset of the complement gives, by data processing,
\begin{equation}\label{eq:block-info-pi}
 I(B:F)_{\xi_n}\le 2\log D_{k,d}
\end{equation}
for every block \(B\) of \(k\) sites and every disjoint set \(F\).

\proofstep{2}{Compare the entropy densities}
Strong subadditivity and permutation invariance give
\(2S_\ell\ge S_{\ell-1}+S_{\ell+1}\) for \(1\le\ell<n\), by taking
two blocks of size \(\ell\) with overlap \(\ell-1\). Thus
\(S_\ell-S_{\ell-1}\) is nonincreasing, and so are its successive
averages \(S_\ell/\ell\). In particular \(S_n/n\le S_k/k\).

Write \(n=mk+r\) with \(0\le r<k\). Starting with the \(r\) remaining
sites, adjoin the \(m\) blocks of size \(k\) one at a time. If \(F\)
denotes the sites already included, each addition increases the
entropy by \(S_k-I(B:F)_{\xi_n}\), with zero mutual information for
empty \(F\). Thus \eqref{eq:block-info-pi} gives
\[
 S_n\ge S_r+mS_k-2m\log D_{k,d}.
\]
Since \(S_r\ge rS_k/k\), including \(r=0\), this proves \eqref{eq:block-entropy-pi}.

\end{proof}

We can now hold \(k\) fixed while taking the local limit in
\eqref{eq:hierarchy}. The limiting block is a mixture of tensor powers.
Its entropy includes a contribution from mixing, so we still need to
show that this contribution per site vanishes as \(k\) grows.

\begin{auxlemma}[Entropy of a mixture of tensor powers]\label{aux:mixentropy}
Let \(k\ge1\) and \(D_{k,d}=\binom{k+d^2-1}{d^2-1}\). For any probability law \(\nu\) on \(\states\), the mixture
\(\gamma^{(k)}\) in \eqref{eq:hierarchy} satisfies
\(0\le S(\gamma^{(k)})-k\int S(\sigma)\nu(\dd\sigma)\le\log D_{k,d}\).
\end{auxlemma}
\begin{proof}
Let \(s_\nu=\int S(\sigma)\,\nu(\dd\sigma)\).
Concavity and additivity give \(S(\gamma^{(k)})\ge k s_\nu\).
For an upper bound, purify each \(\sigma\) by
\(\ket{\psi_\sigma}=(\sqrt{\sigma}\otimes I)\ket{\Omega}\), where \(\ket{\Omega}=\sum_a\ket a\otimes\ket a\).
The ensemble of vectors \(\ket{\psi_\sigma}^{\otimes k}\) has
average state
\[
 L_k=\int (\proj{\psi_\sigma})^{\otimes k}\,\nu(\dd\sigma)
\]
supported on \(\operatorname{Sym}^k(\mathbb C^{d^2})\).
Its Holevo information is \(S(L_k)\) since the members are pure.
Tracing out the purifying systems sends this ensemble to
\(\{\sigma^{\otimes k},\nu(\dd\sigma)\}\). Monotonicity of relative
entropy under this partial trace, applied to each member and its
average and then integrated, gives
\begin{equation}\label{eq:mixture-entropy-pi}
 0\le S(\gamma^{(k)})-k s_\nu\le S(L_k)\le\log D_{k,d}.
\end{equation}
For either ensemble, almost every member is supported on the
support of its average, as follows by integrating its weight on
the kernel of that average. The integrated relative entropy is
therefore the entropy of the average minus the average entropy.

\end{proof}

\begin{proof}[Proof of \eqref{eq:general-density} in Proposition~\ref{prop:local-density}]
For fixed \(k\), \eqref{eq:hierarchy} gives
\(S(\xi_{n_j}^{(k)})\to S(\gamma^{(k)})\) by finite-dimensional
continuity. Set \(s_\nu=\int S(\sigma)\nu(\dd\sigma)\).
Applying Lemma~\ref{aux:finiteentropy} at \(n=n_j\) and then
Lemma~\ref{aux:mixentropy} to the limiting mixture gives
\[
 s_\nu-\frac{2\log D_{k,d}}{k}
 \le\liminf_{j\to\infty}\frac{S(\xi_{n_j})}{n_j}
 \le\limsup_{j\to\infty}\frac{S(\xi_{n_j})}{n_j}
 \le s_\nu+\frac{\log D_{k,d}}{k}.
\]
Now let \(k\to\infty\). Since \(D_{k,d}\) grows at most polynomially
in \(k\) for fixed \(d\), both bounds tend to \(s_\nu\), proving
\eqref{eq:general-density}.
\end{proof}

\section{Proofs for growing-block conditional limits}\label{app:growing-proofs}

\subsection{Proof of Theorem~\ref{thm:growing-no-universal}}
\label{app:growing-counterexamples}

The prescribed block lengths \(1\le k_n\le n\) in
Theorem~\ref{thm:growing-no-universal} tend to infinity but need not be
sublinear. To use \eqref{eq:bridge}, we keep only
\(\ell_n=\min\{k_n,\lfloor\sqrt n\rfloor\}\) sites. Since \(\ell_n=o(n)\),
the conditional state on these sites differs from the mixture in
\eqref{eq:blockmix} by a vanishing trace-norm error. Partial trace
cannot increase the distance, so it suffices to prove the convergence
\begin{equation}\label{eq:smallsep}
 \norm{\mu_n^{(\ell_n)}-\sigma_*^{\otimes\ell_n}}\longrightarrow2
\end{equation}
along a subsequence, where \(\sigma_*\) uniquely minimizes the rate.
Our first construction fixes a qubit equality and chooses the design
so that the sole accepted estimate approaches \(\sigma_*\) too slowly
for its tensor powers to approach the target product.

\begin{auxlemma}[Exact acceptance of a qubit equality]\label{aux:qubit}
Let \(\rho=I/2\) and fix \(a_0\in(0,1)\) independently of \((k_n)\).
For the Pauli observable \(X\), the constraint
\(\mathcal C_n=\mathcal C=\{\sigma:\Tr(\sigma X)=a_0\}\)
has a unique rate minimizer \(\sigma_*=(I+a_0X)/2\).
For every \(1\le k_n\le n\) with \(k_n\to\infty\), there are allowed designs
for which exact acceptance is admissible and the convergence in
\eqref{eq:smallsep} holds along the full sequence for the block lengths
\(\ell_n\) defined there.
\end{auxlemma}
\begin{proof}
\proofstep{1}{Choose a slowly converging estimate}
For this source,
\(\DR(\sigma\|I/2)=\log 2-S(\sigma)\) increases strictly with the
length of the Bloch vector. Thus \(\sigma_*=(I+a_0X)/2\) is the unique
minimizer. It is faithful with distinct eigenvalues. If \(g\) is
the rate as a function of the Bloch length, then
\(g'(a_0)=\tfrac12\log[(1+a_0)/(1-a_0)]>0\).
The equality multiplier is \(g'(a_0)\) and the Hessian
on the two tangent coordinates is \((g'(a_0)/a_0)I\).
Thus the rate satisfies the local regularity conditions at
\(\sigma_*\) in Subsection~\ref{sec:growing-moments}. Exact acceptance
falls outside the width assumption for equalities.

Let \(\delta_n=\ell_n^{-1/4}\) and put
\[
 t_n=\frac{\lceil n[(1+a_0)/2+\delta_n^2]\rceil}{n}.
\]
For all sufficiently large \(n\), let \(\tau_n\) be the qubit state
with Bloch vector \(\bigl(a_0,0,\sqrt{(2t_n-1)^2-a_0^2}\,\bigr)\).
This state satisfies the constraint and has spectrum
\((t_n,1-t_n)\) with both entries in \(n^{-1}\mathbb Z\). Its
trace-norm distance to \(\sigma_*\)
is \(\sqrt{(2t_n-1)^2-a_0^2}\asymp_{a_0}\delta_n\). Here
\(\delta_n^2\gg1/n\), so rounding does not change the order.

\proofstep{2}{Exclude all other estimates by rotating the design}
We start from any design satisfying the assumptions of
Subsection~\ref{sec:typeprobabilities}. By left translation we may
assume that it contains \(I\). Let \(V_n\) map the first reference
basis vector to a unit eigenvector of \(\tau_n\) for \(t_n\).
For a common unitary \(R\), we replace each entry \(U\) by
\(V_nR^\dagger U R\). This preserves exactness and the size of
the design. Every scalar \(U\) now gives the eigenbasis of
\(\tau_n\) up to phase. In this basis the \(X\) expectation is
the Bloch vector length times a fixed positive component, so only
the spectrum \((t_n,1-t_n)\) gives the required value \(a_0\).

We can choose \(R\) so that no nonscalar entry yields an accepted
estimate. Under the qubit rotation action, any nonscalar \(U\)
induces a rotation of fixed angle \(\gamma\in(0,\pi]\), and
conjugating it by a Haar-distributed \(R\) makes its rotation axis
\(h\) uniform on the unit sphere. For any nonuniform spectrum,
the \(X\) expectation is a nonzero multiple of
\(f(h)=u\cdot\operatorname{Rot}_h(\gamma)e_3\), where \(u\) is the
\(X\)-direction in the \(V_n\) frame and \(e_3\) is the Bloch vector
of the first reference basis state. By Rodrigues' formula, the
even part of \(f\) is
\(\cos\gamma\,(u\cdot e_3)+(1-\cos\gamma)(u\cdot h)(e_3\cdot h)\).
The quadratic factor vanishes on a great circle but not on the
whole sphere. Thus \(f\) is a nonconstant real analytic function,
and the level set for the required moment has spherical measure
zero. The maximally mixed state has moment zero and cannot be
accepted. There are finitely many entries and spectra at each
\(n\), so we can avoid all the exceptional level sets at once.

\proofstep{3}{Verify admissibility and separation}
Thus by \eqref{eq:estimate} only the estimate \(\tau_n\) is accepted, with positive probability.
Exact acceptance ensures asymptotic feasibility, and continuity
of the rate at \(\sigma_*\) gives rate recovery. The rule is therefore
admissible by \eqref{eq:acceptance-set-containment} and \eqref{eq:rate-recovery}. The mixture reduces to \(\tau_n^{\otimes\ell_n}\).
For the purified distance in \eqref{eq:purified}, \(P(\tau_n,\sigma_*)\ge\norm{\tau_n-\sigma_*}/2\), so the quantity
\(\ell_nP(\tau_n,\sigma_*)^2\) grows at least as fast as a positive
multiple of \(\sqrt{\ell_n}\). The root fidelity of the products
therefore tends to zero by multiplicativity. Their trace-norm distance
tends to two by the bounds \(2(1-f(R,S))\le\norm{R-S}\le2\)
for states \(R,S\) \cite{FuchsVanDeGraaf}.

\end{proof}

The qubit construction relies on exact acceptance and a specially
chosen design. We extend the separation to enlarged acceptance
regions and arbitrary allowed designs. For qutrits, the rate
can decrease more steeply near a competing state than near the minimizer.
Enlarging the constraint can then offset the competitor's slightly
higher initial rate and favor states distinguishable from the
minimizer on the reduced block.

\begin{auxlemma}[Shrinking neighborhoods of a qutrit constraint]\label{aux:qutrit}
Let \(\rho=I/3\). For any \(1\le k_n\le n\) with \(k_n\to\infty\), take
\(\ell_n\) as defined before \eqref{eq:smallsep}.
There exist a compact constraint \(\mathcal C\), fixed across \(n\),
and a subsequence \(n_j\) with the following properties.
The rate on \(\mathcal C\) has a unique minimizer \(\sigma_*=\diag(1/2,1/3,1/6)\).
For every allowed design sequence, the trace-norm neighborhoods of
\(\mathcal C\) of radius \(n^{-1/3}\) are admissible and
\eqref{eq:smallsep} holds along \(n_j\).
\end{auxlemma}
\begin{proof}
\proofstep{1}{Vary the rate and its slope independently}
For ordered spectra \(p\) near \(p^{(0)}=(1/2,1/3,1/6)\),
the rate and its maximal first-order decrease per unit trace-norm radius are
\[
 F(p)=\DR(\diag(p)\|I/3)=\log 3+\sum_i p_i\log p_i,\qquad B(p)=\tfrac12\log(p_1/p_3).
\]
These functions give local coordinates. With \(p_2=1-p_1-p_3\), their
gradients in \((p_1,p_3)\) at \(p^{(0)}\) are
\((\log(3/2),-\log 2)\) and \((1,-3)\), with nonzero determinant.
Write \(p(s,e)\) for the local inverse characterized by
\(F(p(s,e))=F(p^{(0)})+e\) and \(B(p(s,e))=B(p^{(0)})+s\).

\proofstep{2}{Choose the sample sizes and fix the constraint}
Prescribe slope increments \(s_j=s_0\,2^{-j}\) with \(s_0>0\) sufficiently small.
We choose \(n_j\) increasing so that \(b_j=n_j^{-1/3}\)~satisfies
\[
 b_j/s_j\le 1/j,\qquad
 n_j b_j s_j/\log n_j\ge j,\qquad \ell_{n_j}s_j^2\ge j .
\]
The first condition makes \(b_j^2\) negligible compared with the
gain \(b_js_j\). The second controls the polynomial prefactor,
and the third ensures separation on the smaller block.
For fixed \(j\) these inequalities hold for all sufficiently
large \(n_j\). Put \(p^{(j)}=p(s_j,b_j^2)\). For small enough
\(s_0\), all spectra used below lie in a compact subset of
\(\{p:p_1>p_2>p_3>0\}\).
The set
\(\mathcal C=\{\sigma_*\}\cup\{\diag(p^{(j)}):j\ge1\}\)
is compact and has the unique minimizer \(\sigma_*\), since
the other points have strictly larger \(F\). At every \(n\)
the acceptance region is the entire trace-norm tube of radius
\(n^{-1/3}\) about \(\mathcal C\).
With \(\kappa_d\) from Lemma~\ref{lem:recovery}, \(n^{-1/3}\ge \kappa_d/n\) for all sufficiently large \(n\),
so this rule satisfies \eqref{eq:tubes} and is therefore admissible
for every allowed sequence of designs.

\proofstep{3}{Compare the rates in the enlarged sets}
At \(n=n_j\) write \(b=b_j\). If a state lies within \(b\) of \(\diag(p)\)
in trace norm, its ordered spectrum \(q\) satisfies
\(\sum_i|q_i-p_i|\le b\) by the Hermitian
Lidskii--Mirsky--Wielandt eigenvalue inequality. Convexity of
\(F\) gives
\[
 F(q)\ge F(p)+\nabla F(p)\cdot(q-p)\ge F(p)-bB(p).
\]
Indeed, among zero-sum vectors of \(\ell^1\)-norm at most \(b\),
the steepest decrease of this linear form transfers \(b/2\)
from the first coordinate to the third. The same transfer
achieves \(F(p)-bB(p)+O(b^2)\) by Taylor expansion.
Consequently the balls of radius \(b\) about \(\sigma_*\) and
all \(\diag(p^{(l)})\) with \(l>j\) have rate at least
\(F(p^{(0)})-b[B(p^{(0)})+s_j/2]\). On the other hand, within the
ball of radius \(b\) about \(\diag(p^{(j)})\) there is an available
estimate with rate at most
\[
 F(p^{(0)})-b[B(p^{(0)})+s_j]+O(b^2+1/n).
\]
Indeed, we first make the transfer with trace-norm radius \(b-\kappa_d/n\).
Lemma~\ref{lem:recovery} gives an available estimate
within \(\kappa_d/n\) of the resulting diagonal state. This estimate
remains in the ball, and \(F\) is locally Lipschitz in the ordered
spectrum. The error is \(o(bs_j)\) because \(b/s_j\) tends to zero
and \(nbs_j\) tends to infinity. Thus the rate gap is at least
\(bs_j/4\) for large \(j\).

\proofstep{4}{Show that the balls nearest the minimizer have vanishing conditional mass}
By \eqref{eq:conditionalbound}, the
conditional mass of the union of the balls about \(\sigma_*\) and
\(\diag(p^{(l)})\) for \(l>j\) is at most \(L_n^2\exp(-nbs_j/4)\).
This bound tends to zero since the factor \(L_n\) in \eqref{eq:prefactor} grows at most polynomially
and \(nbs_j\ge j\log n\).

\proofstep{5}{Separate the mixture by a sample-mean test}
It suffices to separate the remaining balls (\(l\le j\)) from \(\sigma_*\).
Set \(v=\partial_s p(0,0)\ne0\) and \(A=\diag(v)\). The inverse
coordinate expansion gives \(p^{(l)}-p^{(0)}=v s_l+O(s_l^2+b_l^2)\).
Since \(b_l\le s_l\), small \(s_0\) ensures
\(\Tr[A(\diag(p^{(l)})-\sigma_*)]\ge c s_l\) for all \(l\), with
\(c>0\). Every state in a radius-\(b\) ball about such a point
with \(l\le j\) therefore has mean of \(A\) at least
\(\Tr(A\sigma_*)+cs_j/2\) for large \(j\), since \(b/s_j\) tends to zero.
We measure \(A\) on each of the \(\ell_{n_j}\) sites and test
whether the sample mean exceeds \(\Tr(A\sigma_*)+cs_j/4\).
Under each product state in the mixture, the outcomes are independent
and the variance of their mean is at most
\(\|A\|_\infty^2/\ell_{n_j}\). Since \(\ell_{n_j}s_j^2\) tends to infinity,
Chebyshev's inequality and the mass bound above show that the
probability of exceeding the threshold tends to one under the
mixture and to zero under \(\sigma_*^{\otimes\ell_{n_j}}\).
The trace-norm distance is at least twice this probability gap and thus
tends to two along \(n_j\), proving \eqref{eq:smallsep}.
\end{proof}

\begin{proof}[Proof of Theorem~\ref{thm:growing-no-universal}]
By Lemmas~\ref{aux:qubit} and~\ref{aux:qutrit}, \eqref{eq:smallsep}
holds along the full sequence in the first construction and along
the chosen subsequence in the second. The reduction above therefore
gives the same limit on \(k_n\) sites, since two is the largest possible
trace-norm distance between states.
\end{proof}

\subsection{Local mass estimates for finite unitary designs}
\label{app:local-mass}

For the regular windows of Theorem~\ref{thm:polyhedral-moments},
concentration depends on the total weight of estimates near the minimizer.
To compare this weight with volume, we separate out the exponential
rate by substituting \(\delta_\lambda=nH(\lambda/n)-\log m_\lambda\)
from \eqref{eq:prefactor} into \eqref{eq:prob}.
With the dimensions defined after \eqref{eq:schur},
the design size \(N_n\) of Subsection~\ref{sec:typeprobabilities} and
the estimates in \eqref{eq:estimate}, we set \(D_0=d^2-1\) and define
\begin{equation}\label{eq:design-base}
 B_n=n^{-D_0/2}\sum_{y=(\lambda,U)}
      \frac{d_\lambda m_\lambda}{N_n}e^{-nH(\lambda/n)}
      \delta_{\widehat\rho_{n,y}}.
\end{equation}
For the input \(\rho^{\otimes n}\), the distribution of the estimated
state is \(n^{D_0/2}e^{-n\DR(\sigma\|\rho)} B_n(\dd\sigma)\).
A set of positive volume can miss every available estimate because
\(B_n\) is discrete. The next lemma compares mass and volume after
an enlargement of order \(1/n\). For an equality constraint, the
enlarged region used for the lower bound must still fit inside
the acceptance window. This is where its width will enter the proof.

\begin{lemma}[Comparison of local mass with volume]\label{lem:local-mass}
Let \(B_n\) be the discrete measure in \eqref{eq:design-base} for any allowed design.
Let \(\mathcal L\) be Lebesgue measure on the affine space of
trace-one Hermitian matrices and \(E^{+\varepsilon}\) the
\(\varepsilon\)-neighborhood of \(E\) in Hilbert--Schmidt distance.
For each $\eta>0$ there are constants $h_0,C$ depending only on
$d,\eta$ such that every Borel $E\subseteq\{\sigma:\sigma\ge\eta I\}$
satisfies, for all sufficiently large~$n$,
\begin{equation}\label{eq:weighted-design-volume}
 B_n(E)\le C\mathcal L(E^{+h_0/n}),\qquad
 \mathcal L(E)\le C B_n(E^{+h_0/n}).
\end{equation}
\end{lemma}

\begin{proof}
\proofstep{1}{Smooth the eigenbasis distribution}
For \(d=1\) the comparison is immediate. For \(d\ge2\) we use the projective
distance and measures \(\mu_{\mathcal V_n},\mu_{\mathrm H}\) of
Lemma~\ref{aux:angular}, with \(R\) as in
\eqref{eq:angular-design-mass}. We draw \(U\) uniformly from the
design labels and then draw \(V\) from normalized Haar measure on
\(B(U,R/n)\). The density of \(V\) with respect to Haar measure is
\(\mu_{\mathcal V_n}(B(V,R/n))/\mu_{\mathrm H}(B(V,R/n))\).
By \eqref{eq:angular-design-mass} and the Haar volume estimate,
this ratio is bounded above and below by positive constants.
For any fixed spectrum, conjugation by \(U\) and by \(V\) yields
states within \(O_d(1/n)\) of each other in Hilbert--Schmidt distance.

\proofstep{2}{Evaluate the spectral weights}
For the spectral step put $s=d-1$, $q=d(d-1)/2$, so $D_0=s+2q$.
For an ordered spectrum $p$ write
\[
 \Delta(p)=\prod_{i<j}(p_i-p_j),\qquad
 \Delta_n(p)=\prod_{i<j}(p_i-p_j+(j-i)/n).
\]
For $p=\lambda/n$ with $p_d\ge\eta/2$, the hook and Weyl dimension
formulas and Stirling's estimates give
\begin{equation}\label{eq:design-spectral-weight}
 n^{-D_0/2}d_\lambda m_\lambda e^{-nH(p)}
       \asymp_{d,\eta} n^{-s}\Delta_n(p)^2.
\end{equation}
In detail, $d_\lambda$ is the shifted gap product
$\prod_{i<j}(\lambda_i-\lambda_j+j-i)$ divided by the fixed
product $\prod_{i<j}(j-i)$. The multiplicity is the multinomial
$n!/\prod_i\lambda_i!$ times that shifted gap product divided
by $\prod_i\prod_{l=1}^{d-i}(\lambda_i+l)$.
The entropy-normalized multinomial is comparable to $n^{-s/2}$,
the two shifted gap products give $n^{2q}\Delta_n(p)^2$,
and the remaining denominator is comparable to $n^q$.

\proofstep{3}{Bound the discrete mass by volume}
For the first inequality of \eqref{eq:weighted-design-volume},
we spread each lattice spectrum \(p\) over the ball of a small
fixed radius $\varepsilon_0/n$ around $p+\xi/n$ in the
hyperplane \(\sum_i u_i=1\), with \(\xi_i=(d+1)/2-i\).
For small enough \(\varepsilon_0\), these balls are disjoint and
contain only positive, ordered spectra for the \(p\) under consideration.
They have $s$-volume comparable to $n^{-s}$ and
$\Delta(u)\ge c_d\Delta_n(p)$ throughout each ball. Coupled
with the angular smoothing above, spreading each spectral
weight with uniform density in its ball produces a measure
dominated by a constant times the joint Weyl volume
$\Delta(u)^2\,\dd u\,\mu_{\mathrm H}(\dd V)$. Its pushforward
under $(u,V)\mapsto V\diag(u)V^\dagger$ is thus dominated by a
constant times $\mathcal L$, by Weyl's integration formula.
Any mass originally in $E$ moves by at most $h_0/n$.

\proofstep{4}{Bound the volume by the enlarged discrete mass}
For the reverse inequality, we round each ordered spectrum \(u\)
to \(p\) by rounding \(nu_i\) down, adding one to each of the first
\(n-\sum_i\lfloor nu_i\rfloor\) entries and dividing by \(n\).
Each rounding cell has $s$-volume $O_d(n^{-s})$, and
$\Delta(u)\le C_d'\Delta_n(p)$ since every gap changes by at
most $O_d(1/n)$ and the shifted gaps are at least $1/n$.
For the angular step, we use the conditional law of \(U\) given \(V\)
in the smoothing coupling. Keeping this conditional law fixed and
replacing the \(V\) marginal by Haar multiplies the joint measure
by the reciprocal of the density computed above. Since that density
is bounded below by a positive constant, the new \(U\) marginal
is dominated by a constant times \(\mu_{\mathcal V_n}\).
By \eqref{eq:design-spectral-weight}, the resulting measure on
lattice spectra and design labels is bounded by a constant times
the weights defining \(B_n\). Each state moves by at most \(h_0/n\)
for a suitable \(h_0\), proving the second inequality in
\eqref{eq:weighted-design-volume}. Neither estimate requires a
lower bound on the gaps between distinct eigenvalues.
\end{proof}

\subsection{Proof of Theorem~\ref{thm:polyhedral-moments}}
\label{app:moment-layer}

We first determine the conditions for a product approximation
on sublinear blocks, and then establish the obstruction on larger
blocks. On sublinear blocks, \eqref{eq:growing-fidelity} reduces the
problem to bounding the mean squared purified distance from the moving
minimizer by \(O(1/n)\). To compare with the fixed product as well,
we must determine how far the minimizer moves when the constraints
are relaxed.

For blocks containing a positive fraction of the sample, this estimate
no longer guarantees a vanishing error. To show that the approximation
actually fails, we will use the reduced fluctuations of a constrained
observable to distinguish the conditional state from either product
by a bounded test.

We begin by locating the minimizer and identifying the directions
in which the rate grows linearly or quadratically.
We use the windows in \eqref{eq:momenttable}
with widths governed by \(w_j b_n\). The set \(J\) indexes the
equalities and active inequalities, and \(r=|J|\).
We orient each equality so that its multiplier is positive, replacing
\(A_j,a_j\) by \(-A_j,-a_j\) if necessary. This leaves the acceptance
window unchanged. For a tolerance \(b\ge0\), the lower endpoints
of the resulting windows and the active lower bounds are
\(a_j-w_j b\), \(j\in J\).

For traceless Hermitian \(X\), put
\begin{equation}\label{eq:oriented-map}
 L_J X=(\Tr(A_j X))_{j\in J},\qquad
 a_J=(a_j)_{j\in J},\qquad h=(-w_j)_{j\in J}.
\end{equation}
The adjoint \(L_J^*\) uses the Hilbert--Schmidt inner product.
We write \(\nabla_0\) and \(\nabla_0^2\) for the gradient and Hessian
on the trace-one affine space.

\begin{auxlemma}[Minimizer and local growth]\label{aux:location}
Under the hypotheses of Theorem~\ref{thm:polyhedral-moments}, orient the equalities
so that their multipliers are positive and take \(L_J,h\) as in \eqref{eq:oriented-map}.
For all large \(n\), \(\DR(\cdot\|\rho)\) has a unique minimizer
\(\sigma_{*,n}=\sigma(b_n)\) on \(\mathcal C_n\).
It is faithful and satisfies \(m_j(\sigma_{*,n})=a_j-w_jb_n\) for \(j\in J\).
The curve \(\sigma(b)\) is \(C^1\) near zero with
\(\sigma(b)=\sigma_*+bZ+o(b)\) and \(L_J Z=h\).
The distance \(P(\sigma_{*,n},\sigma_*)\) is comparable to \(b_n\)
if \(h\ne0\) and zero otherwise.

For \(\sigma\in\mathcal C_n\), set \(u=\operatorname{proj}_{\ker L_J}(\sigma-\sigma_{*,n})\)
and \(v=L_J(\sigma-\sigma_{*,n})\ge0\) componentwise.
In a fixed neighborhood of \(\sigma_*\), the excess
\(\DR(\sigma\|\rho)-\DR(\sigma_{*,n}\|\rho)\) is uniformly comparable
to \(|u|^2+\sum_{j\in J}v_j\). Outside it the excess is uniformly bounded away from zero.
\end{auxlemma}
\begin{proof}
\proofstep{1}{Construct the local solution}
We seek a state \(\sigma(b)\) and multipliers \(\alpha(b)\) satisfying
\[
 \nabla_0\DR(\sigma(b)\|\rho)=L_J^*\alpha(b),\qquad
 (m_j(\sigma(b)))_{j\in J}=a_J+bh.
\]
At \(b=0\) these equations hold with \(\sigma(0)=\sigma_*\) and
the positive multipliers given by the first-order condition.
Let \(H_*=\nabla_0^2\DR(\sigma_*\|\rho)\).
The linearization in the state and multipliers is invertible.
Indeed, \(H_*Z-L_J^*\beta=0\) and \(L_J Z=0\) imply
\(\langle Z,H_*Z\rangle=0\). Positivity on \(\ker L_J\) gives
\(Z=0\), and independence gives \(\beta=0\).
The implicit function theorem therefore yields a unique local
\(C^1\) solution. With \(Z=\sigma'(0)\) and
\(\dot\alpha=\alpha'(0)\), we obtain
\begin{equation}\label{eq:moment-drift}
 H_*Z-L_J^*\dot\alpha=0,\qquad
 L_J Z=h,\qquad
 \sigma(b)=\sigma_*+bZ+o(b).
\end{equation}
For small \(b\ge0\) the state remains faithful, the multipliers
remain positive and the inactive inequalities remain strict.
Thus \(\sigma(b)\) is feasible and lies at the lower endpoint of
each oriented equality window.

\proofstep{2}{Establish local growth and global uniqueness}
Center \(u,v\) at the candidate \(\sigma(b_n)\). Feasibility gives \(v_j\ge0\)
by the endpoint identities, and independence gives uniform norm equivalence.
We show that every feasible state near \(\sigma_*\) satisfies
\begin{equation}\label{eq:moment-layer}
 c\Bigl(|u|^2+\sum_{j\in J}v_j\Bigr)
 \le \DR(\sigma\|\rho)-\DR(\sigma(b_n)\|\rho)
 \le C\Bigl(|u|^2+\sum_{j\in J}v_j\Bigr)
\end{equation}
for constants \(c,C>0\) independent of \(n\) and \(\sigma\). In the Taylor expansion about \(\sigma(b_n)\)
the linear term is \(\alpha(b_n)\cdot v\), with all coefficients
bounded away from zero. The Hessian is bounded and uniformly positive
on \(\ker L_J\) near \(\sigma_*\). Taylor's formula with integral
remainder thus gives a quadratic term comparable to \(|u|^2\),
up to errors bounded by \(C'(|u||v|+|v|^2)\). On a sufficiently
small neighborhood these errors are absorbed by the linear term,
which proves \eqref{eq:moment-layer}.

Outside this neighborhood the reverse relative entropy exceeds
\(\DR(\sigma(b_n)\|\rho)\) by a uniform positive amount on
\(\mathcal C_n\) for large \(n\). Otherwise compactness,
vanishing tolerance, and continuity for faithful \(\rho\) would give a
second minimizer on \(\mathcal C\). Together with
\eqref{eq:moment-layer}, this proves that
\(\sigma_{*,n}=\sigma(b_n)\) is the unique global minimizer.

\proofstep{3}{Determine the displacement}
If all weights indexed by \(J\) vanish, then \(h=0\) and the local
solution remains \(\sigma_*\). Otherwise \(L_J Z=h\ne0\), so the
linear term in \eqref{eq:moment-drift} is nonzero. Along indices
with \(b_n>0\), the ratio
\(\|\sigma_{*,n}-\sigma_*\|_{\mathrm{HS}}/b_n\) therefore tends to
\(\|Z\|_{\mathrm{HS}}>0\).

To convert this estimate to purified distance, take a neighborhood
where \(\lambda_{\min}(\tau)\ge\eta>0\). Lemma~\ref{aux:support} gives
\(P(\sigma,\tau)\le\eta^{-1/2}\|\sigma-\tau\|_{\mathrm{HS}}\), while
\(\|\sigma-\tau\|_{\mathrm{HS}}\le\norm{\sigma-\tau}\le2P(\sigma,\tau)\).

\end{proof}

To convert the rate bounds of Lemma~\ref{aux:location} into probability
bounds, we use Lemma~\ref{lem:local-mass} to estimate the mass of
nearby states by volume. A mean squared purified distance of order
\(1/n\) suffices for the product approximation on sublinear blocks.
For the converse, we need the sharper bound \(\E_{\nu_n}v_j^2=O(n^{-2})\)
to show that differences between the means of the type states contribute
negligibly to the fluctuations of a constrained observable.

\begin{auxlemma}[Acceptance probability and conditional moments]\label{aux:moments}
Under the hypotheses of Theorem~\ref{thm:polyhedral-moments}, let
\(\sigma_{*,n},u,v\) be as in Lemma~\ref{aux:location}.
For every allowed sequence of designs, the acceptance probability and
conditional law in \eqref{eq:tomographic-conditioned-quantities} satisfy
\[
 p_n\asymp n^{-r/2}e^{-n\DR(\sigma_{*,n}\|\rho)},\qquad
 \E_{\nu_n}P(\sigma,\sigma_{*,n})^2=O(n^{-1}).
\]
More precisely, the coordinate moments satisfy
\begin{equation}\label{eq:uv}
 \E_{\nu_n}|u|^2=O(n^{-1}),\qquad
 \E_{\nu_n}v_j^2=O(n^{-2})\quad(j\in J).
\end{equation}
\end{auxlemma}
\begin{proof}
\proofstep{1}{Bound the acceptance probability \(p_n\) from below}
Let \(B_n\) be the measure in \eqref{eq:design-base}, \(D_0=d^2-1\)
and \(h_0\) the enlargement constant in Lemma~\ref{lem:local-mass}.
By \eqref{eq:moment-layer},
a rate increase of order \(1/n\) allows displacements of order
\(n^{-1/2}\) in the \(D_0-r\) coordinates of \(u\) and of order
\(n^{-1}\) in the \(r\) coordinates of \(v\).

Consider the box defined by
\(\|u\|_\infty\le n^{-1/2}\) in orthonormal coordinates on
\(\ker L_J\) and \(B/n\le v_j\le 2B/n\) for \(j\in J\).
Its volume is comparable to \(n^{-(D_0-r)/2-r}\).
Enlarging the box by \(h_0/n\) in Hilbert--Schmidt distance
changes each moment by at most \(h_0\|A_j\|_{\mathrm{HS}}/n\).
Taking \(B>h_0\max_{j\in J}\|A_j\|_{\mathrm{HS}}\) therefore
preserves all lower bounds indexed by \(J\). For each equality
constraint, the enlarged box also respects the upper endpoint of
the acceptance window provided that
\(2w_j n b_n>2B+h_0\|A_j\|_{\mathrm{HS}}\).
This explains the lower bound on \(nb_n\) when equalities are present.
For large \(n\), all states in the enlarged box are faithful and
satisfy the inactive inequalities strictly. By
the second inequality in \eqref{eq:weighted-design-volume}, the \(B_n\)-mass of the enlarged
box is at least a constant times the volume of the original box.
The rate increases by at most \(O(1/n)\) throughout the enlargement
by \eqref{eq:moment-layer}.
Integrating the density of the estimated state with respect to \(B_n\) over this enlargement gives
\[
 p_n\ge c\,n^{D_0/2}n^{-(D_0-r)/2-r}e^{-n\DR(\sigma_{*,n}\|\rho)}
 =c\,n^{-r/2}e^{-n\DR(\sigma_{*,n}\|\rho)}
\]
for some \(c>0\) independent of \(n\).

\proofstep{2}{Bound the mass and its tails from above}
For the upper bound, we cover the neighborhood by coordinate cubes
of side \(1/n\). By the first inequality in \eqref{eq:weighted-design-volume}, each cube has
\(B_n\)-mass at most \(C n^{-D_0}\). On a cube containing an accepted
estimate, \(v_j\ge-C'/n\) and \(n(|u|^2+\sum_j v_j)\) varies by
at most a constant. Summing the bounds from \eqref{eq:moment-layer}
over these cubes, we bound the integral of \(e^{-n\DR(\sigma\|\rho)}\)
over the accepted part of the neighborhood against \(B_n\) by
\[
 C e^{-n\DR(\sigma_{*,n}\|\rho)}
 \int_{v_j\ge-C'/n,\ j\in J}
 e^{-cn(|u|^2+\sum_{j\in J}v_j)}\,\dd u\,\dd v .
\]
The integral is of order \(n^{-(D_0-r)/2-r}\). For cubes meeting
the region \(n(|u|^2+\sum_j v_j)>t\), using half the exponent to
bound the tail yields an additional factor \(C e^{-c't}\).
Outside the fixed neighborhood, the positive rate gap and
\eqref{eq:eventbounds} bound the acceptance probability there by
a polynomial times \(e^{-n(\DR(\sigma_{*,n}\|\rho)+\gamma)}\)
for some \(\gamma>0\).

Multiplying the local integral by \(n^{D_0/2}\) gives the matching
upper bound, proving \eqref{eq:moment-acceptance}. Each equality or active
inequality replaces a factor \(n^{-1/2}\) in the local volume by
\(n^{-1}\), contributing \(n^{-1/2}\) to the prefactor.

\proofstep{3}{Derive the conditional moment bounds}
Dividing the tail bound by the lower bound on~\(p_n\)~gives
\[
 \nu_n\{n(|u|^2+\textstyle\sum_j v_j)>t\}
 \le C e^{-c't}+O(e^{-c''n})\qquad(t\ge0).
\]
Set \(W=n(|u|^2+\sum_j v_j)\). Since the coordinates are bounded and
\(v_j\ge0\) on the accepted set, \(0\le W\le Mn\) for a constant \(M\).
The tail estimate gives
\[
 \E_{\nu_n}W^2=\int_0^{Mn}2t\,\nu_n\{W>t\}\,\dd t=O(1).
\]
Thus \(|u|^2\le W/n\) and \(0\le v_j\le W/n\) give \eqref{eq:uv}.
The local comparison of purified distance and Hilbert--Schmidt
norm above, together with the exponentially small conditional
probability outside the neighborhood, now gives \eqref{eq:moment-risk}.

\end{proof}

Lemma~\ref{aux:moments} and \eqref{eq:growing-fidelity} give the moving
product approximation for \(k_n=o(n)\). To distinguish the conditional state
from the product on macroscopic blocks, we study the sum of a constrained observable.
We first compute its variance on the full sample for a single type
state in \eqref{eq:type-mixture}.

\begin{auxlemma}[Collective variance in a type state]\label{aux:variance}
For any Hermitian \(A\), write \(X_n=\sum_{i=1}^n A^{(i)}\), where \(A^{(i)}\) acts on site \(i\).
For the type state \(\Omega_y\) in \eqref{eq:types}
with \(y=(\lambda,U)\), let \(p_i=\lambda_i/n\) be the eigenvalues
of \(\sigma=\widehat\rho_{n,y}\) in \eqref{eq:estimate} and \(A_{ij}\) the matrix elements
of \(A\) in the basis specified by \(U\). The variance satisfies
\begin{equation}\label{eq:moment-hw-variance}
 \frac{1}{n}\operatorname{Var}_{\Omega_y}(X_n)
 =V_{\mathrm{hw}}(\sigma,A):=
   \sum_{i<j}(p_i-p_j)|A_{ij}|^2.
\end{equation}
The right-hand side is continuous in \(\sigma\), even at repeated eigenvalues.
\end{auxlemma}
\begin{proof}
The collective observable
\(X_n\) acts on the representation factor \(\mathcal Q_\lambda\).
Let \(E_{ij}\) denote the generators representing the matrix units in this basis.
Diagonal generators act by their weights on the highest-weight
vector, and raising generators annihilate it. For \(i<j\), applying
the lowering generator \(E_{ji}\) gives a vector of squared
norm \(\lambda_i-\lambda_j\), by the commutator identity
\([E_{ij},E_{ji}]=E_{ii}-E_{jj}\) in that representation.
The nonzero lowering vectors have distinct weights and are
mutually orthogonal. By \eqref{eq:effects} and \eqref{eq:types}, the
representation factor is in the rotated highest-weight state.
Subtracting the mean of \(X_n\) removes the diagonal contribution
on this vector. The variance is therefore the sum of the squared
norms of the lowering components. Dividing by \(n\) gives \eqref{eq:moment-hw-variance}.
Within each degenerate eigenspace the weights vanish, and the cross-block sums
are invariant under changing either block's eigenbasis. Compactness
of the unitary group then gives continuity by taking convergent
subsequences of the diagonalizing bases.
\end{proof}

For \(A=A_j\), \(j\in J\), we will show that
\(V_{\mathrm{hw}}(\sigma_*,A)\) is strictly smaller than the one-site
variance in \(\sigma_*\). In each type state the mean of the full sum
differs from the moving product mean by \(n v_j\). Thus mixing adds
only \(n\E_{\nu_n}v_j^2=O(n^{-1})\) to the second moment per site
about the product mean, by \eqref{eq:uv}. Permutation invariance
determines how much of the gap survives on a block.

\begin{auxlemma}[Suppression of fluctuations on macroscopic blocks]\label{aux:gap}
Under the hypotheses of Theorem~\ref{thm:polyhedral-moments}, fix \(j_0\in J\) and take the oriented observable \(A=A_{j_0}\) of Lemma~\ref{aux:location}. Write
\[
 m_{*,n}=\Tr(A\sigma_{*,n}),\qquad
 m_*=\Tr(A\sigma_*),\qquad
 X_\ell=\sum_{i=1}^\ell A^{(i)},
\]
where \(A^{(i)}\) acts on site \(i\). For \(1\le\ell\le n\), the second moment
per site about the product mean \(\ell m_{*,n}\) is
\(q_{n,\ell}=\ell^{-1}\Tr[\omega_n^{(\ell)}(X_\ell-\ell m_{*,n})^2]\).
For the conditional state in \eqref{eq:tomographic-conditioned-quantities}, the one-site mean satisfies
\[
 \bigl|\Tr(A\omega_n^{(1)})-m_{*,n}\bigr|=O(n^{-1}).
\]
Along any subsequence with \(k/n\to c_0\in(0,1]\), both \(q_{n,k}\)
and \(k^{-1}\operatorname{Var}_{\omega_n^{(k)}}(X_k)\) converge to
\[
 (1-c_0)V+c_0V_{\mathrm{hw}}(\sigma_*,A)<V,
 \qquad V=\operatorname{Var}_{\sigma_*}(A),
\]
where \(V_{\mathrm{hw}}\) is defined in \eqref{eq:moment-hw-variance}.
\end{auxlemma}
\begin{proof}
\proofstep{1}{Compute the one-site and full-sample moments}
By \eqref{eq:moment-risk} and convergence of \(\sigma_{*,n}\) to
\(\sigma_*\), the laws \(\nu_n\) converge weakly to the point mass
at \(\sigma_*\). By \eqref{eq:uv}, \(v_{j_0}=\Tr(A\sigma)-m_{*,n}\) satisfies
\(\E_{\nu_n}v_{j_0}^2=O(1/n^2)\). The one-site identity \eqref{eq:onebridge} therefore gives
\[
 \bigl|\Tr(A\omega_n^{(1)})-m_{*,n}\bigr|
 \le \bigl(\E_{\nu_n}v_{j_0}^2\bigr)^{1/2}=O(1/n).
\]
Applying Lemma~\ref{aux:variance} to each term in the type-state
decomposition \eqref{eq:type-mixture} gives
\[
 q_{n,n}=\E_{\nu_n}\bigl[V_{\mathrm{hw}}(\sigma,A)+n v_{j_0}^2\bigr].
\]
By continuity and weak convergence, the first term in this expectation
has limit \(V_{\mathrm{hw}}(\sigma_*,A)\). The second contributes
\(O(1/n)\). The one-site identity \eqref{eq:onebridge} gives
\(V\) as the limit of \(q_{n,1}\).
\proofstep{2}{Interpolate between one site and the full sample}
For every \(\ell\le n\), the
one-site mean bound gives
\[
 q_{n,\ell}-\frac{1}{\ell}\operatorname{Var}_{\omega_n^{(\ell)}}(X_\ell)
 =\ell\bigl(\Tr(A\omega_n^{(1)})-m_{*,n}\bigr)^2
 =O(1/n).
\]
By permutation invariance all distinct-site cross terms in the square
have the same expectation \(\zeta_n\). Thus \(q_{n,\ell}=q_{n,1}+(\ell-1)\zeta_n\).
Eliminating \(\zeta_n\) using \(\ell=n\) gives
\begin{equation}\label{eq:moment-var-interpolation}
 q_{n,k}=\frac{n-k}{n-1}q_{n,1}+
          \frac{k-1}{n-1}q_{n,n}.
\end{equation}
\proofstep{3}{Prove strict variance reduction}
Writing \(t_i\) for the ordered eigenvalues of \(\sigma_*\), we have
in that eigenbasis
\[
 V-V_{\mathrm{hw}}(\sigma_*,A)
 =\sum_i t_i(A_{ii}-m_*)^2+
    2\sum_{i<j}t_j |A_{ij}|^2>0
\]
because \(\sigma_*\) is faithful and independence of the moment functionals
excludes scalar \(A\). Substitution of the endpoint limits in
\eqref{eq:moment-var-interpolation} now gives the claimed strict gap for both quantities.
\end{proof}

\begin{proof}[Proof of Theorem~\ref{thm:polyhedral-moments}]
On sublinear blocks, we combine the displacement in Lemma~\ref{aux:location}
with the concentration bound in Lemma~\ref{aux:moments}. On macroscopic blocks, the remaining task is
to turn the variance gap in Lemma~\ref{aux:gap} into a bounded test
that distinguishes the conditional state from both products.
\proofstep{1}{Establish the product approximation at the moving minimizer}
Equation~\eqref{eq:moment-acceptance} gives eventual positivity
of \(p_n\) and the limiting acceptance exponent \(\DR(\sigma_*\|\rho)\).
For \(k=k_n=o(n)\), applying \eqref{eq:growing-fidelity} with
\(\tau=\sigma_{*,n}\) and using concavity of the square root gives
\[
 \norm{\omega_n^{(k)}-\sigma_{*,n}^{\otimes k}}
 \le K_d\frac{k}{n}
 +2\sqrt{k\,\E_{\nu_n}P(\sigma,\sigma_{*,n})^2}.
\]
By \eqref{eq:moment-risk} the second term is \(O(\sqrt{k/n})\).
Both terms tend to zero, proving \eqref{eq:moment-moving}.
\proofstep{2}{Determine when the fixed product works on sublinear blocks}
By the triangle inequality, \eqref{eq:moment-fixed} now holds
exactly when the trace-norm distance between the two products
vanishes. By the fidelity bounds \cite{FuchsVanDeGraaf}, this is
equivalent to \((1-x_n)^k\) tending to one, where
\(x_n=P(\sigma_{*,n},\sigma_*)^2\). The inequalities
\(1-kx_n\le(1-x_n)^k\le e^{-kx_n}\) show that this happens
exactly when \(kx_n\) tends to zero.
\proofstep{3}{Construct a bounded test for macroscopic blocks}
\phantomsection\label{app:moment-linear}
To prove necessity, fix a subsequence on which \(k=k_n\) satisfies
\(k/n\to c_0>0\). Choose \(j_0\in J\) and use \(A=A_{j_0}\),
\(X_k\), \(m_{*,n}\) and \(V\) from Lemma~\ref{aux:gap}. For
\(Z_{n,k}=(X_k-km_{*,n})/\sqrt k\), that lemma gives
\[
 \lim_{n\to\infty}\Tr\bigl[\omega_n^{(k)} Z_{n,k}^2\bigr]
 =\lim_{n\to\infty}q_{n,k}
 =(1-c_0)V+c_0V_{\mathrm{hw}}(\sigma_*,A)<V
\]
along this subsequence. Since \(Z_{n,k}^2\) need not be uniformly bounded,
this gap alone does not preclude trace-norm convergence.

Under \(\sigma_{*,n}^{\otimes k}\), \(Z_{n,k}\) converges in distribution
to a centered Gaussian \(G\) of variance \(V\) by the central limit theorem
for triangular arrays of independent, uniformly bounded summands.
As \(\E\min\{G^2,R\}\) increases to \(V\), we can choose a finite \(R>0\) such that
\[
 \E\min\{G^2,R\}>(1-c_0)V+c_0 V_{\mathrm{hw}}(\sigma_*,A).
\]
The expectation of \(\min\{Z_{n,k}^2,R\}\) converges to the left-hand
side under the product state and is at most \(q_{n,k}\) under the
conditional state. Dividing by \(R\) gives a test effect whose acceptance
probabilities stay a positive distance apart. Hence the trace-norm
distance to \(\sigma_{*,n}^{\otimes k}\) cannot tend to zero.

The same test distinguishes the conditional state from
\((\omega_n^{(1)})^{\otimes k}\). The mean estimate in Lemma~\ref{aux:gap} bounds
the shift in \(Z_{n,k}\) by \(O(\sqrt{k}/n)=o(1)\). Since
\(\omega_n^{(1)}\) converges to \(\sigma_*\), the same central limit
theorem gives the limiting Gaussian \(G\) under this product as well.

\proofstep{4}{Exclude the fixed product and conclude necessity}
Under \(\sigma_*^{\otimes k}\), \(Z_{n,k}\) has mean
\(\sqrt k(m_*-m_{*,n})\), where \(m_*=\Tr(A\sigma_*)\).
Its centered fluctuations still converge in distribution to \(G\).
Every subsequence has a further subsequence along which this mean shift
has a finite limit \(a\) or diverges in magnitude. In the first
case, the limiting truncated second moment satisfies
\[
 \E\min\{(G+a)^2,R\}
 =\int_0^R\Prb\{|G+a|>\sqrt t\}\,\dd t
 \ge \E\min\{G^2,R\}.
\]
Indeed, a centered Gaussian assigns the greatest probability to
an interval of a given length when it is centered at zero.
If the shift diverges in magnitude, the centered fluctuations remain
tight and the truncated second moment tends to \(R\). Thus the same
test distinguishes the conditional state from \(\sigma_*^{\otimes k}\)
along every subsequence on which \(k/n\) tends to a positive
limit. If \(k_n/n\) does not tend to zero, such a subsequence
exists. This proves that sublinearity is necessary for both
\eqref{eq:moment-moving} and \eqref{eq:moment-fixed}.
\end{proof}

\section{Product approximation in relative entropy}\label{app:growing-relative-entropy}

Proposition~\ref{prop:entropy-density} estimates the relative entropy
per system of the full conditional state. For the block state in \eqref{eq:tomographic-conditioned-quantities},
we ask when \(D(\omega_n^{(k)}\|\tau^{\otimes k})\) itself tends to zero as
the block size grows. We first separate the contributions of
coherence and sampling within each type state. Averaging over
accepted outcomes then gives sufficient conditions for convergence
to a product of a faithful state \(\tau\).

\subsection{Relative entropy of type-state marginals}\label{sec:coherence}

For \(y=(\lambda,U)\), let \(p=\lambda/n\) and let \((e_i)\)
be the reference basis in \eqref{eq:estimate}. The outcome specifies
the basis \((Ue_i)_{i=1}^d\) even when \(\widehat\rho_{n,y}\) has
repeated eigenvalues. In the corresponding product basis, the
occupation class \(\lambda\) consists of the \(t_\lambda=n!/\prod_i\lambda_i!\)
words with \(\lambda_i\) occurrences of \(Ue_i\) for each \(i\).
The column representation \eqref{eq:columns} places the type state \(\Omega_y\) defined in \eqref{eq:types}
in their span. By permutation invariance its diagonal is the
uniform distribution \(U_\lambda\) on this class.

Let \(\mathcal D_y\) denote dephasing in this product basis on
the full sample or any block. The relative entropy of coherence in this basis is
\(C_{\mathrm{rel}}(R)=S(\mathcal D_y(R))-S(R)=D(R\|\mathcal D_y(R))\)
\cite{BaumgratzCramerPlenio}. The second equality follows because
dephasing leaves the expectation of \(\log\mathcal D_y(R)\)
unchanged on its support. In particular,
\begin{equation}\label{eq:hdef}
 h_\lambda:=C_{\mathrm{rel}}(\Omega_y)=\log t_\lambda-\log m_\lambda
 =\log\frac{n!}{m_\lambda\prod_i\lambda_i!}.
\end{equation}
Since \(p^{\otimes n}\) assigns probability \(e^{-nH(p)}\) to each
word in the class, the full relative entropy splits as
\[
 D(\Omega_y\|\widehat\rho_{n,y}^{\otimes n})
 =\delta_\lambda=h_\lambda+D(U_\lambda\|p^{\otimes n}).
\]
On a block of size \(k\), the marginal \(H_{n,p}^{(k)}\) of
\(U_\lambda\) is the law of \(k\) ordered draws without replacement
from a population with \(\lambda_i\) copies of symbol \(i\).
As the product reference is diagonal in the same basis, we have
\begin{equation}\label{eq:dephasesplit}
 D(\Omega_y^{(k)}\|\widehat\rho_{n,y}^{\otimes k})
 =C_{\mathrm{rel}}(\Omega_y^{(k)})+D(H_{n,p}^{(k)}\|p^{\otimes k}).
\end{equation}
We bound the sampling term directly. Superadditivity of the
relative entropy of coherence lets us bound the first term by
distributing \(h_\lambda\) in \eqref{eq:hdef} over disjoint blocks.

\begin{theorem}[Relative entropy bound for type-state marginals]\label{thm:coherence}
Let \(n\ge2\), \(y=(\lambda,U)\), and
\(r=\rank\widehat\rho_{n,y}\). For \(1\le k\le n\) and
\(m=\lfloor n/k\rfloor\), we have
\begin{align}
 D(\Omega_y^{(k)}\|\widehat\rho_{n,y}^{\otimes k})
 &\le\frac{h_\lambda}{m}
 +\frac{r-1}{n-1}\sum_{j=0}^{k-1}\frac{j}{n-j}\label{eq:coherencebound}\\
 &\le\frac{h_\lambda}{m}
 +\frac{(r-1)k(k-1)}{2(n-1)(n-k+1)}.\nonumber
\end{align}
If the distance between any two positive eigenvalues of
\(\widehat\rho_{n,y}\), counted with multiplicity, is at least
\(\gamma>0\), then
\[
 h_\lambda\le\binom r2\log\frac{1+d}{\gamma}.
\]
Hence for fixed \(d,\gamma\) and \(k_n=o(n)\),
\(D(\Omega_y^{(k_n)}\|\widehat\rho_{n,y}^{\otimes k_n})\to0\)
uniformly over all outcomes satisfying this separation condition.
\end{theorem}

\begin{proof}
\proofstep{1}{Control the coherence term}
The relative entropy of coherence is superadditive on disjoint
blocks \cite{Xi}. Indeed, writing \(\mathcal D_A,\mathcal D_B\)
for the local dephasing maps, data processing for the quantum
mutual information gives
\[
 \begin{aligned}
 &C_{\mathrm{rel}}(R_{AB})-C_{\mathrm{rel}}(R_A)-C_{\mathrm{rel}}(R_B)\\
 &\quad=I(A:B)_R-I(A:B)_{(\mathcal D_A\otimes\mathcal D_B)(R)}\ge0.
 \end{aligned}
\]
For \(m\) disjoint blocks of size \(k\), permutation invariance
and nonnegativity of the coherence of any remaining sites imply
\[
 h_\lambda=C_{\mathrm{rel}}(\Omega_y)\ge m C_{\mathrm{rel}}(\Omega_y^{(k)}).
\]

\proofstep{2}{Bound the sampling error}
For the sampling term in \eqref{eq:dephasesplit}, let \(N_{j,i}\)
count occurrences of symbol \(i\) in the first \(j\) draws. The
conditional probability of drawing \(i\) next is
\[
 q_{j,i}=\frac{np_i-N_{j,i}}{n-j}.
\]
The chain rule and the bound
\(D(q\|p)\le\sum_{i:p_i>0}(q_i-p_i)^2/p_i\) for \(\supp q\subseteq\supp p\) give
\[
 \begin{aligned}
 D(H_{n,p}^{(k)}\|p^{\otimes k})
 &\le\sum_{j=0}^{k-1}\sum_{i:p_i>0}
 \frac{\E(N_{j,i}-jp_i)^2}{(n-j)^2p_i}\\
 &=\frac{r-1}{n-1}\sum_{j=0}^{k-1}\frac j{n-j}.
 \end{aligned}
\]
The equality uses the hypergeometric variance
$jp_i(1-p_i)(n-j)/(n-1)$.
Combining the two estimates proves the first inequality in
\eqref{eq:coherencebound}. Bounding \(n-j\) below by \(n-k+1\)
gives the second. This sampling estimate is due to Stam
\cite{Stam,JohnsonGavalakisKontoyiannis} and is related to classical
finite exchangeability \cite{DF}. Both ordered sampling laws are
uniform conditional on their count vectors, so their relative
entropy equals that of the corresponding count distributions.

\proofstep{3}{Evaluate the hook ratio}
The hook dimension formula yields
\begin{equation}\label{eq:hookratio}
 h_\lambda=\sum_{i<j}\log\frac{\lambda_i+j-i}{\lambda_i-\lambda_j+j-i}.
\end{equation}
Factors with $\lambda_j=0$ equal one. For positive parts, the
numerator is at most \(n+d\) and, under the separation condition,
the denominator is at least \(n\gamma\). This gives the claimed
bound on \(h_\lambda\).
For \(k\le n/2\), we have \(m\ge n/(2k)\), and the sampling term
in the second bound of \eqref{eq:coherencebound} is \(O_d((k/n)^2)\).
Both terms therefore vanish uniformly when \(k=o(n)\).
\end{proof}

By Pinsker's inequality, this convergence also implies convergence
in trace norm. Lemma~\ref{lem:type} gives the latter for all
spectra, including those with repeated positive eigenvalues, for
which \(h_\lambda\) can grow logarithmically by \eqref{eq:hookratio}.

\subsection{Relative entropy of conditional states}\label{app:conditionalmoments}

Theorem~\ref{thm:coherence} compares each type state on \(k\) sites with
the product of its own marginals. Before averaging over the accepted
types, we must replace these different references by a common
\(\tau^{\otimes k}\). The cost depends only on the one-site marginal.
For any \(k\)-site state \(R\) whose one-site marginals all equal
\(\sigma\), and any faithful \(\tau\),
\begin{equation}\label{eq:marginal-reference-change}
 D(R\|\tau^{\otimes k})=D(R\|\sigma^{\otimes k})+kD(\sigma\|\tau).
\end{equation}
Indeed, each projection onto \(\ker\sigma\) at one site has zero
expectation in \(R\), so \(\supp R\subseteq(\supp\sigma)^{\otimes k}\).
On this support, subtracting the two block relative entropies
and using the common one-site marginals gives \(kD(\sigma\|\tau)\).
The identity also holds for singular \(\tau\) if
\(\supp\sigma\subseteq\supp\tau\).

\begin{proposition}[Sufficient conditions for convergence in relative entropy]\label{prop:conditional-moments}
Let \(n\ge2\) and let \(\tau\in\states\) be faithful. For a
permutation-invariant input \(R_n\) and an acceptance set
\(\mathcal C_n\) with \(p_n>0\), let \(\omega_n^{(k)}\) and
\(\nu_n\) be as in \eqref{eq:tomographic-conditioned-quantities}.
Let \(\sigma\) be a random estimated state with distribution \(\nu_n\),
and write \(\lambda(\sigma)\) for \(n\) times the vector of its
eigenvalues in decreasing order.
We abbreviate \(\E_{\nu_n}h_{\lambda(\sigma)}\) as
\(\E_{\nu_n}h_\lambda\). For \(1\le k\le n\),
\begin{equation}\label{eq:conditionalmoment}
 D(\omega_n^{(k)}\|\tau^{\otimes k})
 \le\frac{\E_{\nu_n}h_\lambda}{\lfloor n/k\rfloor}
 +\frac{(d-1)k(k-1)}{2(n-1)(n-k+1)}
 +k\E_{\nu_n}D(\sigma\|\tau).
\end{equation}
Along any such sequence with \(p_n>0\) for all sufficiently large
\(n\), let \(1\le k_n\le n\) with \(k_n=o(n)\). If
\[
 \frac{k_n}{n}\E_{\nu_n}h_\lambda\longrightarrow0,
 \qquad
 k_n\E_{\nu_n}D(\sigma\|\tau)\longrightarrow0
\]
then \(D(\omega_n^{(k_n)}\|\tau^{\otimes k_n})\to0\), and hence
\(\norm{\omega_n^{(k_n)}-\tau^{\otimes k_n}}\to0\).
In particular, \(\E_{\nu_n}h_\lambda=O(1)\) and
\(\E_{\nu_n}D(\sigma\|\tau)=O(n^{-1})\) give both limits
for every such sequence \(k_n=o(n)\).
\end{proposition}
\begin{proof}
Let \(\pi_y=w_n(y;R_n)/p_n\) and
\(\sigma_y=\widehat\rho_{n,y}\) for \(y\in Y_n^{\mathrm{acc}}\).
By \eqref{eq:type-mixture}, convexity of relative entropy, and
\eqref{eq:marginal-reference-change},
\[
\begin{aligned}
 D(\omega_n^{(k)}\|\tau^{\otimes k})
 &\le\sum_{y\in Y_n^{\mathrm{acc}}}\pi_y
             D(\Omega_y^{(k)}\|\tau^{\otimes k})\\
 &=\sum_{y\in Y_n^{\mathrm{acc}}}\pi_y
 \bigl[D(\Omega_y^{(k)}\|\sigma_y^{\otimes k})+kD(\sigma_y\|\tau)\bigr].
\end{aligned}
\]
Theorem~\ref{thm:coherence} bounds the first term in brackets with
\(r\le d\). Since \(\nu_n=\sum_{y\in Y_n^{\mathrm{acc}}}
\pi_y\delta_{\sigma_y}\), the weights of labels yielding the same
estimate add. Averaging gives \eqref{eq:conditionalmoment}.

Under the stated conditions,
$\lfloor n/k_n\rfloor\sim n/k_n$ and all three terms on the
right of \eqref{eq:conditionalmoment} vanish, proving convergence
in relative entropy. Pinsker's inequality gives convergence in
trace norm.
\end{proof}

\section{Instrument dependence of conditional limits}
\label{app:binary}

\subsection{Fine-grained and binary square-root instruments}
\label{sec:binary-update}

For a faithful input \(\rho^{\otimes n}\), consider the acceptance
effect \(Q_n=\sum_{y\in Y_n^{\mathrm{acc}}}M_{n,y}\) of the
discretized highest-weight POVM in \eqref{eq:effects}. It determines the acceptance
probability \(p_n=\Tr(Q_n\rho^{\otimes n})\). The conditional state
also depends on whether we resolve the individual outcomes.
In fine-grained highest-weight tomography the state update is applied
to each individual outcome, as specified in Subsection~\ref{sec:typeprobabilities}.
Here we compare that instrument with the binary square-root
instrument, which updates the state directly using the two effects
\(Q_n\) and \(I-Q_n\). The binary instrument thus differs from the
fine-grained instrument, as well as from the direct-counting
procedure of Subsection~\ref{sec:qubit-exponents}.
For \(p_n>0\), the fine-grained and binary instruments give,
respectively,
\[
 \omega_n^{\mathrm f}=\frac1{p_n}\sum_{y\in Y_n^{\mathrm{acc}}}
 \sqrt{M_{n,y}}\rho^{\otimes n}\sqrt{M_{n,y}},\qquad
 \omega_n^{\mathrm b}=\frac1{p_n}\sqrt{Q_n}\rho^{\otimes n}\sqrt{Q_n}.
\]
Here \(\omega_n^{\mathrm f}=\omega_n^{(n)}\) in the notation of \eqref{eq:tomographic-conditioned-quantities}.
When \(Q_n\) commutes with \(\rho^{\otimes n}\), both states are
mixtures of type states with the same weights. In the column
representation \eqref{eq:columns}, the binary update applies
\(\sqrt\rho\) to each vector in a column. This transforms the
subspace spanned by the column and hence its contribution to
the one-site marginal.

For a one-system state \(\sigma\), let \(p_1\ge\cdots\ge p_d\) be the eigenvalues of \(\sigma\) and
set \(p_{d+1}=0\). For each \(j\) with \(p_j>p_{j+1}\), let \(E_j\)
be the subspace spanned by the first \(j\) eigenvectors.
We write \(P_F\) for the orthogonal projection onto a subspace \(F\).
Define the transformed state by
\begin{equation}\label{eq:binary-state-transform}
 L_\rho(\sigma)
 =\sum_{j:p_j>p_{j+1}}(p_j-p_{j+1})P_{\sqrt\rho E_j}.
\end{equation}
The subspaces \(\sqrt\rho E_j\) are nested and have dimensions \(j\), so
\(L_\rho(\sigma)\) has the same eigenvalues as \(\sigma\). This formula
is independent of a choice of basis for the repeated eigenspaces.
It is continuous in \(\sigma\). Indeed, the spectral projections at
gaps that stay positive are continuous, as is the map
\(E\mapsto P_{\sqrt\rho E}\) on each Grassmannian. For the other terms,
the coefficients tend to zero and the projections have norm at most one.

\begin{proposition}[Conditional limits for two square-root instruments]
\label{prop:binary-limits}
For a faithful source \(\rho\), suppose that the acceptance
effect \(Q_n\) commutes with \(\rho^{\otimes n}\) and that \(p_n>0\)
for all sufficiently large \(n\). Let \(\nu_n\) be the conditional
distribution of the estimated state for the fine-grained instrument
in \eqref{eq:tomographic-conditioned-quantities}. Along any subsequence on which
\(\nu_n\) converges weakly to \(\nu\), the conditional states on
every fixed block of \(k\) sites converge in trace norm as follows.
\begin{align*}
 (\omega_n^{\mathrm f})^{(k)}
   &\longrightarrow \int \sigma^{\otimes k}\,\nu(\dd\sigma),\\
 (\omega_n^{\mathrm b})^{(k)}
   &\longrightarrow \int L_\rho(\sigma)^{\otimes k}\,\nu(\dd\sigma).
\end{align*}
The one-site limits agree if and only if
\([\sigma,\rho]=0\) for \(\nu\)-almost every \(\sigma\). When they
agree, the limits on all fixed blocks agree.
\end{proposition}

\begin{proof}
\proofstep{1}{Describe the two post-measurement ensembles}
For the fine-grained instrument the result follows from
Proposition~\ref{prop:bridge} and weak convergence of \(\nu_n\).
For the binary instrument, the commutation assumption gives
\[
 \sqrt{Q_n}\rho^{\otimes n}\sqrt{Q_n}
 =(\sqrt\rho)^{\otimes n} Q_n(\sqrt\rho)^{\otimes n}
 =\sum_{y\in Y_n^{\mathrm{acc}}}
   (\sqrt\rho)^{\otimes n}M_{n,y}(\sqrt\rho)^{\otimes n}.
\]
By cyclicity of the trace, the summand indexed by \(y\) has trace
\(\Tr(M_{n,y}\rho^{\otimes n})=w_n(y\mid\rho)\).
Its normalized state thus enters the binary conditional state
with the same weight \(w_n(y\mid\rho)/p_n\) as in the fine-grained
instrument.
To identify this state, we use the column representation
\eqref{eq:columns} in Appendix~\ref{app:type-linear-bound}.
The vectors in a column of height \(j\) at outcome \(y\)
span the leading \(j\)-dimensional spectral subspace \(E_j\)
of \(\widehat\rho_{n,y}\). Acting by \(\sqrt\rho\) on the vectors
in that column changes its wedge line to the line for \(\sqrt\rho E_j\).
All the transformed subspaces admit one common ordered orthonormal basis
adapted to their nesting. The transformed column product is thus a
scalar multiple of a rotated column product of the same shape, with
estimate \(L_\rho(\widehat\rho_{n,y})\). Averaging over permutations
commutes with the tensor power of \(\sqrt\rho\). Normalizing gives the
corresponding rotated type state. This action on highest-weight rays
also follows from the complexified group action on the orbit
\cite[Sec.~3.2]{BoteroChristandlVrana}.

\proofstep{2}{Pass to the fixed-block limits}
Applying Lemma~\ref{aux:refined} to the rotated type states and
grouping labels with the same estimate bounds the trace-norm distance
between \((\omega_n^{\mathrm b})^{(k)}\) and
\(\int L_\rho(\sigma)^{\otimes k}\nu_n(\dd\sigma)\) by \(b_{n,d,k}\).
For fixed \(k\), this tends to zero. Continuity of \(L_\rho\)
and weak convergence of \(\nu_n\) along the stated subsequence
give the binary limit in trace norm.

\proofstep{3}{Characterize equality of the one-site limits}
The differences \(L_\rho(\sigma)-\sigma\) could in principle cancel
upon averaging. To rule out cancellation, we show that their
expectations against \(\rho\) all have the same sign.
For a subspace \(E\), let \(V\) be an isometry with range \(E\)
and set \(A=V^\dagger\rho V>0\).
The projection onto \(\sqrt\rho E\)
is \(\sqrt\rho V A^{-1}V^\dagger\sqrt\rho\). Subtracting the two
expectations of \(\rho\) gives the identity
\[
 \Tr\!\big[\rho(P_{\sqrt\rho E}-P_E)\big]
 =\Tr\!\big[A^{-1}V^\dagger\rho(I-P_E)\rho V\big]
 \ \ge 0.
\]
The right-hand side vanishes exactly when \((I-P_E)\rho V=0\),
which is equivalent to invariance of \(E\) under \(\rho\).
Applying this identity to each \(E_j\) in
\eqref{eq:binary-state-transform} with coefficient \(p_j-p_{j+1}>0\)
shows that \(\Tr[\rho(L_\rho(\sigma)-\sigma)]\) is nonnegative and
vanishes exactly when every \(E_j\) at a positive gap is invariant.
Since \(\rho\) is Hermitian, this is equivalent to \([\rho,\sigma]=0\).
If the one-site limits agree, the integral of this nonnegative
quantity vanishes, so \([\sigma,\rho]=0\) for \(\nu\)-almost
every \(\sigma\). Conversely, under this commutation condition
\(L_\rho(\sigma)=\sigma\) almost surely, giving equality on all fixed blocks.
\end{proof}

\subsection{Comparison of conditional limits in the qubit example}

In Subsection~\ref{sec:qubit-limits} we varied the design and kept the
fine-grained update fixed. Here we vary the update and keep \(Q_n\)
fixed. For \eqref{eq:qubit-constraint} we use the phase-symmetrized
list of Theorem~\ref{thm:phase-uniform} on both sides of the threshold
and at equality. Its symmetry gives the commutation condition in
Proposition~\ref{prop:binary-limits}.
For this design, \(p_n>0\) eventually and \(\nu_n\) converges weakly
along the full sequence. With \(D_1\) as in Theorem~\ref{thm:phase-uniform}, conjugation by \(D_1^{\otimes n}\) permutes
the accepted effects, so \(Q_n\) commutes with \(D_1^{\otimes n}\).
The distinct eigenvalues of \(D_1^{\otimes n}\) distinguish the occupations \(0,\ldots,n\)
of \(\ket1\). Since the diagonal input is scalar on each occupation
subspace, it commutes with \(Q_n\). For
\(\delta\le\delta_c(b)\), the unique minimizer is diagonal, so
Proposition~\ref{prop:binary-limits} gives the same fixed-block
limits for both instruments.

For \(\delta>\delta_c(b)\), the minimizing states have nonzero
off-diagonal entries and the one-site limits differ. Let \(s_*\)
minimize \(\mathcal J_{b,\delta}\) in \eqref{eq:faithful-rate-function}
and put \(x_*=(\delta-s_*)/(1-2s_*)\). The eigenvector of
\(\sigma_\varphi\) for its larger eigenvalue is
\(\ket{u_\varphi}=\sqrt{1-x_*}\ket0+e^{i\varphi}\sqrt{x_*}\ket1\),
since \(\sigma_\varphi=s_*I+(1-2s_*)\proj{u_\varphi}\).
For the binary instrument, the probability of outcome \(1\) in a
measurement of the limiting one-site conditional state in the source
eigenbasis is
\begin{equation}\label{eq:binary-population}
 t_{\mathrm b}
 =s_*+(1-2s_*)\frac{b x_*}{(1-b)(1-x_*)+b x_*}>\delta .
\end{equation}
Indeed, \eqref{eq:binary-state-transform} maps the leading eigenspace
of \(\sigma_\varphi\) to the span of \(\sqrt\rho\ket{u_\varphi}\).
After normalization the squared magnitude of the \(\ket1\)
component of the leading eigenvector increases since \(b>1/2\),
while the phase distribution remains uniform. The corresponding one-site
measurement probability for the fine-grained instrument is
\(\delta\). Thus the same acceptance probability is compatible
with different one-site limits.

\section{Proof of Theorem~\ref{thm:phase-bias}}\label{app:bias}

\subsection{Outcome weights and the acceptance boundary}

Theorem~\ref{thm:phase-bias} requires an exact unitary \(n\)-design
whose accepted estimates have a nonuniform limiting phase law.
The key distinction is that the design matches polynomial moments,
whereas conditioning introduces a discontinuous cutoff. We will
make the density of directions oscillate rapidly so that its effect
on the required moments is small enough to correct exactly, yet
a phase bias persists near the cutoff.

Fix \(b,\delta\) as in Theorem~\ref{thm:phase-bias}. Each estimated
spectrum gives a different cutoff. To make a single oscillation favor
the same phases at all relevant cutoffs, we first find a coordinate
in which they lie on a common grid.

For \(\lambda=(n-j,j)\), write \(s=j/n\) and \(m=n-2j\).
Up to a scalar phase the first column of \(U\) has the form
\[
 \ket u=\sqrt{1-x}\ket0+e^{i\varphi}\sqrt{x}\ket1,
 \qquad 0\le x\le1.
\]
The phase can be assigned arbitrarily at the poles \(x=0,1\).
By \eqref{eq:estimate}, the estimate is \(sI+(1-2s)\proj u\).
Its second diagonal entry is \(s+(1-2s)x\), so acceptance under \eqref{eq:qubit-constraint} requires
\(s\le\delta\) and then amounts to
\[
 x\le x_s:=\frac{\delta-s}{1-2s}.
\]
The lower-left entry of the estimate is
\((1-2s)e^{i\varphi}\sqrt{x(1-x)}\), so its phase is \(\varphi\)
for accepted directions away from the poles. Put \(x_*=x_{s_*}\), which lies in \((0,1/2)\)
by Theorem~\ref{thm:faithful-separation}. The function
\begin{equation}\label{eq:bias-grid}
 g(x)=\frac{\delta-x}{1-2x},\qquad 0\le x<1/2,
 \qquad g(x_s)=s=\frac jn
\end{equation}
gives the desired coordinate.

By \eqref{eq:effects} and \eqref{eq:det}, the probability of the
outcome \((\lambda,U)\) is
\begin{equation}\label{eq:bias-weight}
 w_n((\lambda,U)\mid\rho)
 =\frac{d_\lambda m_\lambda}{N_n}[b(1-b)]^j r(x)^m,
 \qquad r(x)=\bra u\rho\ket u=1-b+(2b-1)x.
\end{equation}
Indeed, the two determinants in \eqref{eq:det} for
\(U^\dagger\rho U\) are \(r(x)\) and \(b(1-b)\), with powers
\(m\) and \(j\). For fixed \(j\) only \(r(x)^m\) depends on the
direction. It increases toward the upper endpoint \(x_s\) of
the accepted interval. For \(s\) near \(s_*\), moving a distance
\(y/n\) into the interval multiplies this weight by
\[
 \left(1-\frac{(2b-1)y}{n r(x_s)}\right)^m .
\]
Since \(m/n=1-2s\) stays bounded away from zero,
this factor decays at least exponentially in \(y\).
This explains why the distribution of directions on a scale of
\(1/n\) near \(x_s\) matters after conditioning.

\subsection{An oscillating density on the space of directions}
\label{app:osc-density}

Under Haar measure the first column, modulo its scalar phase, has
law \(\dd x\,\dd\varphi/(2\pi)\). For example, normalizing a pair
of independent standard complex Gaussians gives this column. The
ratio of the second squared modulus to the sum of the two squared moduli is uniform because
the two squared moduli are independent exponentials of the same rate,
and the relative phase is independent and uniform.

Choose a smooth function \(0\le\chi\le1\) supported on a compact
subset of \((0,1/2)\) and equal to one near \(x_*\). For a fixed
positive integer \(L\) chosen below, put
\[
 H_n(x)=\chi(x)\cos(2\pi L n g(x))\quad (x<1/2),\qquad
 H_n(x)=0\quad (x\ge1/2).
\]
As an intermediate step, replace the uniform law by the probability
measure
\begin{equation}\label{eq:bias-target}
 (1+\varepsilon\cos\varphi\, H_n(x))\,\dd x\,\frac{\dd\varphi}{2\pi},
 \qquad 0<\varepsilon<1/2 .
\end{equation}
The integral of the perturbation over the phase is zero.
By \eqref{eq:bias-grid}, \(H_n(x_s)=1\) whenever \(\chi(x_s)=1\),
since \(Ln g(x_s)=Lj\) is an integer. Thus the same perturbation
favors phases near zero at every relevant endpoint.

The law in \eqref{eq:bias-target} specifies only the direction of
the first column. To check the design condition on the whole unitary,
we also need the phase of the second column relative to the first.
Up to a global phase, we use angles \(\alpha,\theta,\psi\in[0,2\pi)\)
and write
\[
 U=P_\alpha
 \begin{pmatrix}
 \cos(\theta/2)&-\sin(\theta/2)\\
 \sin(\theta/2)& \cos(\theta/2)
 \end{pmatrix}P_\psi,\qquad P_\gamma=\diag(1,e^{i\gamma}).
\]
Then \(x=x(\theta)=\sin^2(\theta/2)\).
The physical phase \(\varphi\) is \(\alpha\) on \(0<\theta<\pi\)
and \(\alpha+\pi\) modulo \(2\pi\) on \(\pi<\theta<2\pi\).
With independent uniform \(\alpha,\psi\) and density
\(w(\theta)=|\sin\theta|/4\) for \(\theta\), each half of the
\(\theta\)-interval contributes \(\dd x/2\) in absolute value.
This produces the Haar law modulo global phase. Indeed, the first
column has the direction law just derived, and \(\psi\) gives the
uniform phase of the second column relative to the first.
The global phase cancels in conjugation by \(U^{\otimes n}\).

For each fixed \(\alpha\), the density of \(\theta\) that realizes
\eqref{eq:bias-target} is \(w f_\alpha\), where
\[
 h_n(\theta)=\operatorname{sgn}(\sin\theta) H_n(x(\theta)),
 \qquad f_\alpha(\theta)=1+\varepsilon\cos\alpha\,h_n(\theta).
\]
The sign accounts for the shift by \(\pi\) in the physical phase.
Reflection about \(\pi\) changes the sign of \(h_n\) and preserves
\(w\), so \(\int_0^{2\pi} w f_\alpha\,\dd\theta=1\) for every
\(\alpha\).

\subsection{Control of the moments required for exactness}
\label{app:osc-modes}

Each entry of \(U^{\otimes n}B(U^\dagger)^{\otimes n}\) is a
trigonometric polynomial of degree at most \(n\) in each of
\(\alpha,\theta,\psi\). For \(\theta\), the \(2n\) factors involving
half angles give integer frequencies between \(-n\) and \(n\).
We must therefore control the effect of \(h_n\) on every mode through
degree \(n\) before replacing the density by equally weighted nodes.

On the support of \(\chi(x(\theta))\),
\(x'(\theta)=\tfrac12\sin\theta\) is bounded away from zero in absolute
value, and \(g'(x)=(2\delta-1)/(1-2x)^2\) never vanishes.
Fix \(L\) so large that \(2\pi L|(g\circ x)'|>2\) there.
For every positive integer \(q\), the low-frequency coefficients satisfy
\begin{equation}\label{eq:bias-low}
 \sup_{|\ell|\le n}\left|
 \int_0^{2\pi}w(\theta)h_n(\theta)e^{i\ell\theta}\,\dd\theta
 \right|\le C_q n^{-q}.
\end{equation}
In fact, expanding the cosine gives the phases
\(n[\pm2\pi Lg(x(\theta))+(\ell/n)\theta]\).
The derivative of the expression in brackets has absolute value
at least one on the support, and its higher derivatives are uniformly
bounded there. The amplitude is smooth and supported away from
\(0,\pi,2\pi\). Integration by parts \(q\) times, each time dividing
by \(in\) times the derivative of the bracketed expression, proves
\eqref{eq:bias-low} without boundary terms.

The small errors in \eqref{eq:bias-low} must be removed exactly.
We will adjust the density in the directions of the centered Fourier
modes. Their Gram matrix determines how large a correction is needed.

Write \(\langle p\rangle_w=\int_0^{2\pi}p(\theta)w(\theta)\,\dd\theta\)
and define the real vectors and matrix
\[
 u_n(\theta)=(\cos\theta,\sin\theta,\ldots,\cos n\theta,\sin n\theta)^T,
 \quad v=u_n-\langle u_n\rangle_w,\quad
 G=\langle vv^T\rangle_w .
\]
We use Euclidean norms and the induced operator norm in this proof.
Although \(w\) vanishes at the poles, we have
\begin{equation}\label{eq:bias-gram}
 \|G^{-1}\|\le C n.
\end{equation}
Indeed, every trigonometric polynomial \(p\) of degree at most
\(n\) satisfies
\(\|p\|_\infty^2\le (2n+1)\int_0^{2\pi}|p|^2\,\dd\theta/(2\pi)\)
by Cauchy--Schwarz applied to its Fourier coefficients.
Remove arcs of radius \(a_0/n\) around \(0\) and \(\pi\) on the
circle, with \(a_0>0\) sufficiently small. The removed arcs contain
at most half the unweighted integral of \(|p|^2\), and on the
remainder \(w\ge c_0/n\) for a constant \(c_0>0\).
For \(p=z^Tv\), orthogonality of the nonconstant modes gives
\[
 z^TGz\ge\frac{c_0}{2n}\int_0^{2\pi}|z^Tv|^2\,\dd\theta
 \ge\frac{\pi c_0}{2n}\|z\|^2 .
\]
This proves \eqref{eq:bias-gram}.

\subsection{Equal weights and exact unitary designs}\label{app:bias-exact}

The equal-weight rule must meet two requirements. Its nodes must
cancel both the moment errors in \eqref{eq:bias-low} and those
introduced by discretization. They must also approximate the perturbed
law accurately enough to preserve the phase bias after conditioning,
even when the accepted weight is exponentially small.

With the angles and functions \(w,f_\alpha\) of Appendix~\ref{app:osc-density}
and the centered modes \(v\) of Appendix~\ref{app:osc-modes}, put
\(M=n^{12}\) and \(\mathcal A_n=\{2\pi l/(2n+2):0\le l<2n+2\}\).
For fixed \(\alpha\in\mathcal A_n\) and \(z\in\mathbb R^{2n}\), define
\(p_z=w(f_\alpha+z^Tv)\). Whenever \(p_z\) is a probability density,
let \(\theta_i(z)\) be its quantile at level \((i-1/2)/M\), \(1\le i\le M\).

\begin{auxlemma}[Equal weights and exact moments]\label{aux:exactdesign}
Fix \(0<\varepsilon<1/2\) and choose the integer \(L\) as in
Appendix~\ref{app:osc-modes}, so that \(2\pi L|(g\circ x)'|>2\)
on the support of \(\chi(x(\theta))\).
There exists \(C_0>0\) such that for all sufficiently large \(n\)
the following statements hold with \(R_n=C_0 n^{5/2}/M\).

\noindent\textbf{(a) Exact moments.} For each \(\alpha\in\mathcal A_n\)
there is a correction \(z_\alpha\) with \(\|z_\alpha\|\le R_n\)
such that the equal-weight rule on the nodes \(\theta_i(z_\alpha)\)
integrates every trigonometric polynomial of degree at most \(n\)
exactly against \(w\). Using these nodes for each pair
\((\alpha,\psi)\in\mathcal A_n^2\) gives an equal-weight exact
unitary \(n\)-design of size \((2n+2)^2M\).

\noindent\textbf{(b) Integration error.} For every \(\alpha\in\mathcal A_n\)
and every \(\|z\|\le R_n\), \(p_z\) is a probability density and
\begin{equation}\label{eq:bias-sup}
 \sup_\theta|z^Tv(\theta)|\le 2C_0 n^3/M.
\end{equation}
For every function \(Q\) of bounded variation on \([0,2\pi]\), the quadrature error relative to \(p_z\) satisfies
\begin{equation}\label{eq:bias-bv}
 \left|\frac1M\sum_{i=1}^M Q(\theta_i(z))-
 \int_0^{2\pi} Q(\theta)p_z(\theta)\,\dd\theta\right|
 \le\frac{\operatorname{Var}_{[0,2\pi]}(Q)}{M},
\end{equation}
where the numerator denotes total variation.
\end{auxlemma}
\begin{proof}
We first prove (b), then use its error bound to construct the correction in (a).
\proofstep{1}{Verify positivity and normalization throughout the ball}
Since \(\langle v\rangle_w=0\) and \(\langle f_\alpha\rangle_w=1\), \(p_z\) integrates to one.
The bound \(\sup_\theta\|v(\theta)\|\le2\sqrt n\) gives \eqref{eq:bias-sup}. Since \(f_\alpha\ge1-\varepsilon>0\),
for large \(n\), \(p_z\) is bounded above and below by positive
constant multiples of \(w\), uniformly over the ball and \(\alpha\).

\proofstep{2}{Control the quantile error and its dependence on the correction}
The distribution function of \(p_z\) is strictly increasing and varies
continuously in the uniform norm. Hence each \(\theta_i(z)\) depends
continuously on \(z\). To prove \eqref{eq:bias-bv}, note that each interval
between consecutive quantiles at levels \((i-1)/M\) and \(i/M\)
has mass \(1/M\) and contains its node. The oscillation on each
interval is bounded by its variation there. Summing the resulting
bounds gives \eqref{eq:bias-bv}, even for nodes on the acceptance boundary.

\proofstep{3}{Match all Fourier modes through degree \(n\)}
Applying \eqref{eq:bias-bv} to the coordinates of \(v\) gives
\[
 \frac1M\sum_{i=1}^M v(\theta_i(z))
 =b_\alpha+Gz+e_\alpha(z),\qquad
 b_\alpha=\langle v f_\alpha\rangle_w,\qquad
 \|e_\alpha(z)\|\le C n^{3/2}/M .
\]
Indeed, each sine or cosine of frequency \(\ell\) has variation
\(4\ell\), and \(\sum_{\ell=1}^n\ell^2=O(n^3)\).
The vector \(e_\alpha(z)\) is continuous in \(z\).
By \eqref{eq:bias-low} and \(\langle h_n\rangle_w=0\),
\(\|b_\alpha\|\le C_q\sqrt n\,n^{-q}\) for every \(q\).
Taking \(q=14\) and using \eqref{eq:bias-gram}, we see that the map
\[
 z\longmapsto-G^{-1}\bigl(b_\alpha+e_\alpha(z)\bigr)
\]
has norm at most \(C' n^{5/2}/M\), with \(C'\) independent of
\(C_0,\alpha,n\). Choose \(C_0>C'\) and then \(n\) sufficiently
large. By Brouwer's fixed point theorem this continuous self-map of
the closed ball has a fixed point \(z_\alpha\). At this point the
empirical mean of \(v\) vanishes exactly. The equal-weight rule
therefore integrates every trigonometric polynomial of degree at
most \(n\) against \(w\) exactly.

\proofstep{4}{Establish exactness of the unitary design}
For each pair \((\alpha,\psi)\in\mathcal A_n^2\), the entries of
\(U^{\otimes n}B(U^\dagger)^{\otimes n}\) have degree at most \(n\)
in \(\theta\). Thus the polar average reproduces integration against \(w\).
The two remaining grid averages integrate all frequencies up to \(n\)
exactly and hence reproduce the Haar conjugation average of
Subsection~\ref{sec:typeprobabilities}. This gives one equal-weight
exact unitary \(n\)-design of size \(N_n=(2n+2)^2 M=O(n^{14})\)
for all partitions at sample size \(n\). For the finitely many smaller
\(n\) we may reuse a design constructed at a larger order, since
exactness at higher order implies exactness at order \(n\) by
tensoring \(B\) with identities.
\end{proof}

\subsection{Relative error for the accepted weights}\label{app:bias-error}

We now use the error bound in Lemma~\ref{aux:exactdesign}(b) to determine
the phase law after conditioning on acceptance and a partition \((n-j,j)\)
for the design constructed in part~(a).
Write \(s=j/n<\delta\), \(m=n-2j\) and \(x_s=(\delta-s)/(1-2s)\).
With \(r(x)\) from \eqref{eq:bias-weight} and \(H_n\) from Appendix~\ref{app:osc-density},
define the following quantities for continuous real \(f\) on the phase circle.
\begin{equation}\label{eq:phase-averages}
\begin{aligned}
 A_{nj}(f)&=\frac1{N_n}\sum_{U\in\mathcal V_n}
 \mathbf 1_{\{x\le x_s\}}r(x)^m f(\varphi),\\
 I_{nj}&=\int_0^{x_s}r(x)^m\,\dd x,\qquad
 J_{nj}=\int_0^{x_s}r(x)^m H_n(x)\,\dd x .
\end{aligned}
\end{equation}
Here \(x,\varphi\) are the coordinates of \(U\).
By \eqref{eq:bias-weight}, \(A_{nj}(f)/A_{nj}(1)\) is the expected
value of \(f(\varphi)\) given acceptance and the partition
\((n-j,j)\), whenever the denominator is positive.
Since the denominator can be exponentially small, we need to bound
the errors in both sums relative to the unperturbed weight \(I_{nj}\).
The integral \(J_{nj}\) measures the contribution of the oscillation.

\begin{auxlemma}[Relative error on the accepted set]\label{aux:relative}
For the design of Lemma~\ref{aux:exactdesign}, use the quantities in
\eqref{eq:phase-averages} and let \([f]_n\) denote the uniform average of \(f\)
over \(\mathcal A_n\).
Choose a closed interval \(K\subset(0,\delta)\) containing \(s_*\)
in its interior, small enough that \(\chi(x_s)=1\) on \(K\).
Uniformly for \(s=j/n\in K\), the unperturbed weight satisfies
\begin{equation}\label{eq:bias-mass}
 I_{nj}=
 \frac{r(x_s)^{m+1}-r(0)^{m+1}}{(2b-1)(m+1)}
 \asymp\frac{r(x_s)^m}{n}
\end{equation}
and for every continuous real \(f\) on the phase circle we have
\begin{equation}\label{eq:bias-relative}
 \frac{A_{nj}(f)}{I_{nj}}=
 [f]_n+\varepsilon\frac{J_{nj}}{I_{nj}}[f\cos]_n
 +O\!\left(\|f\|_\infty\frac{n+n^3}{M}\right)
 \qquad (j/n\in K).
\end{equation}
\end{auxlemma}
\begin{proof}
\proofstep{1}{Bound the errors from discretization and the density correction}
Direct integration gives the formula for \(I_{nj}\) in \eqref{eq:bias-mass}.
Its order follows because \(m/n\) and \(x_s\) are bounded away from zero,
so \(r(0)/r(x_s)\) is uniformly less than one.
We apply Lemma~\ref{aux:exactdesign}(b) at \(z=z_\alpha\).
For fixed \(\alpha\) the summand in \(A_{nj}(f)\), viewed as a function of \(\theta\),
has total variation at most \(C\|f\|_\infty r(x_s)^m\).
Indeed, \(x(\theta)\) is monotone on each half of the interval,
the physical phase is constant on each open half, and the jumps
at the cutoffs and poles have the same bound. Thus
\eqref{eq:bias-bv} contributes an error at most
\(C\|f\|_\infty r(x_s)^m/M\).
Replacing \(p_{z_\alpha}\) by \(w f_\alpha\) in the integral
contributes at most \(2C_0\|f\|_\infty n^3 I_{nj}/M\) by
\eqref{eq:bias-sup}, since the two halves together give
\(\int_0^{2\pi}\mathbf 1_{\{x\le x_s\}}r(x)^m w(\theta)\,\dd\theta=I_{nj}\).

\proofstep{2}{Evaluate the grid average and normalize the errors}
In the integral against \(w f_\alpha\), each half of the polar interval
contributes \(\dd x/2\) with factor \(1+\varepsilon\cos\varphi\,H_n(x)\).
The phases are \(\alpha\) and \(\alpha+\pi\), and the shift by \(\pi\)
permutes \(\mathcal A_n\). Averaging both halves over the grid therefore gives
\[
 \int_0^{x_s}r(x)^m\bigl([f]_n+\varepsilon H_n(x)[f\cos]_n\bigr)\,\dd x
 = I_{nj}[f]_n+\varepsilon J_{nj}[f\cos]_n .
\]
By \eqref{eq:bias-mass}, dividing by \(I_{nj}\) bounds the two errors in Step~1 by
\(O(\|f\|_\infty n/M)\) and \(O(\|f\|_\infty n^3/M)\), respectively,
which proves \eqref{eq:bias-relative}.
\end{proof}

Taking \(f=1\) in \eqref{eq:bias-relative} gives \(A_{nj}(1)/I_{nj}=1+o(1)\)
uniformly on \(K\), since \([\cos]_n=0\). Thus \(|J_{nj}|\le I_{nj}\)
gives, for each fixed \(f\),
\[
 \frac{A_{nj}(f)}{A_{nj}(1)}
 =[f]_n+\varepsilon\frac{J_{nj}}{I_{nj}}[f\cos]_n+o(1)
 \quad(j/n\in K).
\]
The remaining question is whether the oscillation averages out
as \(j/n\) approaches \(s_*\). This depends on \(J_{nj}/I_{nj}\)
near \(s_*\), where the estimate is uniform. No such estimate is needed
near \(s=\delta\), where the accepted interval can shrink to a point.

\subsection{The limiting phase distribution}

\begin{proof}[Completion of the proof of Theorem~\ref{thm:phase-bias}]
\proofstep{1}{Evaluate the oscillatory contribution}
We evaluate \(J_{nj}/I_{nj}\) from \eqref{eq:phase-averages} along
any sequence with \(j/n\to s_*\). Set
\[
 a_*=\frac{(1-2s_*)(2b-1)}{r(x_*)}>0,\qquad
 \beta_*=2\pi L|g'(x_*)|>0.
\]
In both integrals make the substitution \(x=x_s-y/n\) and divide
by \(r(x_s)^m/n\). For fixed \(y\ge0\), the convergence
\[
 \frac{r(x_s-y/n)^m}{r(x_s)^m}
 =\left(1-\frac{(2b-1)y}{n r(x_s)}\right)^m
 \longrightarrow e^{-a_*y}
\]
holds since \(m/n\) tends to \(1-2s_*\).
Also \(2\pi Ln g(x_s)=2\pi Lj\), so Taylor expansion gives the convergence
\[
 H_n(x_s-y/n)
 =\chi(x_s-y/n)
 \cos\!\left(2\pi Ln[g(x_s-y/n)-g(x_s)]\right)
 \longrightarrow\cos(\beta_*y).
\]
On \(0\le y\le nx_s\) the weight ratio is bounded by \(e^{-c_1y}\)
for some \(c_1>0\) independent of \(j/n\in K\), by \(1-t\le e^{-t}\).
After extending the integrands by zero beyond \(nx_s\), we obtain
the following limit by the dominated convergence theorem.
\begin{equation}\label{eq:bias-ratio}
 \frac{J_{nj}}{I_{nj}}\longrightarrow
 \frac{\int_0^\infty e^{-a_*y}\cos(\beta_*y)\,\dd y}
      {\int_0^\infty e^{-a_*y}\,\dd y}
 =\frac{a_*^2}{a_*^2+\beta_*^2}.
\end{equation}
In particular, the oscillations leave a strictly positive contribution
after conditioning. Put \(\kappa=\varepsilon a_*^2/(a_*^2+\beta_*^2)\).
Then \(0<\kappa<1\). By \eqref{eq:bias-ratio} and the conditional expectation formula following Lemma~\ref{aux:relative}, the convergence
\[
 \frac{A_{nj}(f)}{A_{nj}(1)}
 \longrightarrow \int_0^{2\pi}f(\varphi)(1+\kappa\cos\varphi)
 \,\frac{\dd\varphi}{2\pi}
\]
holds along every such sequence, since the grid averages converge to the corresponding integrals.

\proofstep{2}{Average over the accepted spectra}
The smaller
eigenvalue \(j/n\) is a continuous function of the estimate and equals
\(s_*\) on the whole minimizing circle. By
\eqref{eq:tomographic-concentration}, conditional on acceptance,
\(j/n\) converges in probability to \(s_*\), and the probability
of \(j/n\notin K\) for the interval \(K\) of Lemma~\ref{aux:relative} is exponentially small. For any error tolerance,
the ratio differs from its limit by less than that tolerance for all
large \(n\) and all \(j/n\) in some fixed neighborhood of \(s_*\).
Otherwise a violating subsequence with \(j/n\to s_*\) could be
chosen. The remaining conditional expectations are bounded by
\(\|f\|_\infty\), so averaging yields the phase law \(\mu_\kappa\)
in the limit.

\proofstep{3}{Recover the conditional block states}
Finally the second diagonal entry of the estimate converges in
conditional probability to \(\delta\), and the magnitude of its
lower-left entry converges to \(c>0\), again by concentration on
the circle. Hence the trace distance between the estimate and
the state \(\sigma_\varphi\) of Theorem~\ref{thm:faithful-separation}, where
\(\varphi\) is the phase of the lower-left entry of the estimate,
tends to zero in conditional
probability. This proves weak convergence of the conditional law \(\nu_n\) in \eqref{eq:tomographic-conditioned-quantities} to the law
of \(\sigma_\Phi\) for \(\Phi\sim\mu_\kappa\).
Equation~\eqref{eq:mixturelimit} gives \eqref{eq:biased-block}, and
\(\int e^{i\varphi}\,\mu_\kappa(\dd\varphi)=\kappa/2\) gives the
stated one-site matrix.
\end{proof}

\end{document}